\documentclass[11pt,a4paper]{article}

\usepackage[T1]{fontenc}
\usepackage[utf8]{inputenc}
\usepackage{lmodern}
\usepackage[a4paper,top=19mm,bottom=20mm,left=19mm,right=19mm]{geometry}
\usepackage{amsmath,amssymb,bm}
\usepackage[final]{graphicx}
\graphicspath{{figures/}}
\setkeys{Gin}{draft=false}
\usepackage{booktabs,array,longtable,multirow}
\usepackage{caption,float,placeins,needspace,enumitem,fancyhdr}
\usepackage[numbers,sort&compress]{natbib}
\usepackage{microtype}
\usepackage{url}
\usepackage{hyperref}

\hypersetup{
  unicode=true,
  colorlinks=true,
  linkcolor=black,
  citecolor=black,
  urlcolor=black,
  pdftitle={Nonlinear transport dynamics and resonant magnetic response in global NAGI simulations of ion-temperature-gradient turbulence},
  pdfauthor={S. Futatani et al.}
}

\renewcommand{\arraystretch}{1.13}
\allowdisplaybreaks[2]
\newcommand{\ii}{\mathrm{i}}

\newcommand{\pan}[3]{\begin{minipage}[t]{#1\linewidth}\centering\includegraphics[width=\linewidth]{#2}\\[-1pt]{\small #3}\end{minipage}}

\newcolumntype{P}[1]{>{\raggedright\arraybackslash}p{#1}}

\title{\vspace{-10mm}Nonlinear transport dynamics and resonant magnetic response in global NAGI simulations of ion-temperature-gradient turbulence}
\author{S. Futatani$^{1,2}$ and M. Yagi$^2$\\[4pt]
\small $^1$National Institutes for Quantum Science and Technology (QST), Rokkasho, Aomori, Japan\\
\small $^2$National Institutes for Quantum Science and Technology (QST), Naka, Ibaraki, Japan}
\date{}

\begin{document}
\maketitle
\thispagestyle{fancy}
\vspace{-8mm}

\begin{abstract}
Global simulations of finite-$\beta$ ion-temperature-gradient (ITG) turbulence were performed using the six-field NAGI-R6F model to investigate how the resonant magnetic response affects turbulence and radial $E\times B$ transport. 
The NAGI-R6F model satisfies a quadratic perturbation-energy conservation law in the undriven, dissipation-free limit under closed-boundary conditions. 
In the reference case, recurrent large-amplitude fluctuation bursts drive enhanced ion-temperature $E\times B$ transport, resulting in relaxation of the ion-temperature profile. 
During the inter-burst intervals, particle and ion-temperature fluxes approach zero, fluctuations at high toroidal mode numbers ($n$) weaken, and a coherent $2/1$ magnetic island chain reappears. 
Selectively damping the fundamental $2/1$ magnetic component changes the nonlinear evolution: recurrent fluctuations persist, while the inter-burst particle and ion-temperature fluxes remain finite. 
Changing the safety-factor profile, including the $q=2$ surface location, also alters the fluctuation and transport behavior. 
These results demonstrate that the large-scale resonant $2/1$ magnetic response can promote the recovery of near-zero radial $E\times B$ fluxes between bursts of ITG turbulence, and that the recurrence of such low-transport intervals depends on the equilibrium safety-factor profile. 
\end{abstract}

\section{Introduction}
\label{sec:intro}
Ion-temperature-gradient (ITG) turbulence drives radial transport and modifies the density and temperature profiles. 
The resulting changes in the local gradients can in turn modify the drive for ITG turbulence. 
Global nonlinear simulations that allow the profiles to evolve can capture this feedback across the radial domain. 
This interaction can continue beyond the initial growth and saturation of ITG turbulence, leading to further changes in radial transport. 
Long-time nonlinear simulations are therefore needed to determine whether the transport reaches a steady state or shows intermittent behavior with repeated bursts and intervals of reduced transport.

Zonal flows (ZFs) play a key role in the nonlinear saturation of ITG turbulence. 
These flows are driven by turbulent Reynolds stress, and their radial shear can suppress turbulent fluctuations and reduce radial transport~\citep{Lin1998,Rosenbluth1998,Dimits2000,Diamond2005,Itoh2006}.
At finite $\beta$, however, magnetic islands and stochastic field-line regions can evolve together with turbulence~\citep{Muraglia2011,Ishizawa2019Review}.
This raises the question of whether the reduction in transport between bursts also depends on the resonant magnetic response.
The radial locations of rational surfaces relative to the region of ITG activity may also affect this interaction. 

Numerical simulations have shown that microturbulence can excite large-scale magnetic perturbations and modify magnetic-island dynamics. 
Ishizawa and Nakajima investigated the development of double-tearing instability in a quasi-steady equilibrium formed through the interaction of microturbulence and ZFs~\citep{Ishizawa2007PoP,Ishizawa2007NF}. 
Pressure-gradient-driven turbulence can generate long-wavelength magnetic islands~\citep{Ishizawa2010Recon}.
Muraglia \emph{et al.} showed that nonlinear beating between drift-interchange fluctuations can lead to the formation of large-scale magnetic islands~\citep{Muraglia2011}. 
Sato and Ishizawa identified parity mixing as another nonlinear mechanism through which turbulence excites tearing-parity components~\citep{SatoIshizawa2017}. 
Seto \emph{et al.} showed that nonlinear coupling among resistive drift-ballooning modes can excite a $2/1$ magnetic island and its harmonics during edge-localized-mode (ELM) crashes~\citep{Seto2024}. 
Fluid and gyrokinetic simulations have also reported turbulence-driven magnetic islands under linearly stable tearing conditions~\citep{Villa2025,Widmer2026}. 
Such interactions are not necessarily confined to the region of turbulence generation. 
Poy\'e \emph{et al.} showed that pressure-gradient-driven edge turbulence can nonlinearly generate radially extended magnetic perturbations that produce a finite resonant response at an inner $q=2$ resonant surface and initiate the formation of a $2/1$ magnetic island~\citep{Poye2015}.
Dubuit \emph{et al.} also demonstrated that edge ballooning turbulence can drive magnetic islands at rational surfaces radially separated from the turbulence source~\citep{Dubuit2021}. 
In addition to generating magnetic islands, ITG turbulence can modify the evolution of existing islands. 
Ishizawa and Waelbroeck investigated how ITG turbulence modifies the polarization current and influences island dynamics~\citep{IshizawaWaelbroeck2013}. 
Using a five-field Landau-fluid model, Liu \emph{et al.} identified an island-width threshold above which ITG turbulence enhances island growth~\citep{Liu2016}. 

Magnetic islands can, in turn, modify microturbulence and transport. 
Ishizawa and Diamond showed that the helical magnetic field of a static $2/1$ island couples multiple ITG Fourier components, causing the ITG mode structure to become localized around the island O-points~\citep{IshizawaDiamond2010}. 
Li \emph{et al.} showed in global gyrokinetic simulations that a static magnetic island can destabilize high-$n$ ITG modes even when the background gradients are below the threshold for conventional ITG instability~\citep{Li2024MIITG}.
The interaction between magnetic structures and turbulent transport has also been investigated in trapped-electron-mode (TEM) turbulence. 
Jitsuk \emph{et al.} showed that magnetic stochasticity associated with tearing modes can weaken TEM-driven ZFs and increase electrostatic fluxes~\citep{Jitsuk2026}. 
Yan \emph{et al.} reported periodic electron heat-flux bursts associated with recurrent changes in a $2/1$ magnetic island~\citep{Yan2026}.
In experiments, Ida \emph{et al.} observed repeated changes in heat-pulse penetration into a $2/1$ magnetic island maintained by an externally applied resonant magnetic perturbation (RMP)~\citep{Ida2015}. 
They interpreted these changes in terms of transitions in the island's magnetic topology. 

Motivated by these findings, the present study examines whether the resonant magnetic response contributes to the recovery of a low-transport state between successive bursts of finite-$\beta$ ITG turbulence.
The study focuses on radial $E\times B$ particle and ion-temperature transport.
It also examines how the nonlinear fluctuation dynamics and transport depend on the equilibrium safety-factor profile, with particular attention to the radial location of the $q=2$ surface relative to the region of steep initial ion-temperature gradient. 

To investigate these questions, global nonlinear simulations are performed using the six-field NAGI-R6F model.
The model allows turbulent fluctuations and resonant magnetic perturbations to evolve together with the axisymmetric density and temperature perturbations.
The simulations follow this coupled evolution well beyond initial saturation, covering several burst--relaxation cycles in the reference case.
An additional contribution of this work is the derivation of a quadratic perturbation-energy balance for the full six-field formulation.
This balance shows that conservative coupling terms transfer energy between individual energy components while conserving their sum.
In the absence of equilibrium-gradient drive, dissipation, explicit sources, and boundary energy fluxes, the total quadratic perturbation energy is conserved. 
Section~\ref{sec:energy-balance} and Appendix~\ref{app:yagi-energy} specify the assumptions underlying this balance and explain how the simulation equations differ from the formal model equations.

The reference simulation is first used to characterize the relationship among recurrent transport bursts, profile relaxation, and changes in magnetic topology.
No magnetic island is imposed externally.
A second simulation uses the same equilibrium but includes an additional damping term applied only to the fundamental $2/1$ Fourier component of the magnetic-flux variable.
The two simulations are compared to determine whether the low-transport state is still recovered between bursts when this component is damped.
Finally, simulations are performed with different equilibrium safety-factor profiles while keeping the initial density and temperature profiles identical.
This comparison examines how the long-time fluctuation dynamics and radial transport depend on the safety-factor profile, with particular attention to the radial locations of rational surfaces relative to the region of steep initial ion-temperature gradient. 

Section~\ref{sec:model} presents the NAGI-R6F model equations and their formal energy balance, specifies the heat-conduction terms retained in the simulations, and defines the diagnostics.
Sections~\ref{sec:nonlinear-setup}--\ref{sec:nonlinear-cycle} describe the simulation setup and linear growth characteristics, followed by the nonlinear evolution of fluctuations, profiles, transport, and magnetic topology in the reference case.
Section~\ref{sec:damped-psi21} examines the effects of selectively damping the fundamental $2/1$ magnetic-flux component.
Section~\ref{sec:q2-position} compares the nonlinear dynamics and radial transport for three safety-factor profiles with different $q=2$ surface locations.
Section~\ref{sec:discussion} presents the conclusions and discusses future work.
Appendices~\ref{app:electron-flutter}--\ref{app:yagi-energy} provide further details on magnetic-flutter transport and parallel heat conduction, together with the derivation of the formal energy balance.

\section{Model equations and diagnostics}
\label{sec:model}
\subsection{Six-field model and normalization}
\label{sec:equations}
\subsubsection{Evolved fields and background quantities}\label{sec:fields-normalization}
The Numerical Analysis of Global Instabilities (NAGI) code implements reduced drift-magnetohydrodynamic (MHD) models with different numbers of evolved fields.
The original four-field code is denoted R4F, and its five- and six-field extensions are denoted NAGI-R5F and NAGI-R6F, hereafter R5F and R6F, respectively.
R4F is based on the four-field formulation of Hazeltine \emph{et al.}~\citep{Hazeltine1985}, which describes the electrostatic potential, parallel vector potential, parallel velocity, and pressure.
Yagi \emph{et al.} used this four-field model to investigate nonlinear tearing-mode dynamics and their coupling to microscopic fluctuations and transport~\citep{Yagi2005}.
R5F extends the four-field model by adding an independent electron-temperature perturbation~\citep{Miyamoto2025}, while R6F further includes an independent ion-temperature perturbation.
The full six-field formulation retains the energy-conserving structure of the four-field model, as demonstrated by the component energy balances derived in Appendix~\ref{app:yagi-energy}.

The six evolved fields in R6F are $(F,A,v,n,T_e,T_i)$, where $F$ is the generalized potential, $A$ is the parallel vector potential, $v$ is the parallel-velocity perturbation, $n$ is the density perturbation, and $T_e$ and $T_i$ are the electron- and ion-temperature perturbations.
In this formulation, the electrostatic potential $\phi$ and the total-pressure perturbation $p$ are obtained from the evolved fields using the relations in Eq.~\eqref{eq:fields}.
In the figures, $A$ is denoted by $\psi$; both symbols represent the same magnetic-flux variable and sign convention.

The reference geometry is defined by the minor radius $a$, major radius $R_0$, and inverse aspect ratio $\epsilon=a/R_0$. 
The normalized radial coordinate is $r=r_{\mathrm{phys}}/a$, while $\theta$ and $\zeta$ denote the poloidal and toroidal angles. 
The reference density, species temperatures, and magnetic field are $n_{\mathrm{ref}}$, $T_{s,\mathrm{ref}}$, and $B_{\mathrm{ref}}$, respectively, with $s=e,i$. 
With temperature expressed in energy units, the pressure parameters are defined as $\beta_s=4\pi n_{\mathrm{ref}}T_{s,\mathrm{ref}}/B_{\mathrm{ref}}^2$ in Gaussian units, with $\beta=\beta_i+\beta_e$. 
The parameter $\delta$ is the ion skin depth normalized to $a$, and $\delta_i=(\beta_i/\beta)\delta$.

The normalized species-pressure perturbations are $p_i=T_i+(\beta_i/\beta)n$ and $p_e=T_e+(\beta_e/\beta)n$. 
The electrostatic potential $\phi$ generates $E\times B$ advection.
The generalized potential, linear total-pressure closure, parallel current, and curvature function are defined by
\begin{equation}
 \begin{aligned}
 F&=\phi+\delta p_i=\phi+\delta_i n+\delta T_i,&
 p&=p_i+p_e=n+T_e+T_i,\\
 J&=\nabla_\perp^2A,& \Omega&=2r\cos\theta .
 \end{aligned}
 \label{eq:fields}
\end{equation}
The generalized vorticity $\nabla_\perp^2F$ and current $J$ are derived from $F$ and $A$, not additional evolved fields; $\Omega$ denotes curvature rather than vorticity. 
The current convention $J=\nabla_\perp^2A$ follows Refs.~\citep{Hazeltine1985,Yagi2005}. 
The perpendicular differential operators are specified in Sec.~\ref{sec:auxiliary-operators}.

For density, temperature, pressure, and current, a subscript 0 denotes a prescribed equilibrium background.
For the physical density and temperature backgrounds, define $\bar n=n_0^{\mathrm{phys}}/n_{\mathrm{ref}}$ and $\Theta_s=T_{s0}^{\mathrm{phys}}/T_{s,\mathrm{ref}}$, distinct from the perturbations $n$ and $T_s$.
The fixed equilibrium current is denoted by $J_0(r)$.
The internally normalized density, temperatures, and pressures are
\begin{equation}
 \begin{aligned}
 n_0&=\frac{\beta}{\epsilon}\bar n,&T_{s0}&=\frac{\beta_s}{\epsilon}\Theta_s,
 &p_{s0}&=\frac{\beta_s}{\epsilon}\bar n\Theta_s,\quad s=i,e,\\
 p_0&=p_{e0}+p_{i0}.
 \end{aligned}
 \label{eq:bgnorm}
\end{equation}
Equation~\eqref{eq:bgnorm} gives $n_0T_{s0}=(\beta/\epsilon)p_{s0}$ for $s=i,e$. 
Thus, the normalized background pressure $p_{s0}$ is not simply the product $n_0T_{s0}$.
Conversion to physical pressure, potential, or transport units requires the corresponding reference magnetic field, density, and temperatures.
Absolute transport in SI units is not reported here.

Although the reference equilibrium functions $n_0(r)$, $T_{s0}(r)$, and $J_0(r)$ are prescribed, the evolved fields include components that are independent of both the poloidal and toroidal angles.
Consequently, the angle-averaged total density and temperature profiles $n_0+\langle n\rangle_{\theta,\zeta}$ and $T_{s0}+\langle T_s\rangle_{\theta,\zeta}$ evolve in time, where $\langle\cdot\rangle_{\theta,\zeta}$ denotes averaging over both angles.
The radial gradients of the angle-averaged perturbations enter the nonlinear advection terms, whereas the prescribed equilibrium gradients enter through explicit background-gradient terms.
Thus, profile evolution is represented by the time dependence of the angle-averaged perturbations, while the prescribed equilibrium functions and the coefficients defined from them remain fixed. 
Perpendicular thermal diffusion acts on the temperature perturbations $T_s$ rather than on the total temperatures $T_{s0}+T_s$.
It therefore tends to restore the reference temperature profiles even in the absence of explicit temperature sources.

The normalized pressure closure in Eq.~\eqref{eq:fields} should be distinguished from the expansion of physical pressure.
With temperature expressed in energy units, the physical pressure perturbation is $\widetilde P_s = T_{s0}^{\mathrm{phys}}\widetilde n +n_0^{\mathrm{phys}}\widetilde T_s +\widetilde n\widetilde T_s$, where tildes denote dimensional perturbations.
This expansion contains background-dependent coefficients and a quadratic density--temperature term. 
In contrast, the R6F closure $p=n+T_e+T_i$ is linear in the normalized perturbations.
Therefore, the coefficients of $n$ and $T_s$ in the normalized R6F closure should not be interpreted as the dimensional coefficients $T_{s0}^{\mathrm{phys}}$ and $n_0^{\mathrm{phys}}$ in the physical-pressure expansion.
Nonlinear advection and magnetic coupling are nevertheless retained in the evolution equations, allowing the axisymmetric profile perturbations and nonaxisymmetric fluctuations to interact.

\subsubsection{Time normalization, parallel derivatives, and Fourier representation}
Time is normalized to the poloidal Alfv\'en time $\tau_0=a/(\epsilon v_A)$, where $v_A$ is the reference Alfv\'en speed, so that $t=t_{\mathrm{phys}}/\tau_0$~\citep{Hazeltine1985,Yagi2005}.
For scalar fields $f$ and $g$, let $f_{mn}(r,t)$ denote the Fourier coefficient of $f$, with integer poloidal and toroidal mode numbers $m$ and $n$. 
The imaginary unit is $\ii$, with $\ii^2=-1$. 
The Poisson bracket, parallel derivatives, and Fourier expansion are defined as
\begin{align}
 [f,g]&=\frac{\partial f}{\partial r}\frac{1}{r}\frac{\partial g}{\partial\theta}
       -\frac{1}{r}\frac{\partial f}{\partial\theta}\frac{\partial g}{\partial r},
 &\nabla_{\parallel}^{(0)}&=\frac{\partial}{\partial\zeta}
              +\frac{1}{q_{\mathrm{eq}}(r)}\frac{\partial}{\partial\theta},\nonumber\\
 \nabla_\parallel f&=\nabla_\parallel^{(0)}f-[A,f],
 & f(r,\theta,\zeta,t)&=\sum_{m,n}f_{mn}(r,t)\exp[\ii(m\theta+n\zeta)] .
 \label{eq:operators-main}
\end{align}
Here $q_{\mathrm{eq}}(r)$ is the equilibrium safety factor.
The operator $\nabla_\parallel^{(0)}$ represents differentiation along the equilibrium magnetic-field lines, whereas the term $-[A,f]$ accounts for the perturbed magnetic field. 
For a real field, the Fourier coefficients satisfy $f_{-m,-n}=f_{mn}^*$, where the asterisk denotes complex conjugation.
The numerical representation therefore retains nonnegative toroidal mode numbers, with the negative-$n$ components determined by this symmetry. 
The Fourier index $n$ should be distinguished from the density perturbation $n(r,\theta,\zeta,t)$. 
With the Fourier convention in Eq.~\eqref{eq:operators-main}, the resonance condition is $m/q_{\mathrm{eq}}(r)+n=0$. 
For $q_{\mathrm{eq}}>0$, the $2/1$ magnetic island corresponds to the stored Fourier component $(m,n)=(-2,1)$.
Island labels such as $2/1$ use the unsigned ratio $|m|/|n|$, whereas ordered mode pairs retain their signs.

\subsubsection{Auxiliary operators}\label{sec:auxiliary-operators}
Let $X$ be a scalar field. 
The shorthand derivatives are defined as $\partial_r=\partial/\partial r$ and $\partial_y=r^{-1}\partial/\partial\theta$, and primes denote derivatives with respect to $r$. 
The perpendicular gradient is $\nabla_\perp X=\mathbf e_r\partial_r X +\mathbf e_\theta\partial_y X$, where $\mathbf e_r$ and $\mathbf e_\theta$ are cylindrical unit vectors.
We also define $\nabla_\perp^4=(\nabla_\perp^2)^2$.
The following operators describe $E\times B$ advection, curvature, the perpendicular Laplacian, and the background ion-pressure finite-Larmor-radius (FLR) correction:
\begin{equation}
\begin{aligned}
 D_t^\phi X&=\frac{\partial X}{\partial t}+[\phi,X],\\
 \mathcal K[X]&=[\Omega,X]=2(\sin\theta\,\partial_rX+\cos\theta\,\partial_yX),\\
 \nabla_\perp^2X&=\frac1r\partial_r(r\partial_rX)+\partial^2_y X,\\
 \mathcal P_i[X]&=\left(p''_{i0}-\frac{p'_{i0}}r\right)\partial_rX
 +p'''_{i0}X.
\end{aligned}
\label{eq:auxops}
\end{equation}
For an equilibrium profile $X_0(r)$, the equilibrium-field parallel derivative vanishes.
Equation~\eqref{eq:operators-main} therefore gives
\[
\nabla_\parallel X_0
=-[A,X_0]
=X_0'\partial_y A.
\]
Thus, the parallel-gradient terms $\nabla_\parallel(J_0+J)$ and $\nabla_\parallel(p_0+p)$ contain both equilibrium-gradient contributions and perturbation terms.
Accordingly, the parallel derivatives of the total current and pressure can be written as $\nabla_\parallel(J_0+J) = J_0'\partial_y A+\nabla_\parallel J$ and $\nabla_\parallel(p_0+p) = p_0'\partial_y A+\nabla_\parallel p$.

\subsubsection{Vorticity, magnetic flux, and parallel flow}
\label{sec:vorticity-flux-flow}
The generalized-vorticity equation includes ion perpendicular viscosity, neoclassical-flow terms, and finite-Larmor-radius (FLR) contributions.
The ion perpendicular-viscosity coefficient is $\mu_\perp^i$.
The switch $\sigma_{\mathrm{FLR}}$ controls the FLR terms in the general formulation.
The ion and electron neoclassical-viscosity coefficients, $\mu_i$ and $\mu_e$, are defined following Yagi \emph{et al.}~\citep{Yagi2005} and are treated as constants. 
The corresponding normalized flows are
\begin{equation}
 U_{pi}=v+\frac{q_{\mathrm{ref}}}{\epsilon}\frac{\partial F}{\partial r},\qquad U_{pe}=v+\delta J+\frac{q_{\mathrm{ref}}}{\epsilon}\frac{\partial(F-\delta p)}{\partial r}.
 \label{eq:neoclassical-flows}
\end{equation} 
Here $r_s$ denotes the radial location of the $q=2$ rational surface in the prescribed equilibrium, so that $q_{\mathrm{ref}}=q_{\mathrm{eq}}(r_s)=2$. 
The factor $q_{\mathrm{ref}}/\epsilon$ is held constant in the neoclassical terms. 
Both $U_{pi}$ and $U_{pe}$ are calculated from the evolved fields and are not independent variables. 

Equations~\eqref{eq:vort_full}, \eqref{eq:ohm_full}, \eqref{eq:vpar_full}, \eqref{eq:n_full}, \eqref{eq:te_full}, and~\eqref{eq:ti_full} present the six-field evolution equations without the additional selective-damping term, which is introduced separately in Sec.~\ref{sec:damped-psi21}.
With $m_e$ and $m_i$ denoting the electron and ion masses, respectively, the generalized-vorticity equation is written as 
\begin{equation}
\begin{aligned}
 D_t^\phi\nabla_\perp^2F
 ={}&-\nabla_\parallel(J_0+J)
     -{\cal K}[p]
     +\sigma_{\mathrm{FLR}}\delta\,([\nabla_\perp p_i;\nabla_\perp \phi]+\partial_y{\cal P}_i[\phi])
     +\mu_\perp^i\nabla_\perp^4F\\
 &-\mu_i\frac{q_{\mathrm{ref}}}{\epsilon}\frac{1}{r}\partial_r(rU_{pi})-\frac{m_e}{m_i}\mu_e\frac{q_{\mathrm{ref}}}{\epsilon}\frac{1}{r}\partial_r(rU_{pe}) .
\end{aligned}
\label{eq:vort_full}
\end{equation} 
The term $-\nabla_\parallel(J_0+J)$ contains coupling to both the equilibrium current gradient and current fluctuations.
Its nonlinear magnetic contribution is $+[A,J]$, which corresponds to the Maxwell-stress term in the generalized-vorticity equation.
The Reynolds-type contribution enters through the $E\times B$ advection in $D_t^\phi\nabla_\perp^2F$. 
Pressure fluctuations enter through the curvature term $-\mathcal K[p]$, while the background-FLR term $\sigma_{\mathrm{FLR}}\delta\partial_y\mathcal P_i[\phi]$ contains derivatives of the background ion-pressure profile $p_{i0}(r)$. 
The relation $[F,\nabla_{\perp}^2 F]-\nabla_{\perp} \cdot[\delta p_{i},\nabla_{\perp} F] =[\phi,\nabla_{\perp}^{2} F]-\delta [\nabla_{\perp} p_{i};\nabla_{\perp} \phi]$ is used, where $[\nabla_{\perp} p_{i};\nabla_{\perp} \phi] = \partial_{r} \nabla_{\perp} p_{i} \cdot  \partial_{y} \nabla_{\perp} \phi -\partial_{y} \nabla_{\perp} p_{i} \cdot \partial_{r} \nabla_{\perp} \phi$~\citep{Hazeltine1985}. 
Note that $\delta\partial_y\mathcal P_i[\phi]$ combines the linear contributions from the generalized-vorticity advection term $[\phi,\nabla_\perp^2 F]$ and the FLR term $\delta[\nabla_\perp p_i;\nabla_\perp\phi]$ when the equilibrium ion-pressure profile $p_{i0}(r)$ is included in the corresponding total fields.
These contributions are $-[\phi,\nabla_\perp^2(\delta p_{i0})]$ and $\delta[\nabla_\perp p_{i0};\nabla_\perp\phi]$, respectively.
Equation~\eqref{eq:vort_full} presents the general FLR formulation, including both the background-pressure correction and the nonlinear fluctuating-pressure contribution. 
In the simulations reported here, only the background-pressure correction $\sigma_{\mathrm{FLR}}\delta\partial_y\mathcal P_i[\phi]$ is retained, whereas the nonlinear fluctuating-pressure term $\delta[\nabla_\perp p_i;\nabla_\perp\phi]$ is omitted. 
Perpendicular viscosity diffuses generalized vorticity through $\mu_\perp^i\nabla_\perp^4F$.
The last two terms are proportional to the radial divergences $r^{-1}\partial_r(rU_{pi})$ and $r^{-1}\partial_r(rU_{pe})$ of the ion and electron neoclassical flows, respectively.

The generalized Ohm law describes the evolution of the magnetic-flux variable $A$ through ideal induction, parallel electron-pressure and thermal-force responses, electron inertia, and dissipative terms.
Here $\eta_\parallel$ is the parallel resistivity coefficient, and $\nu_J$ is the independently specified magnetic hyperdiffusion coefficient. 
The latter corresponds to an equivalent electron perpendicular-viscosity coefficient,
\[
\mu_\perp^e=\frac{\nu_J}{4\delta^2(m_e/m_i)},
\]
which is distinct from the electron neoclassical-viscosity coefficient $\mu_e$.
The electron-inertia coefficient is $d_e^2=\delta^2(m_e/m_i)I_e$, where $I_e=1$ retains electron inertia and $I_e=0$ omits it.
The coefficient $\alpha_T$ represents the electron thermal force.
The generalized Ohm law is written as
\begin{equation}
\begin{aligned}
 \frac{\partial}{\partial t}(A-d_e^2J)
 ={}&-\nabla_\parallel\phi
     +\delta\nabla_\parallel(p_{e0}+p_e)
     +\alpha_T\delta\nabla_\parallel(T_{e0}+T_e)\\
 &+d_e^2\left([\phi,J]-J'_0\partial_y\phi\right)
  +\left(\eta_\parallel J-\nu_J\nabla_\perp^2J\right)\\
 &+\delta\frac{m_e}{m_i}\mu_e U_{pe} .
\end{aligned}
\label{eq:ohm_full}
\end{equation}
The ideal-induction term $-\nabla_\parallel\phi =-\nabla_\parallel^{(0)}\phi+[A,\phi]$ contains the nonlinear contribution $[A,\phi]=-[\phi,A]$, which represents $E\times B$ advection of the magnetic-flux variable $A$ when moved to the left-hand side. 
The parallel electron-pressure and thermal-force responses are $\delta\nabla_\parallel(p_{e0}+p_e)$ and $\alpha_T\delta\nabla_\parallel(T_{e0}+T_e)$, respectively, including their background-gradient contributions. 
The electron-inertia contribution on the right-hand side can be written as $d_e^2[\phi,J_0+J]$, representing $E\times B$ advection of the total current. 
Resistive diffusion and magnetic hyperdiffusion are represented by $\eta_\parallel J$ and $-\nu_J\nabla_\perp^2J$, with $\nabla_\perp^2J=\nabla_\perp^4A$. 
The electron neoclassical contribution $\delta(m_e/m_i)\mu_e U_{pe}$ includes the pressure-gradient contribution to $U_{pe}$ in Eq.~\eqref{eq:neoclassical-flows}. 
An ordinary time derivative is used in Eq.~\eqref{eq:ohm_full} because the magnetic-flux and electron-inertia advection terms appear explicitly on the right-hand side. 
The ion-temperature perturbation enters the ideal-induction and electron-inertia terms in Eq.~\eqref{eq:ohm_full} through $\phi=F-\delta p_i=F-\delta_i n-\delta T_i$.

The parallel-velocity equation describes the evolution of $v$ through $E\times B$ advection, parallel pressure forces, neoclassical friction, and perpendicular and parallel diffusion.
The diffusion coefficients are $\nu_{v\perp}$ and $\nu_{v\parallel}$, respectively.
The coefficient $\nu_{v\perp}$ is specified independently of the ion perpendicular viscosity $\mu_\perp^i$. 
The equation is written as
\begin{equation}
\begin{aligned}
 D_t^\phi v
 ={}&-\nabla_\parallel(p_0+p)
     -\mu_i U_{pi}-\frac{m_e}{m_i}\mu_e U_{pe}\\
 &+\left[\nu_{v\perp}\nabla_\perp^2v
             +\nu_{v\parallel}(\nabla_\parallel^{(0)})^2v\right] .
\end{aligned}
\label{eq:vpar_full}
\end{equation}
The parallel pressure force $-\nabla_\parallel(p_0+p)$ includes the term $-p'_0\partial_y A$, which arises from the radial component of the perturbed magnetic field acting on the equilibrium pressure gradient. 
Through $p=n+T_e+T_i$, the parallel pressure-gradient term couples the evolution of $v$ to the density, electron-temperature, and ion-temperature perturbations. 
The ion and electron friction terms are $-\mu_i U_{pi}$ and $-(m_e/m_i)\mu_e U_{pe}$, respectively. 
The terms $\nu_{v\perp}\nabla_\perp^2v$ and $\nu_{v\parallel}(\nabla_\parallel^{(0)})^2v$ represent perpendicular diffusion of $v$ and parallel diffusion along the equilibrium magnetic field, respectively.

\subsubsection{Density, electron temperature, and ion temperature}
\label{sec:temperature-equations}
The density--pressure equation is derived by reducing the electron continuity equation while retaining the effect of magnetic compression. 
The evolved combination $n+\beta p$ results from eliminating the parallel magnetic-field perturbation using perpendicular pressure balance, as discussed in Appendix~\ref{app:electron-flutter}. 
Here $\eta_\perp$ is the perpendicular resistive coefficient, $\nu_{p\parallel}$ is the parallel diffusion coefficient acting on $p$, and $S_n$ is the particle source or sink.
The equation is written as
\begin{equation}
\begin{aligned}
 D_t^\phi(n+\beta p) ={}&-\beta\nabla_\parallel\left[v+\delta(J_0+J)\right]
     +\beta{\cal K}[\phi-\delta p_e]\\
 &+(n'_0+\beta p'_0)\partial_y\phi\\
 &-\beta\delta\,\frac{m_e}{m_i}\mu_e\frac{q_{\mathrm{ref}}}{\epsilon}\frac{1}{r}\partial_r(rU_{pe}) \\
 &+\left[\beta\eta_\perp\nabla_\perp^2p +\nu_{p\parallel}(\nabla_\parallel^{(0)})^2p\right]      +S_n .
\end{aligned}
\label{eq:n_full}
\end{equation}
Because $p=n+T_e+T_i$, the left-hand side of Eq.~\eqref{eq:n_full} couples the density perturbation to both temperature perturbations.
The parallel term includes the equilibrium-current-gradient contribution $-\beta\delta J_0'\partial_y A$, since $\nabla_\parallel J_0=J_0'\partial_y A$. 
The curvature term $\beta\mathcal K[\phi-\delta p_e]$ couples the density--pressure response to the electrostatic potential and electron-pressure perturbation through magnetic curvature. 
The term $(n'_0+\beta p'_0)\partial_y\phi$ describes $E\times B$ advection across the equilibrium density and pressure gradients.
The electron neoclassical term is proportional to the radial divergence $r^{-1}\partial_r(rU_{pe})$ of the electron neoclassical flow. 
The terms proportional to $\beta\eta_\perp$ and $\nu_{p\parallel}$ represent perpendicular diffusion and parallel diffusion along the equilibrium magnetic field, respectively.
Both diffusion terms act on the total-pressure perturbation $p$, rather than directly on $n$ or the evolved combination $n+\beta p$. 

The electron-temperature equation describes the coupled electron-temperature and density response, including thermal-force coupling, curvature, background-gradient advection, and thermal conduction.
It is written as
\begin{equation}
\begin{aligned}
 D_t^\phi\left(\frac{3}{2}T_e-\frac{\beta_e}{\beta}n\right)  ={}&-\beta_e\delta\alpha_T\nabla_\parallel(J_0+J) -\frac{5}{2}\delta\beta_e{\cal K}[T_e] +\mathcal{M}_e\partial_y\phi\\
 &+\left\{\epsilon^2\chi_{e\parallel}\left[  (\nabla_\parallel^{(0)})^2T_e       +T'_{e0}\nabla_\parallel^{(0)}\partial_yA\right] +{\cal R}_e^B\right\}\\
 &+\chi_{e\perp}\nabla_\perp^2T_e +\frac{3}{2}\nu_T(T_i-T_e)   +S_{T_e} - \frac{\beta_e}{\beta} S_n.
\end{aligned}
\label{eq:te_full}
\end{equation}
The electron-temperature equation couples to the current through $-\beta_e\delta\alpha_T\nabla_\parallel(J_0+J)$ and to curvature through $-(5/2)\delta\beta_e{\cal K}[T_e]$.
The background-gradient advection coefficients for electrons and ions are defined by
\begin{equation}
 \mathcal{M}_s
 = \frac{3}{2}T'_{s0}
 - \frac{\beta_s}{\beta}n'_0,
 \qquad s=e,i.
 \label{eq:temperature_gradient_coefficients}
\end{equation}
The terms $\mathcal{M}_e\partial_y\phi$ and $\mathcal{M}_i\partial_y\phi$ represent the $E\times B$ background-gradient advection terms in the electron- and ion-temperature equations, respectively. 
Each coefficient includes the corresponding equilibrium temperature gradient and a density-gradient contribution arising from the coupled density--temperature variable on the left-hand side.

The dimensionless electron parallel and perpendicular thermal-diffusion coefficients are $\chi_{e\parallel}$ and $\chi_{e\perp}$, respectively.
Because parallel and perpendicular lengths are normalized to $R_0=a/\epsilon$ and $a$, respectively, the corresponding diffusion operators are multiplied by $\epsilon^2\chi_{e\parallel}$ and $\chi_{e\perp}$.
The terms inside the square brackets multiplied by $\epsilon^2\chi_{e\parallel}$ represent parallel heat conduction along the equilibrium magnetic field and its linear correction due to the perturbed magnetic field crossing the equilibrium electron-temperature gradient. 
The quantity ${\cal R}_e^B$, defined in Appendix~\ref{app:fullB-heat}, contains the nonlinear magnetic-field corrections to this operator.
Section~\ref{subsubsec:fullB_heat} specifies which parallel heat-conduction terms are retained in the simulations.
Table~\ref{tab:nonlinear-parameters} lists the coefficient values, including $\chi_{e\parallel}$ and its effective operator multiplier $\epsilon^2\chi_{e\parallel}$.
The term $(3/2)\nu_T(T_i-T_e)$ represents electron--ion temperature exchange, with $\nu_T$ denoting the exchange coefficient.
The quantity $S_{T_e}$ is the prescribed electron-temperature source or sink. 

The ion-temperature equation evolves the corresponding combination of $T_i$ and $n$, but does not contain the explicit thermal-force coupling to the parallel current found in the electron-temperature equation. 
The coefficient $\sigma_i$ controls the linear magnetic-perturbation correction to parallel ion heat conduction: $\sigma_i=1$ retains this term, whereas $\sigma_i=0$ omits it.
The ion-temperature equation is written as
\begin{equation}
\begin{aligned}
 D_t^\phi\left(\frac{3}{2}T_i-\frac{\beta_i}{\beta}n\right)
 ={}&\frac{5}{2}\delta\beta_i{\cal K}[T_i]
     +\mathcal{M}_i\partial_y\phi\\
 &+\left\{\epsilon^2\chi_{i\parallel}\left[
       (\nabla_\parallel^{(0)})^2T_i
       +\sigma_iT'_{i0}\nabla_\parallel^{(0)}\partial_yA\right]
       +{\cal R}_i^B\right\}\\
 &+\chi_{i\perp}\nabla_\perp^2T_i
  +\frac{3}{2}\nu_T(T_e-T_i)
  +S_{T_i}  - \frac{\beta_i}{\beta} S_n.
\end{aligned}
\label{eq:ti_full}
\end{equation}
In the ion-temperature equation, $(5/2)\delta\beta_i{\cal K}[T_i]$ represents the curvature response and $\mathcal{M}_i\partial_y\phi$ supplies background-gradient advection, including the ion-temperature-gradient contribution.
The parallel heat-conduction operator includes conduction along the equilibrium magnetic field, the linear magnetic-field correction controlled by $\sigma_i$, and the nonlinear magnetic-field corrections contained in ${\cal R}_i^B$.
The term $\chi_{i\perp}\nabla_\perp^2T_i$ represents perpendicular thermal diffusion. 
Electron--ion temperature exchange and the prescribed source or sink are $(3/2)\nu_T(T_e-T_i)$ and $S_{T_i}$, respectively.
The resulting $T_i$ perturbation couples to $p$ and $\phi$ through Eq.~\eqref{eq:fields}.

For both species, $\mathcal{M}_s\partial_y\phi =\mathcal{M}_s\partial_yF -\delta_i\mathcal{M}_s\partial_y n -\delta\mathcal{M}_s\partial_yT_i$, as follows from $F=\phi+\delta_i n+\delta T_i$.
This identity expresses the same $E\times B$ background-advection term in terms of the generalized potential $F$; it does not introduce an additional diamagnetic-advection term.

\subsubsection{Parallel heat-conduction terms used in the simulations}
\label{subsubsec:fullB_heat}

The parallel heat-conduction operators used in the simulations retain diffusion along the equilibrium magnetic field for both species and a linear magnetic-perturbation correction for electrons. 
The nonlinear magnetic-field corrections to parallel heat conduction are omitted by setting ${\cal R}_e^B={\cal R}_i^B=0$, and the linear ion correction is omitted by setting $\sigma_i=0$. 
For prescribed coefficients $\chi_{s\parallel}$ satisfying $\nabla_\parallel^{(0)}\chi_{s\parallel}=0$, the retained conduction terms in Eqs.~\eqref{eq:te_full} and~\eqref{eq:ti_full} are
\begin{align*}
{\cal C}_{\parallel,e}^{\mathrm{used}}
&= \epsilon^2\chi_{e\parallel}\left[ (\nabla_\parallel^{(0)})^2 T_e  + T'_{e0}\nabla_\parallel^{(0)}\partial_y A  \right],\\
{\cal C}_{\parallel,i}^{\mathrm{used}} &= \epsilon^2\chi_{i\parallel}(\nabla_\parallel^{(0)})^2 T_i \qquad (\sigma_i=0).
\end{align*}
The electron correction proportional to $T'_{e0}$ accounts for the perturbed magnetic field crossing the equilibrium electron-temperature gradient.
These omissions are specific to the parallel heat-conduction operators; nonlinear magnetic coupling through $[A,\cdot]$ is retained in the other evolution equations. 
Appendix~\ref{app:fullB-heat} gives the full expansion of the parallel heat-conduction operator and classifies the omitted terms by their order in perturbation amplitude.

Table~\ref{tab:model-coefficients} summarizes the model coefficients, source and sink terms, and retention switches.
\begin{table}[htbp]\centering\small
\caption{Coefficients and retention switches in the six-field equations. The numerical values used in the nonlinear simulations are listed in Sec.~\ref{sec:nonlinear-setup}.} \label{tab:model-coefficients}
\begin{tabular}{@{}p{0.28\linewidth}p{0.67\linewidth}@{}}\toprule
Symbol & Definition \\\midrule
$\mu_\perp^i$ & Ion perpendicular viscosity; coefficient of $\nabla_\perp^4F$.\\
$\eta_\parallel,\eta_\perp$ & Parallel and perpendicular resistivities; coefficients of $J$ and $\beta\nabla_\perp^2p$, respectively.\\
$\nu_J,\nu_{v\perp}$ & Coefficients of magnetic-flux hyperdiffusion and perpendicular diffusion of parallel velocity, respectively.
The equivalent electron perpendicular viscosity satisfies $\nu_J=4\mu_\perp^e\delta^2(m_e/m_i)$.
The coefficient $\nu_{v\perp}$ is specified independently of $\mu_\perp^i$.\\
$\nu_{v\parallel},\nu_{p\parallel}$ & Additional effective parallel-diffusion coefficients acting on $v$ and $p$, respectively.\\
$\chi_{s\parallel},\chi_{s\perp}$ & Dimensionless parallel and perpendicular thermal-diffusion coefficients for species $s=e,i$. Their operator multipliers are $\epsilon^2\chi_{s\parallel}$ and $\chi_{s\perp}$, respectively.\\
$\nu_T$ & Electron--ion temperature-exchange rate in Eqs.~\eqref{eq:te_full} and~\eqref{eq:ti_full}; distinct from an electron collision frequency.\\
$\alpha_T$ & Electron thermal-force coefficient.\\
$\mu_i,\mu_e$ & Ion and electron neoclassical-viscosity coefficients.\\
$d_e^2=\delta^2(m_e/m_i)I_e$ & Electron-inertia coefficient; $I_e=1$ retains the term and $I_e=0$ omits it.\\
$\sigma_{\mathrm{FLR}}$ & FLR retention switch (1: on; 0: off).
It multiplies both FLR terms in Eq.~\eqref{eq:vort_full};
the simulations retain only the background-ion-pressure correction.\\
$\sigma_i$ & Retention coefficient for the linear ion magnetic-conduction term: 1 retained, 0 omitted.\\
${\cal R}_s^B$ & Nonlinear magnetic-field correction to parallel heat conduction; complete form in Eq.~\eqref{eq:fullB}. Complete ion conduction also requires $\sigma_i=1$.\\
$S_n,S_{T_e},S_{T_i}$ & Prescribed source or sink terms in the coupled density and temperature equations.\\
\bottomrule\end{tabular}
\end{table}

\subsubsection{Formal energy balance}
\label{sec:energy-balance}

A central property of the full R6F formulation is that the conservative energy-exchange terms cancel exactly when the six component energy balances are summed, thereby conserving the total quadratic perturbation energy under these exchanges. 
For the component system derived in Appendix~\ref{app:yagi-energy}, let $h$ and $s$ denote the normalized quadratic perturbation-energy density and signed dissipative power density, respectively.
Define the volume integral by $\langle f\rangle=\int_{\mathcal V} f\,dV$, where $dV=r\,dr\,d\theta\,d\zeta$ and a constant geometric factor is absorbed into the normalization. 
The integrated perturbation energy and dissipative contribution are $H=\langle h\rangle$ and $S=\langle s\rangle$.
For $\nu_{v\parallel}=\nu_{p\parallel}=\nu_T=0$ and in the absence of boundary power, explicit sources, and selective magnetic damping, summing the six component balances in Eqs.~\eqref{eq:yagi26}--\eqref{eq:yagi31} yields the formal perturbation-energy balance
\begin{equation}
 \frac{dH}{dt}=S+W_{\rm eq},
 \label{eq:energy-functional}
\end{equation}
where $W_{\rm eq}$, defined explicitly in Eq.~\eqref{eq:yagi-weq}, is the signed work rate on the perturbations associated with the prescribed equilibrium gradients.
Positive $W_{\rm eq}$ represents energy input to $H$, whereas negative $W_{\rm eq}$ represents energy removal from $H$.
The equilibrium energy reservoir is not evolved. 
Unlike the particle and temperature fluxes defined in Sec.~\ref{sec:diagnostic-flux}, $W_{\rm eq}$ is a volume-integrated energy-transfer term rather than a radial transport flux.
For spatially uniform equilibrium profiles, $W_{\rm eq}=0$.
With $S=0$ as well, the full R6F continuum equations conserve the total quadratic perturbation energy $H$ exactly under the stated assumptions.
The corresponding energy density $h$ and signed dissipative power density $s$ are defined as
\begin{equation}
 \begin{aligned}
 h={}&\frac{1}{2}|\nabla_\perp F|^2+\frac{1}{2}|\nabla_\perp A|^2
       +\frac{d_e^2}{2}J^2+\frac{1}{2}v^2+\frac{1}{2}p^2+\frac{1}{2\beta}n^2
       +\frac{3}{4\beta_e}T_e^2+\frac{3}{4\beta_i}T_i^2,\\
 s={}&-\mu_\perp^i|\nabla_\perp^2F|^2-\eta_\parallel J^2
       -\eta_\perp|\nabla_\perp p|^2\\
    &-\nu_J|\nabla_\perp J|^2-\nu_{v\perp}|\nabla_\perp v|^2\\
    &-\mu_i|U_{pi}|^2-\frac{m_e}{m_i}\mu_e|U_{pe}|^2\\
     &-\frac{\epsilon^2\chi_{e\parallel}}{\beta_e}|\nabla_\parallel T_e|^2
       -\frac{\chi_{e\perp}}{\beta_e}|\nabla_\perp T_e|^2
       -\frac{\epsilon^2\chi_{i\parallel}}{\beta_i}|\nabla_\parallel T_i|^2
       -\frac{\chi_{i\perp}}{\beta_i}|\nabla_\perp T_i|^2.
 \end{aligned}
 \label{eq:energy-density}
\end{equation}
The four-field energy structure is discussed in Ref.~\citep{Hazeltine1985}.
The contributions to $h$ are the generalized-potential term $|\nabla_\perp F|^2/2$, magnetic energy $|\nabla_\perp A|^2/2$, electron inertia $d_e^2J^2/2$, parallel-flow energy $v^2/2$, and the weighted pressure, density, and temperature squares.
This is a perturbation energy, not the equilibrium thermal-energy density.
Because $F$ includes ion pressure, its contribution is not the kinetic energy of the electrostatic $E\times B$ flow alone.
The scalar $s$ gives the dissipative change in model energy per unit volume and time; it is distinct from the species index and the source terms.
For positive $\beta_e,\beta_i$ and non-negative dissipative coefficients, each term in $s$ is non-positive.
Thus $-s$ is the dissipation rate per unit volume.
The terms in $S$ are sinks of the quadratic perturbation energy $H$, not transfers between its retained components.
Resistive and viscous dissipation would generate heat in a full thermal-energy balance, but the temperature equations here contain no compensating Ohmic or viscous heating terms.
Thermal diffusion reduces the squared temperature perturbations even without a net heat flux through the boundary.
Thus, $-S$ is the dissipation rate of the quadratic perturbation energy $H$, not the net loss rate of total physical plasma energy from the domain. 

All simulations reported here use $\mu_i=\mu_e=0$, $\nu_{v\parallel}=\nu_{p\parallel}=\nu_T=0$, and $S_n=S_{T_e}=S_{T_i}=0$ (Table~\ref{tab:nonlinear-parameters}).
Consequently, the neoclassical-friction, additional parallel-diffusion, temperature-exchange, and source terms vanish.
The nonzero coefficients $\mu_\perp^i$, $\nu_{v\perp}$, and $\nu_J$ account for perturbation-energy dissipation through ion perpendicular viscosity, perpendicular diffusion of the parallel velocity, and magnetic hyperdiffusion, respectively. 
The implemented simulation equations nevertheless differ from the equations used to derive the formal energy balance in two respects.
First, the formal temperature balance uses complete parallel heat conduction along the perturbed magnetic field, whereas the simulations use the truncated operators specified in Sec.~\ref{subsubsec:fullB_heat}.
Second, the formal FLR cancellation assumes the complete FLR structure in Eq.~\eqref{eq:vort_full}, whereas the simulations retain only the background-pressure FLR correction.
Because of these two truncations, Eq.~\eqref{eq:energy-functional} does not apply directly to the equations used in the simulations.
In addition, selective damping of the fundamental $2/1$ magnetic component introduces an energy sink in the damped calculation without directly transferring energy to another evolved field.
Its direct contribution is $\left.dH/dt\right|_{\mathrm d}=-2\gamma_{\mathrm d}H_{A,\mathrm d}\leq0$, where $\gamma_{\mathrm d}$ is the damping rate in normalized time and $H_{A,\mathrm d}$ is the magnetic and electron-inertia part of $H$ associated with the damped mode and its conjugate (Sec.~\ref{sec:damped-psi21}).
This additional sink is not included in Eq.~\eqref{eq:energy-functional}. 
The formal conservation property is a feature of the model formulation, not a demonstration of exact energy conservation in these driven, dissipative, truncated numerical calculations.
Establishing a closed numerical energy budget for the implemented equations would require accounting for the retained operators and their discretization.

\FloatBarrier
\subsection{Analysis methods and definitions}
\label{sec:diagnostics}

The Fourier decomposition, radial profiles, and transport diagnostics use the fixed coordinates of the original equilibrium for each case.
In the circular cross-section coordinates used here, surfaces of constant $r$ are the original equilibrium magnetic flux surfaces.
The diagnostic surfaces are not reconstructed from the evolving magnetic field.
Poincar\'e sections are constructed by tracing field lines of the total magnetic field, including magnetic perturbations, in the same fixed coordinate system.

The fluctuation activity is characterized using quadratic measures of the generalized potential $F=\phi+\delta p_i$, rather than the electrostatic potential $\phi$.
For each Fourier component $F_{mn}(r,t)$, the mode-resolved measure $E_F(m,n,t)$ is obtained by integrating $(|\partial_r F_{mn}|^2+m^2|F_{mn}|^2/r^2)/2$ over radius with the weight $r$.
The integral is multiplied by two for $n>0$ to account for the conjugate negative-$n$ modes.
Summing over poloidal mode numbers gives the toroidal spectrum $E_F(n,t)$.
Applying the same construction to the magnetic-flux variable $A\equiv\psi$ defines $E_A(m,n,t)$ and its toroidal spectrum $E_A(n,t)$.
The quantities $E_F$ and $E_A$ correspond to the generalized-potential and magnetic-energy components of the total quadratic perturbation energy defined in Eq.~\eqref{eq:energy-density}, up to a common factor from angular integration. 
Time arguments are omitted from plot labels where unambiguous, and a.u. denotes arbitrary plotting units.

\subsubsection{\texorpdfstring{$E\times B$}{E x B} particle and temperature fluxes}
\label{sec:diagnostic-flux}

The angular average $\langle\cdot\rangle_{\theta,\zeta}$ is evaluated at fixed $r$ and $t$ with uniform weighting in both angles. 
Radial $E\times B$ transport is characterized by correlations between the radial $E\times B$ velocity and the density or temperature perturbations.
The radial velocity is $v_{Er}=-(1/r)\partial\phi/\partial\theta$. 
The particle and species-temperature fluxes are defined as
\begin{equation}
 \Gamma_n(r,t)=\langle nv_{Er}\rangle_{\theta,\zeta},\qquad
 q_s(r,t)=\langle T_s v_{Er}\rangle_{\theta,\zeta},
 \qquad s=i,e.
 \label{eq:flux}
\end{equation}
Here $n$ and $T_s$ are the perturbations defined in Sec.~\ref{sec:fields-normalization}.
Using the corresponding total fields would yield the same fluxes because $\langle v_{Er}\rangle_{\theta,\zeta}=0$. 
Unsubscripted brackets in Sec.~\ref{sec:energy-balance} instead denote a volume integral. 
In the numerical diagnostic, the same fluctuation correlations are evaluated as sums over the stored Fourier spectrum \citep{Todoroki2023PFR}.
Positive values of $\Gamma_n$ and $q_s$ correspond to outward $E\times B$ transport across the original equilibrium flux surfaces, not across the instantaneous perturbed magnetic surfaces. 
With the normalized pressure closure $p_s=T_s+(\beta_s/\beta)n$, the corresponding $E\times B$ pressure flux is $\langle p_s v_{Er}\rangle_{\theta,\zeta} =(\beta_s/\beta)\Gamma_n+q_s$. 
These diagnostics include only $E\times B$ fluctuation correlations; they do not include magnetic-flutter transport.
The quantity $q_s$ characterizes radial $E\times B$ transport of the normalized temperature perturbation and should not be interpreted as a physical heat flux. 

\subsubsection{Magnetic-flux self-bispectrum and bicoherence}
\label{sec:diagnostic-bicoherence}

To identify candidate nonlinear couplings among magnetic-flux Fourier components, three-wave correlations are evaluated using the self-bispectrum and bicoherence of $A$. 
Let $\mathbf{k}_j=(m_j,n_j)$ ($j=1,2,3$) label a Fourier mode.
For both diagnostics, $A(\mathbf{k}_j,t)$ denotes the complex Fourier amplitude averaged over the selected radial interval.
The explicit time dependence is omitted below for brevity. 
For a sum interaction, $\mathbf{k}_3=\mathbf{k}_1+\mathbf{k}_2$ and $B_{\mathrm{sum}}=\langle A(\mathbf{k}_1)A(\mathbf{k}_2)A^*(\mathbf{k}_3)\rangle_t$.
For a difference interaction, $\mathbf{k}_3=\mathbf{k}_1-\mathbf{k}_2$ and $B_{\mathrm{diff}}=\langle A(\mathbf{k}_1)A^*(\mathbf{k}_2)A^*(\mathbf{k}_3)\rangle_t$.
For either interaction, the bispectrum $B_{123}$ denotes the corresponding $B_{\mathrm{sum}}$ or $B_{\mathrm{diff}}$, and $\langle\cdot\rangle_t$ denotes averaging over the sampled times within the analysis window.
The squared bicoherence is defined by normalizing the squared bispectrum magnitude:
\begin{equation}
 b^2_{123}=\frac{|B_{123}|^2}
 {\langle |A(\mathbf{k}_1)A(\mathbf{k}_2)|^2\rangle_t
  \langle |A(\mathbf{k}_3)|^2\rangle_t} .
 \label{eq:bicoherence}
\end{equation}
The bispectrum magnitude $|B_{123}|$ depends on both modal amplitudes and relative phases.
The squared bicoherence $b^2_{123}$ quantifies the normalized correlation among the three Fourier components and ranges from zero to one when the denominator is nonzero. 
Neither diagnostic alone determines the rate or direction of nonlinear energy transfer or establishes causality \citep{Itoh2005Bicoherence,Nagashima2006,Yamada2010}.

\section{Nonlinear simulation results}
\label{sec:results}
\subsection{Simulation parameters and resonant-surface configuration}
\label{sec:nonlinear-setup}

The prescribed density and temperature profiles are expressed in terms of the normalized quantities $\bar n(r)$ and $\Theta_s(r)$ defined in Sec.~\ref{sec:fields-normalization}, where $s=e,i$ and $0\leq r\leq 1$. 
The density profile is
\begin{equation}
  \bar n(r) = (1-r^2)^{p_n},
  \label{eq:initial_density_profile}
\end{equation}
where $p_n$ is the density-profile exponent.
The electron- and ion-temperature profiles are
\begin{equation}
  \Theta_s(r)
  =
  \frac{
    \tanh\!\left(\dfrac{1-r_{0,T_s}}{\Delta_{T_s}}\right)
    -
    \tanh\!\left(\dfrac{r-r_{0,T_s}}{\Delta_{T_s}}\right)
  }{
    \tanh\!\left(\dfrac{1-r_{0,T_s}}{\Delta_{T_s}}\right)
    +
    \tanh\!\left(\dfrac{r_{0,T_s}}{\Delta_{T_s}}\right)
  },
  \qquad s=e,i.
  \label{eq:initial_temperature_profile}
\end{equation}
Here, $r_{0,T_s}$ specifies the location of the maximum absolute temperature gradient, and $\Delta_{T_s}$ is the dimensionless radial width parameter of the transition.
The reference nonlinear case uses $p_n=2$, $r_{0,T_e}=r_{0,T_i}=0.50$,  $\Delta_{T_e}=0.20$, and $\Delta_{T_i}=0.10$.
These expressions satisfy $\bar n(0)=\Theta_e(0)=\Theta_i(0)=1$ and $\bar n(1)=\Theta_e(1)=\Theta_i(1)=0$.
Equation~\eqref{eq:bgnorm} converts these profiles to the internally normalized backgrounds.

The equilibrium safety-factor profile is prescribed as
\begin{equation}
 \begin{aligned}
 q_{\mathrm{eq}}(r)=q_1\left[1+\left(\frac{r}{r_s}\right)^2\right]^{b_q}+q_2, \qquad q_1=\frac{q_{\mathrm{ref}}-q_0}{2^{b_q}-1},\qquad q_2=q_0-q_1 .
 \end{aligned}
 \label{eq:qprofile-analytic}
\end{equation}
Here $q_0=q_{\mathrm{eq}}(0)$ is the safety factor at the magnetic axis, $q_{\mathrm{ref}}=q_{\mathrm{eq}}(r_s)$ is the safety factor at $r=r_s$, and $b_q$ determines the shape of the profile.
In the reference case, $q_0=1$, $q_{\mathrm{ref}}=2$, $r_s=0.6$, and $b_q=1$.
These parameters give $q_1=1$ and $q_2=0$, so that the reference safety-factor profile reduces to
\begin{equation}
 q_{\mathrm{eq}}(r)=1+\left(\frac{r}{r_s}\right)^2,
 \qquad r_s=0.6\quad\text{(reference case)} .
 \label{eq:qprofile-quadratic}
\end{equation}
The $q=2$ surface is therefore located at $r=0.6$, which is $0.10$ in normalized radius outward from the location of the steepest initial ion-temperature gradient at $r_{0,T_i}=0.50$.
The radial location $r_s$ and the ion-temperature-profile width parameter $\Delta_{T_i}$ are specified independently.
\suppressfloats[t]
\begin{figure}[htbp]
\centering
  \includegraphics[width=0.46\textwidth,height=0.68\textheight,keepaspectratio]{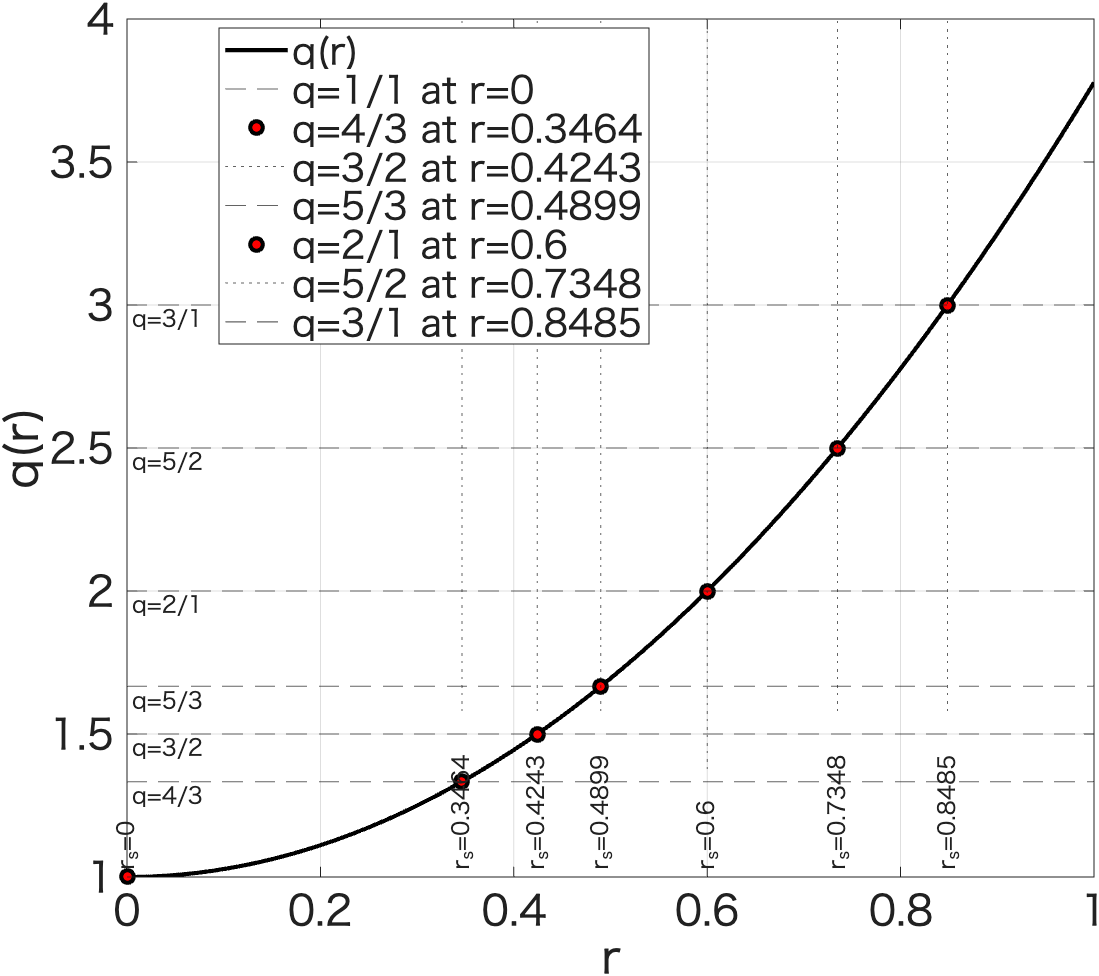}\\[-1pt]
  {\small (a) Safety-factor profile}\\[3pt]
\begin{tabular}{cc}
  \includegraphics[width=0.46\textwidth,height=0.68\textheight,keepaspectratio]{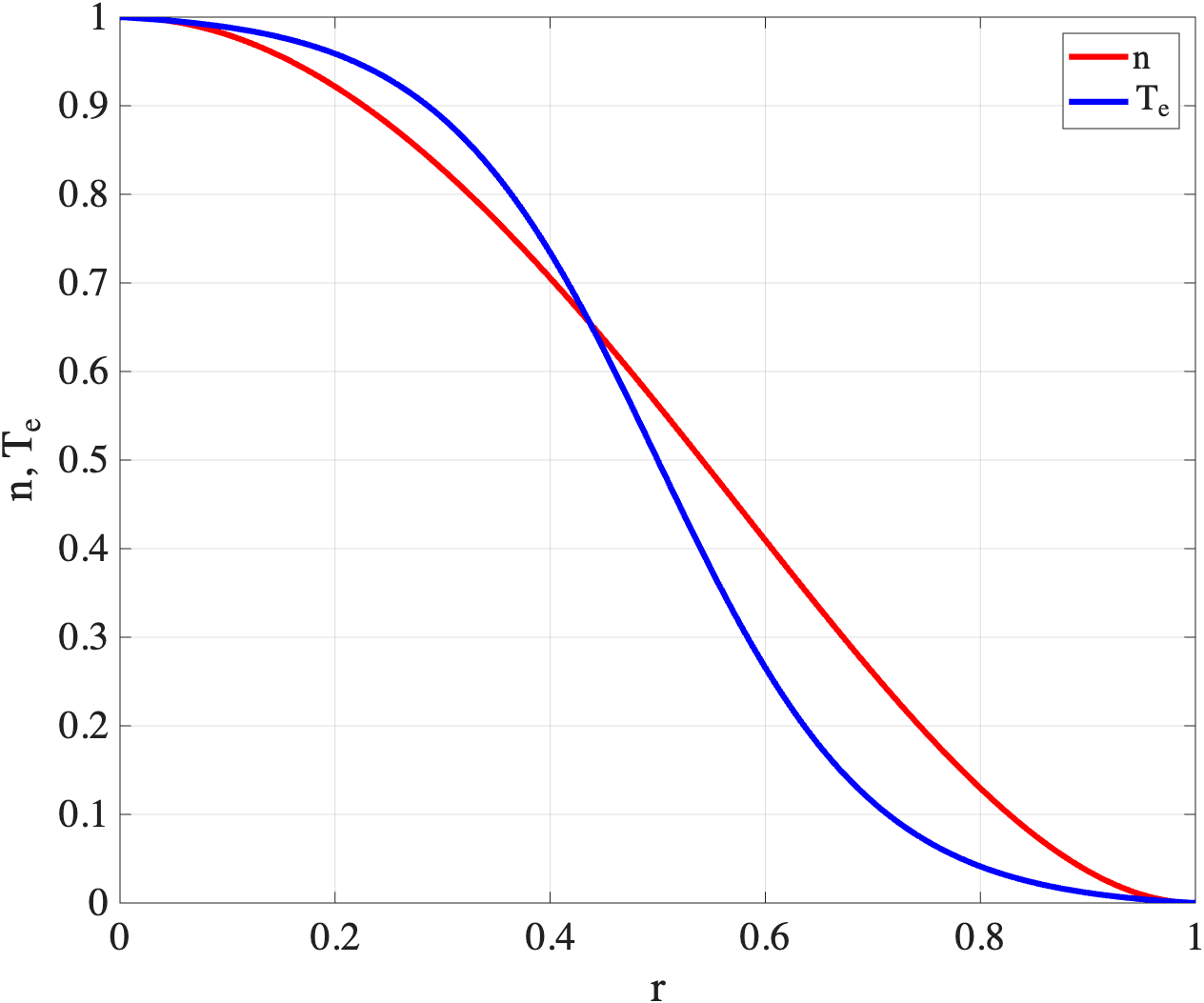}
  &
  \includegraphics[width=0.46\textwidth,height=0.68\textheight,keepaspectratio]{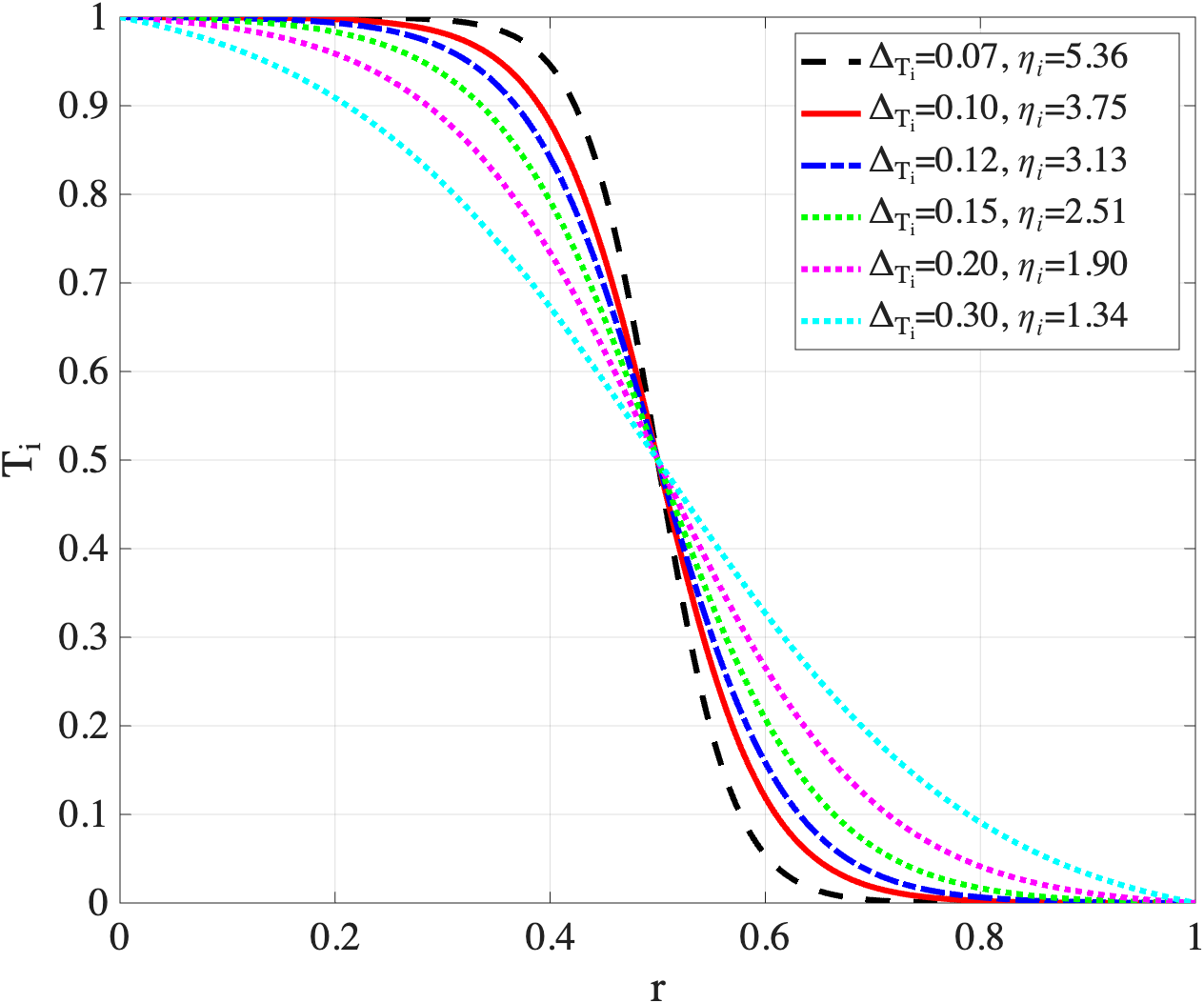}\\[-1pt]
  {\small (b) Density and electron temperature} & {\small (c) Ion-temperature-width scan}
\end{tabular}
  \caption{Equilibrium and initial profiles: (a) reference safety-factor profile, (b) reference density and electron-temperature profiles, and (c) six of the nine ion-temperature profiles used in the width scan.
  The density and temperature profiles are normalized to unity at $r=0$.
  The labels $n$, $T_e$, and $T_i$ denote the normalized background profiles $\bar n$, $\Theta_e$, and $\Theta_i$ defined in Eqs.~\eqref{eq:initial_density_profile} and~\eqref{eq:initial_temperature_profile}, rather than the evolved perturbations.
  The radial coordinate is $r=r_{\mathrm{phys}}/a$; the legend in panel (c) gives $\eta_i=L_n/L_{T_i}$ evaluated at $r=0.5$.}
  \label{fig:1}
\end{figure}

Figure~\ref{fig:1} shows the prescribed safety-factor profile and the normalized density and temperature profiles.
In the reference equilibrium, $q_{\rm eq}(0)=1$ and $q_{\rm eq}(r)>1$ for $r>0$, so no $q=1$ rational surface exists outside the magnetic axis.
In addition to the $q=2$ surface, the rational surfaces indicated in Fig.~\ref{fig:1}(a) are at $r=0.3464$ for $q=4/3$, $r=0.4243$ for $q=3/2$, $r=0.4899$ for $q=5/3$, $r=0.7348$ for $q=5/2$, and $r=0.8485$ for $q=3$.

Radial derivatives are discretized using finite differences, the poloidal and toroidal dependencies are represented by Fourier modes, and time integration uses a semi-implicit predictor--corrector scheme.
Table~\ref{tab:nonlinear-parameters} summarizes the physical parameters, model choices, spatial resolution, and time integration settings of the reference case.
The global radial domain extends from the magnetic axis to the plasma boundary, and the reference simulation is continued to $t=6000$ in normalized time, covering several burst--relaxation cycles beyond initial saturation.
No external particle or temperature sources are imposed.
The axisymmetric $(m,n)=(0,0)$ components are retained throughout the calculation, allowing the total density and temperature profiles to evolve through nonlinear transport and diffusion of the perturbations.
At $r=1$, all six evolved fields satisfy homogeneous Dirichlet boundary conditions, while regularity at the magnetic axis is imposed by setting the $m\ne0$ components to zero and the radial derivatives of the $m=0$ components to zero at $r=0$.
\begin{table}[htbp]\centering\small
\caption{Model parameters and numerical settings of the reference case.
Transport coefficients are prescribed constants, except that the equivalent electron perpendicular viscosity $\mu_\perp^e$ is derived from $\nu_J$.
Radius and time follow the normalization in Sec.~\ref{sec:equations}.}
\label{tab:nonlinear-parameters}
\begin{tabular}{@{}p{0.37\linewidth}p{0.58\linewidth}@{}}\toprule
Quantity & Value or setting\\\midrule
Model and evolved fields & Nonlinear R6F, $(F,A,v,n,T_e,T_i)$.\\
Pressure parameters & $\beta_i=\beta_e=0.004$; $\beta=0.008$.\\
Geometry and electron inertia & $a=1.0\,\mathrm{m}$, $\epsilon=0.33$, $\delta=0.01$, $m_e/m_i=1/1836$, $I_e=1$.\\
Resistive coefficients & $\eta_\parallel=10^{-5}$; $\eta_\perp=1.25\times10^{-3}$.\\
Perpendicular dissipation & $\mu_\perp^i=10^{-5}$, $\nu_J=10^{-10}$, $\nu_{v\perp}=10^{-5}$.\\
Equivalent electron viscosity & $\mu_\perp^e=4.59\times10^{-4}$, using the coefficient relation in Sec.~\ref{sec:vorticity-flux-flow}.\\
Additional parallel diffusion & $\nu_{v\parallel}=\nu_{p\parallel}=0$.\\
Parallel heat-diffusion coefficients & $\chi_{e\parallel}=1/\epsilon^2\simeq9.18274$; $\chi_{i\parallel}=0.01/\epsilon^2\simeq0.0918274$.\\
Effective parallel multipliers & $\epsilon^2\chi_{e\parallel}=1$; $\epsilon^2\chi_{i\parallel}=0.01$.\\
Perpendicular heat diffusion & $\chi_{e\perp}=\chi_{i\perp}=10^{-5}$.\\
Thermal force / temperature exchange & $\alpha_T=0.71$; $\nu_T=0$.\\
Neoclassical viscosity & $\mu_i=\mu_e=0$; all neoclassical friction terms vanish.\\
Curvature and FLR correction & Curvature retained; $\sigma_{\mathrm{FLR}}=1$.
Only the background-ion-pressure FLR correction is included in the simulations.\\
Conduction truncation & $\sigma_i=0$, ${\cal R}_e^B={\cal R}_i^B=0$.\\
Sources and external perturbation & $S_n=S_{T_e}=S_{T_i}=0$; no radiative loss or imposed RMP.\\
Safety-factor profile & $q_0=1$, $q_{\mathrm{ref}}=2$, $b_q=1$, $r_s=0.6$; comparison cases $r_s=0.5,0.7$.\\
Density and temperature profiles & $p_n=2$; $r_{0,T_e}=r_{0,T_i}=0.5$; $\Delta_{T_e}=0.2$, $\Delta_{T_i}=0.1$.\\
Radial mesh & 513 intervals, $\Delta r=1/513$; 514 nodes including both boundaries.\\
Angular grid & $N_\theta=384$ poloidal and $N_\zeta=192$ toroidal collocation points; spectral dealiasing enabled.\\
Retained toroidal modes & $0\le n\le64$; negative-$n$ modes follow from complex conjugacy.\\
Time step and final time & $\Delta t=0.005$, $t_{\max}=6000$.\\
\bottomrule
\end{tabular}
\end{table}

To examine the dependence of linear growth on the initial ion-temperature gradient, the width parameter $\Delta_{T_i}$ is varied while keeping the other equilibrium profiles unchanged.
Nine values of $\Delta_{T_i}$ are considered (0.07, 0.08, 0.09, 0.10, 0.11, 0.12, 0.15, 0.20, and 0.30), with $\Delta_{T_i}=0.10$ corresponding to the reference case.
The ion-temperature-gradient strength is characterized by $\eta_i=L_n/L_{T_i}$ evaluated at $r=0.5$, where the absolute ion-temperature gradient is largest.
The normalized inverse gradient lengths are calculated from the initial equilibrium profiles as $a/L_n=-\mathrm{d}\ln n_0/\mathrm{d}r$ and $a/L_{T_i}=-\mathrm{d}\ln T_{i0}/\mathrm{d}r$.
Because varying $\Delta_{T_i}$ changes both the ion-temperature gradient and the ion-pressure gradient, this scan does not distinguish their individual contributions to linear instability.
For each Fourier component with $1\leq n\leq64$, the quadratic measure of the ion-temperature perturbation is defined as $E_{T_i,mn}(t)=\frac{3}{2\beta_i}\int_0^1|T_{i,mn}(r,t)|^2\,r\,dr$.
The coefficient $3/(2\beta_i)$ is twice the coefficient in Eq.~\eqref{eq:energy-density} because both the Fourier component $(m,n)$ and its complex conjugate $(-m,-n)$ contribute equally to the quadratic perturbation energy. 
During the linear phase, exponential growth of the perturbation amplitude gives $E_{T_i,mn}\propto\exp(2\gamma_{mn}t)$, where $\gamma_{mn}$ is the normalized amplitude growth rate defined by
\[
\gamma_{mn}=\frac{d}{dt}\ln\left(\sqrt{E_{T_i,mn}}\right)
=\frac{1}{2E_{T_i,mn}}\frac{dE_{T_i,mn}}{dt}.
\]
The growth rate is estimated as one-half of the slope obtained from a least-squares fit of $\ln E_{T_i,mn}$ versus normalized time $t$ over the initial exponential-growth interval.
The corresponding physical growth rate is $\gamma_{mn}/\tau_0$.
For each case, the maximum growth rate is defined as $\gamma_{\max}=\max_{m,\,1\leq n\leq64}\gamma_{mn}$ over the analyzed Fourier components.
A linear eigenmode at fixed $n$ generally contains coupled poloidal harmonics, which share the same growth rate when that eigenmode dominates the evolution.
The value of $\gamma_{\max}$ is therefore an estimate from a finite time interval rather than a growth rate obtained directly from an eigenvalue calculation.
\begin{figure}[tbp]
  \centering
  \includegraphics[width=0.7\textwidth,height=0.68\textheight,keepaspectratio]{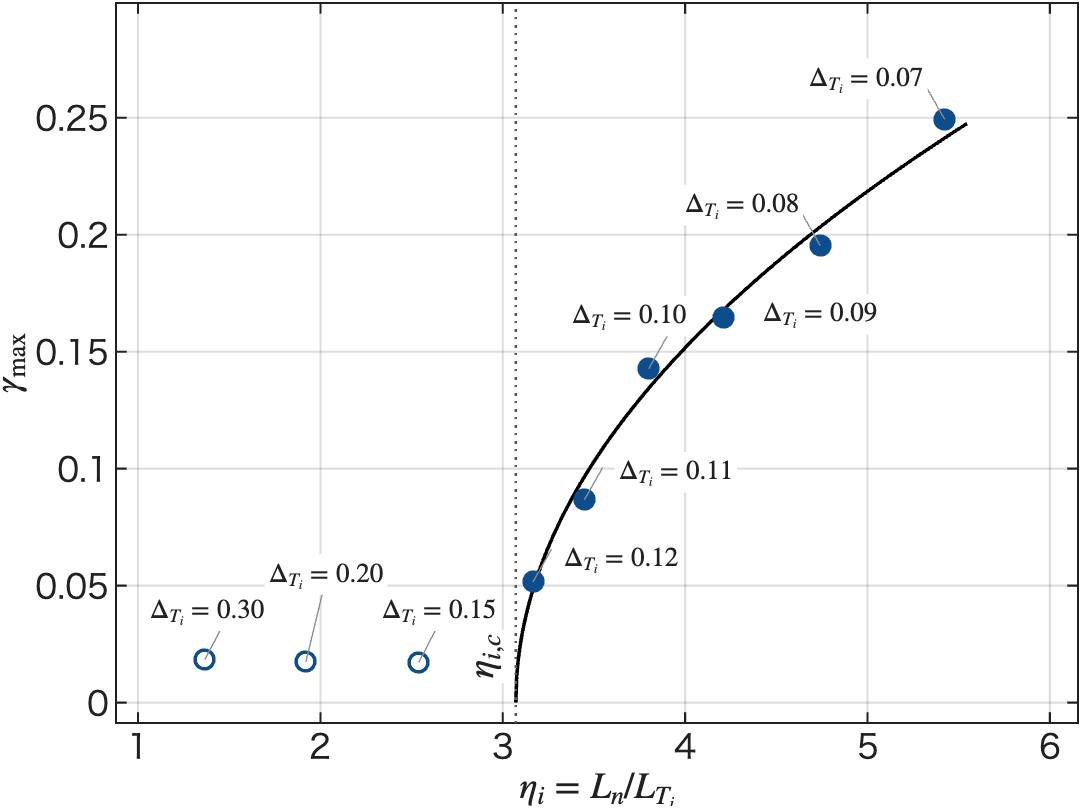}
  \caption{Maximum growth rate as a function of $\eta_i=L_n/L_{T_i}$, with both gradient lengths evaluated from the initial equilibrium profiles at $r=0.5$. 
  The fastest-growing components are found around $n\sim 10$. 
  Point labels indicate the profile width $\Delta_{T_i}$.
  Filled symbols denote the six cases used for the fit ($\Delta_{T_i}=0.07$, 0.08, 0.09, 0.10, 0.11, and 0.12).
  Open symbols denote the remaining three cases. 
  The solid curve is the square-root fit $\gamma_{\max}=C_\gamma(\eta_i-\eta_{i,c})^{1/2}$, with $C_\gamma=0.157368$, $\eta_{i,c}=3.07131$, and $R^2=0.9878$.
  The dotted vertical line marks the fitted intercept $\eta_{i,c}$.
  The segment between $\eta_{i,c}$ and the smallest fitted $\eta_i$ is an extrapolation.}
  \label{fig:2}
\end{figure}

Figure~\ref{fig:2} shows that $\gamma_{\max}$ increases with $\eta_i$ for the six highest-gradient cases ($\Delta_{T_i}=0.07$, 0.08, 0.09, 0.10, 0.11, and 0.12).
Motivated by the fluid-limit dispersion relation for toroidal ITG modes~\citep{Romanelli1989}, the growth rates for these six cases are fitted using the square-root function $\gamma_{\max}=C_\gamma(\eta_i-\eta_{i,c})^{1/2}$.
The fit yields $\eta_{i,c}\simeq3.07$ with $R^2=0.9878$, indicating that the square-root dependence describes the growth rates well over the fitted range.
The remaining three cases with $\eta_i<\eta_{i,c}$ exhibit finite growth rates with weak dependence on $\eta_i$.
This behavior may indicate a different instability branch, possibly associated with resistive ballooning modes, although the growth rates alone are insufficient to identify the instability.
Thus, $\eta_{i,c}$ represents the extrapolated zero-growth intercept of the fitted curve rather than the marginal stability threshold of the full six-field system.

\subsection{Bursts and axisymmetric profile evolution}
\label{sec:activity-measures}
\begin{figure}[tbp]
  \centering
  \includegraphics[width=0.84\textwidth,height=0.68\textheight,keepaspectratio]{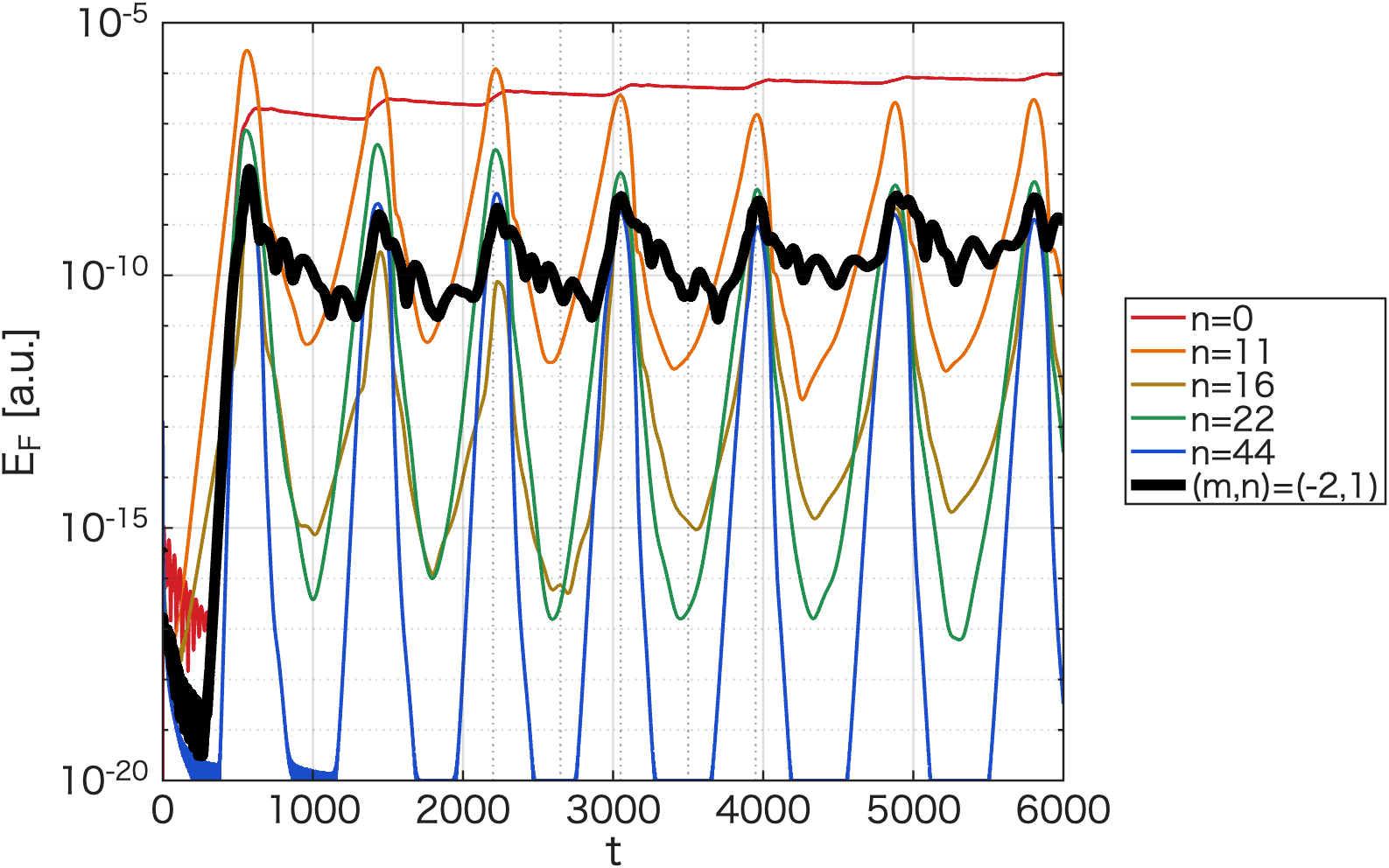}
\caption{Time evolution of the generalized-potential quadratic measures in the reference case with $\Delta_{T_i}=0.10$.
Colored curves show the poloidally summed measures $E_F(n,t)$ for selected toroidal modes ($n=0$, 11, 16, 22, and 44).
The thick black curve shows $E_F(-2,1,t)$ for the individual Fourier component with the helicity of the $q=2$ resonance.
The vertical dotted lines mark the selected burst times ($t=2200$, 3050, and 3950) and relaxation times ($t=2650$ and 3500) at which the toroidal spectra in Fig.~\ref{fig:fig7} are evaluated.
The vertical axis is logarithmic, and values below $10^{-20}$ are clipped to this level for display.}
  \label{fig:fig3}
\end{figure}

Figure~\ref{fig:fig3} shows the time evolution of the generalized-potential quadratic measures in the reference case with $\Delta_{T_i}=0.10$.
The poloidally summed measures $E_F(n,t)$ are shown for $n=0$, 11, 16, 22, and 44, together with $E_F(-2,1,t)$ for the individual Fourier component $(m,n)=(-2,1)$.
The modes $n=11$, 16, and 22 correspond to the dominant nonaxisymmetric peak, the adjacent local minimum at higher $n$, and the next local maximum, respectively, in the $E_F(n)$ spectrum at $t=2200$ (upper-left panel of Fig.~\ref{fig:fig7}).
The mode $n=44$ is included to represent the high-$n$ range. 

After the initial growth phase, large peaks of nonaxisymmetric activity recur throughout the simulation up to $t=6000$.
Periods of enhanced nonaxisymmetric activity are hereafter referred to as burst phases, and the intervening periods of reduced activity as relaxation phases.
Between the sampled burst times and the subsequent relaxation times, $E_F(22,t)$ and $E_F(44,t)$ decrease by much larger factors than $E_F(11,t)$.
In particular, $E_F(44,t)$ falls below the lower plotting limit at $t=2650$ and 3500.
In contrast, $E_F(-2,1,t)$ (thick black curve) remains finite between bursts and exceeds the other nonaxisymmetric measures shown during several relaxation intervals.
The $n=0$ measure $E_F(0,t)$ increases in steps around successive bursts and remains elevated during relaxation.

Because $E_F(0,t)$ includes all poloidal harmonics at $n=0$ and is calculated from the generalized potential $F=\phi+\delta p_i$, it is not a direct measure of ZF shear.
The sustained level of $E_F(0,t)$ alone therefore does not establish whether ZF shear is responsible for the suppression of fluctuations between bursts.
The following analysis examines the evolution of the total radial profiles, $E\times B$ fluxes, fluctuation spectra, and magnetic topology. 

\begin{figure}[tbp]
\centering
\begin{tabular}{cc}
  \includegraphics[width=0.42\textwidth,height=0.37\textheight,keepaspectratio]{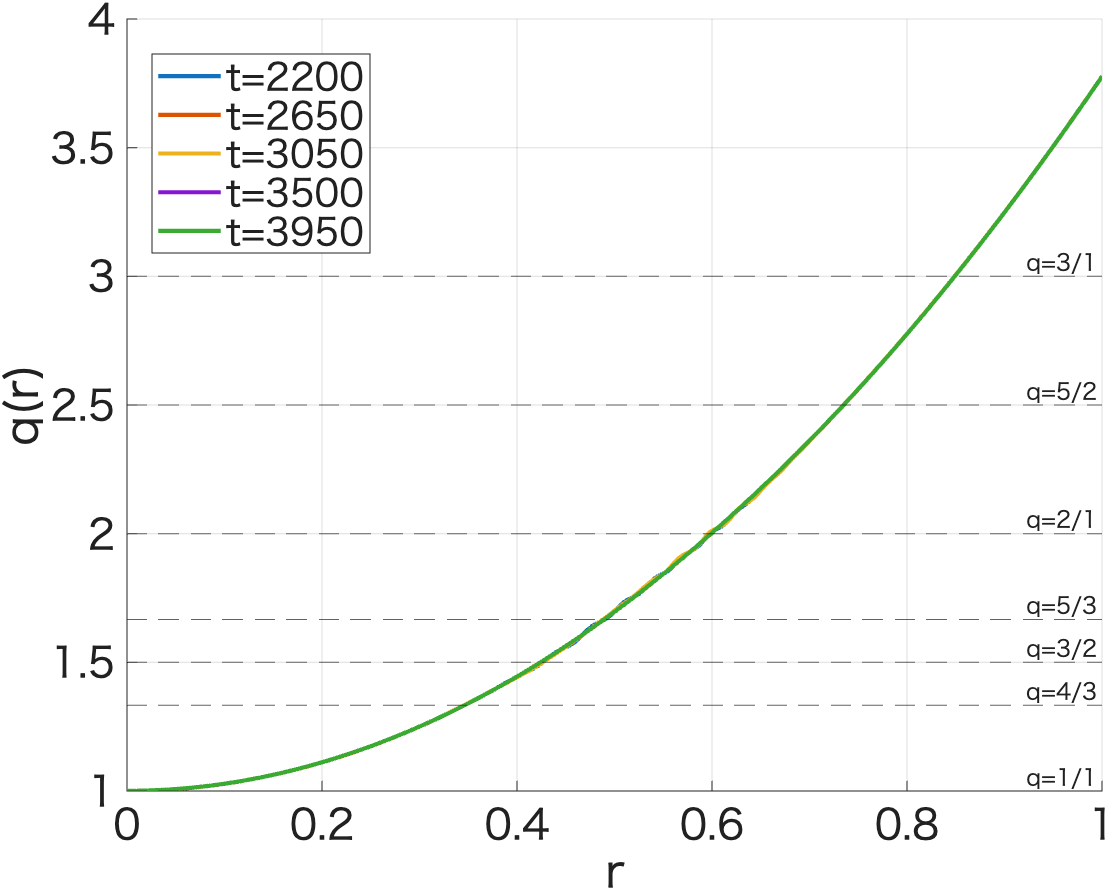}
  &
  \includegraphics[width=0.42\textwidth,height=0.37\textheight,keepaspectratio]{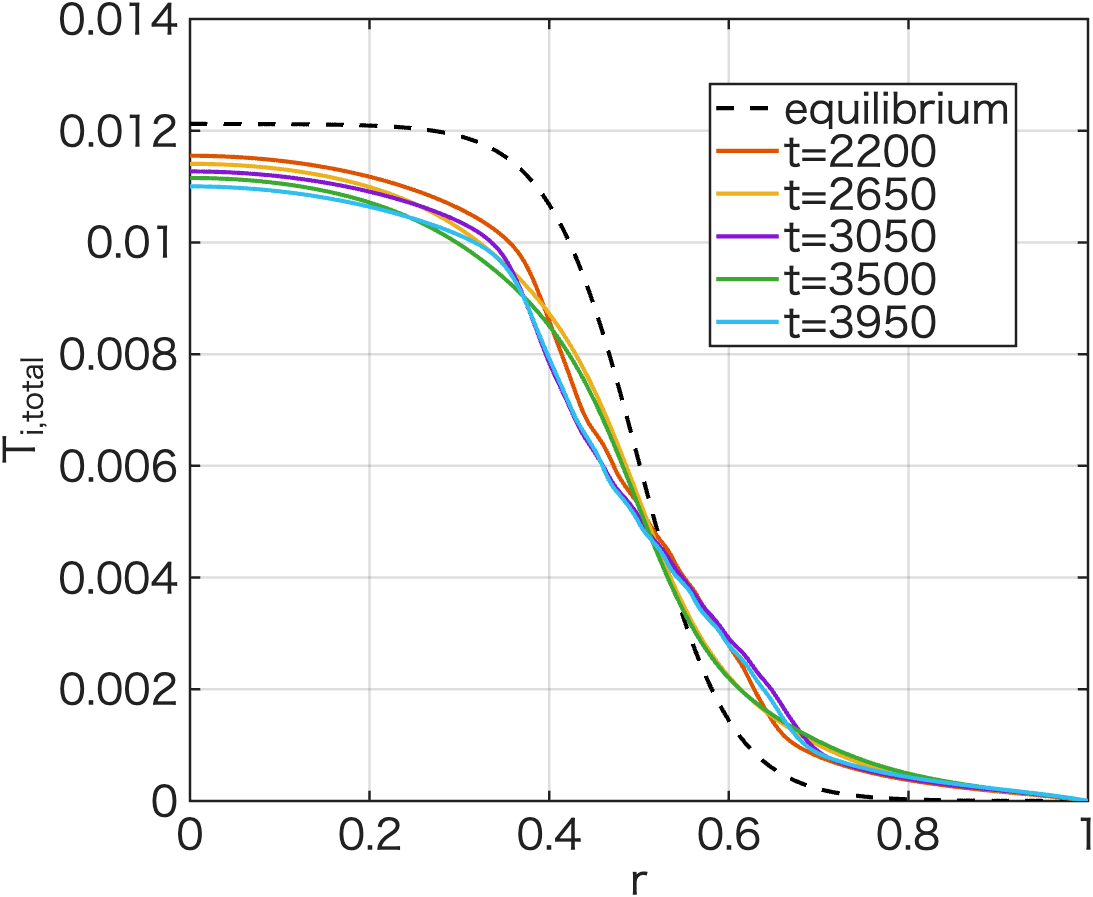}
  \\[-1mm]
  {\footnotesize (a) $q(r,t)$}
  &
  {\footnotesize (b) $T_{i,\mathrm{total}}(r,t)$}
  \\[1mm]
  \includegraphics[width=0.42\textwidth,height=0.37\textheight,keepaspectratio]{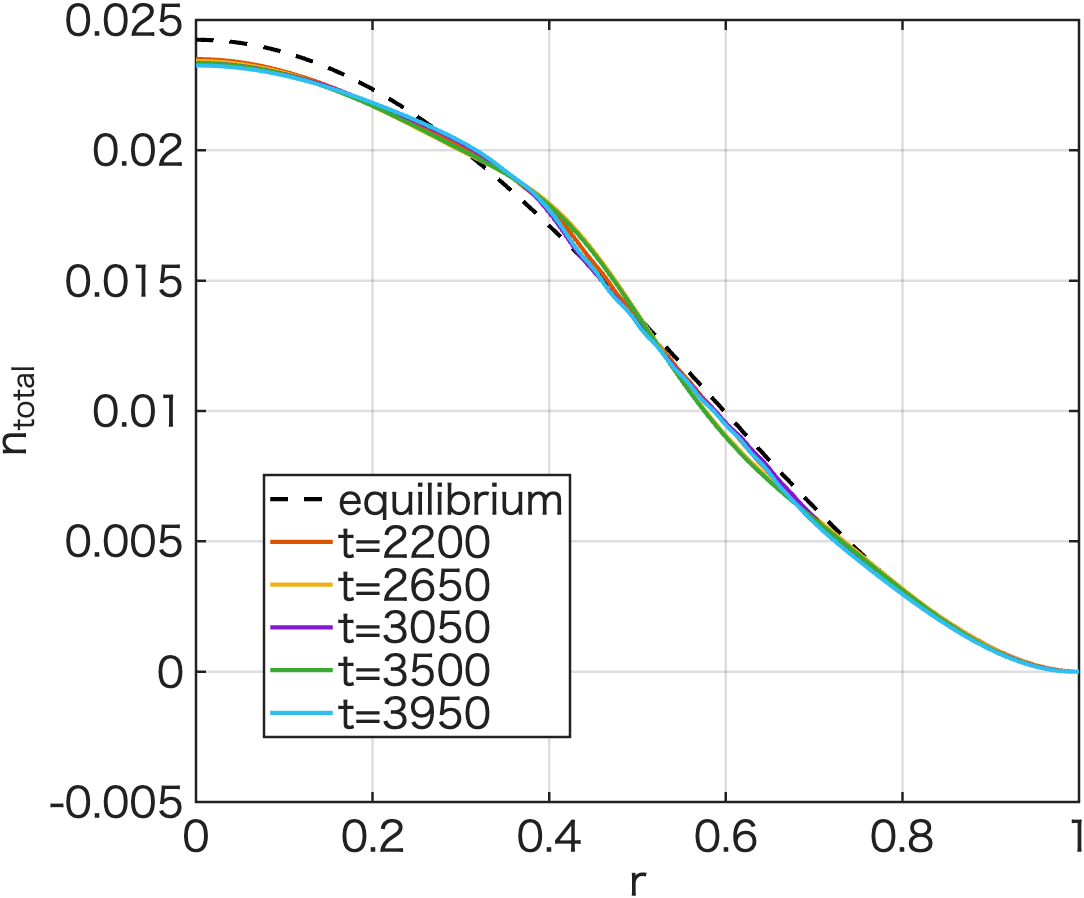}
  &
  \includegraphics[width=0.42\textwidth,height=0.37\textheight,keepaspectratio]{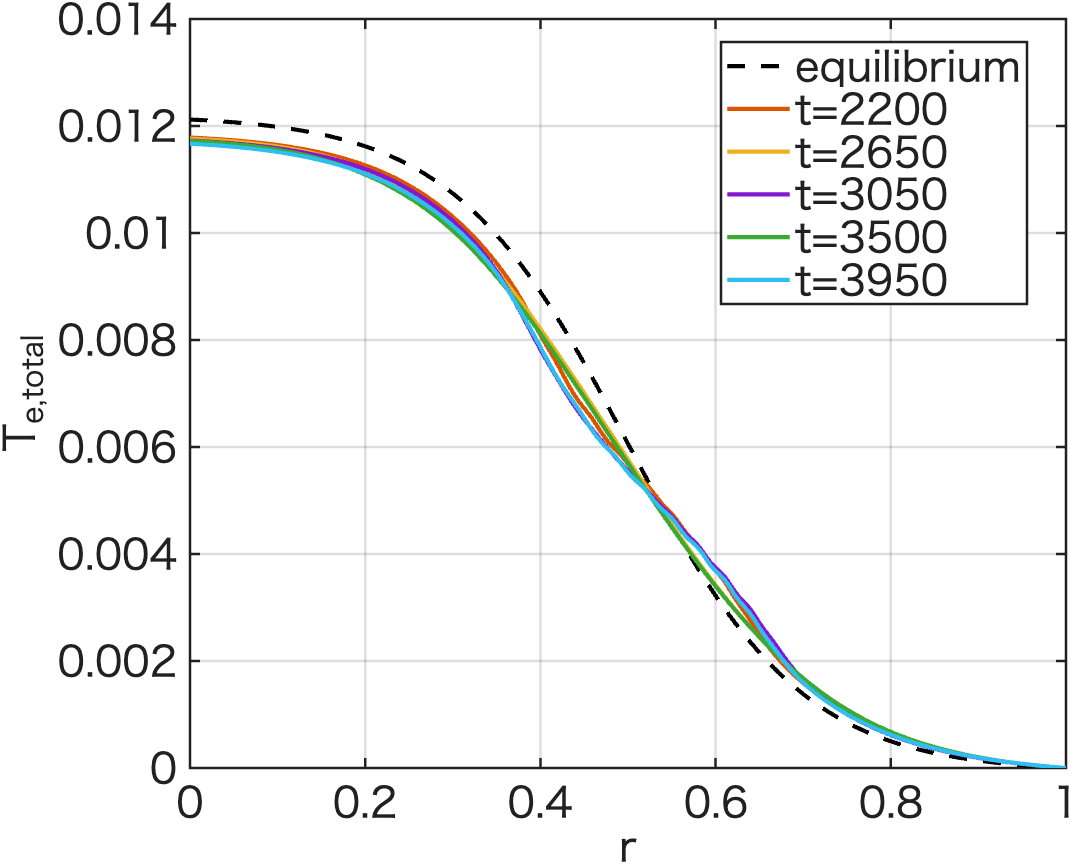}
  \\[-1mm]
  {\footnotesize (c) $n_{\mathrm{total}}(r,t)$}
  &
  {\footnotesize (d) $T_{e,\mathrm{total}}(r,t)$}
\end{tabular}
  \caption{Evolution of (a) the safety-factor profile, (b) total ion temperature, (c) total density, and (d) total electron temperature during the nonlinear evolution.
  The ion-temperature profile shows the clearest relaxation in the gradient region, while the safety-factor profile changes little at the displayed times.}
  \label{fig:fig5}
\end{figure}

Figure~\ref{fig:fig5}(a) shows the time-dependent safety-factor profile $q(r,t)$ at $t=2200$, 2650, 3050, 3700, and 3950.
Panels (b)--(d) show the total ion-temperature, density, and electron-temperature profiles at $t=2200$, 2650, 3050, 3500, and 3950.
The total profiles, $T_{s,\mathrm{total}}=T_{s0}+\langle T_s\rangle_{\theta,\zeta}$ and $n_{\mathrm{total}}=n_0+\langle n\rangle_{\theta,\zeta}$, evolve through their axisymmetric perturbations, as described in Sec.~\ref{sec:fields-normalization}.
The safety-factor profile remains close to the prescribed equilibrium profile $q_{\mathrm{eq}}(r)$ at the displayed times.
The electron-temperature profile shows slight flattening and broadening near $r\simeq0.5$, whereas the density profile changes even less.
In contrast, the total ion-temperature profile exhibits pronounced flattening in this region of steep initial ion-temperature gradient. 

In the flattened region, the radial gradient of the axisymmetric ion-temperature perturbation $T_{i,00}=\langle T_i\rangle_{\theta,\zeta}$ partially offsets the reference ion-temperature gradient.
Because perpendicular thermal diffusion in Eq.~\eqref{eq:ti_full} acts on the temperature perturbation rather than the total temperature, it can smooth $T_{i,00}$ and thereby help restore the reference ion-temperature gradient between bursts.
The recovery of the ion-temperature gradient can strengthen the ITG drive and may contribute to the recurrence of bursts.
However, the profile evolution alone does not establish whether this mechanism controls burst recurrence.
The burst intervals obtained with this simplified diffusion model should not be interpreted as quantitative predictions for experiments.

Although the safety-factor profile changes little, nonaxisymmetric magnetic perturbations can still modify the magnetic-field-line topology.
The next subsection examines these changes together with the radial $E\times B$ particle and ion-temperature fluxes.

\subsection{Transport and magnetic topology during burst and relaxation phases}
\label{sec:nonlinear-cycle}

\begin{figure}[tbp]
\centering
\pan{0.46}{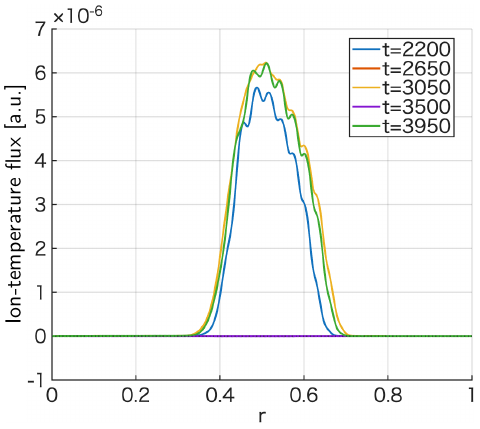}{(a) Ion-temperature flux $q_i$}\hfill
\pan{0.46}{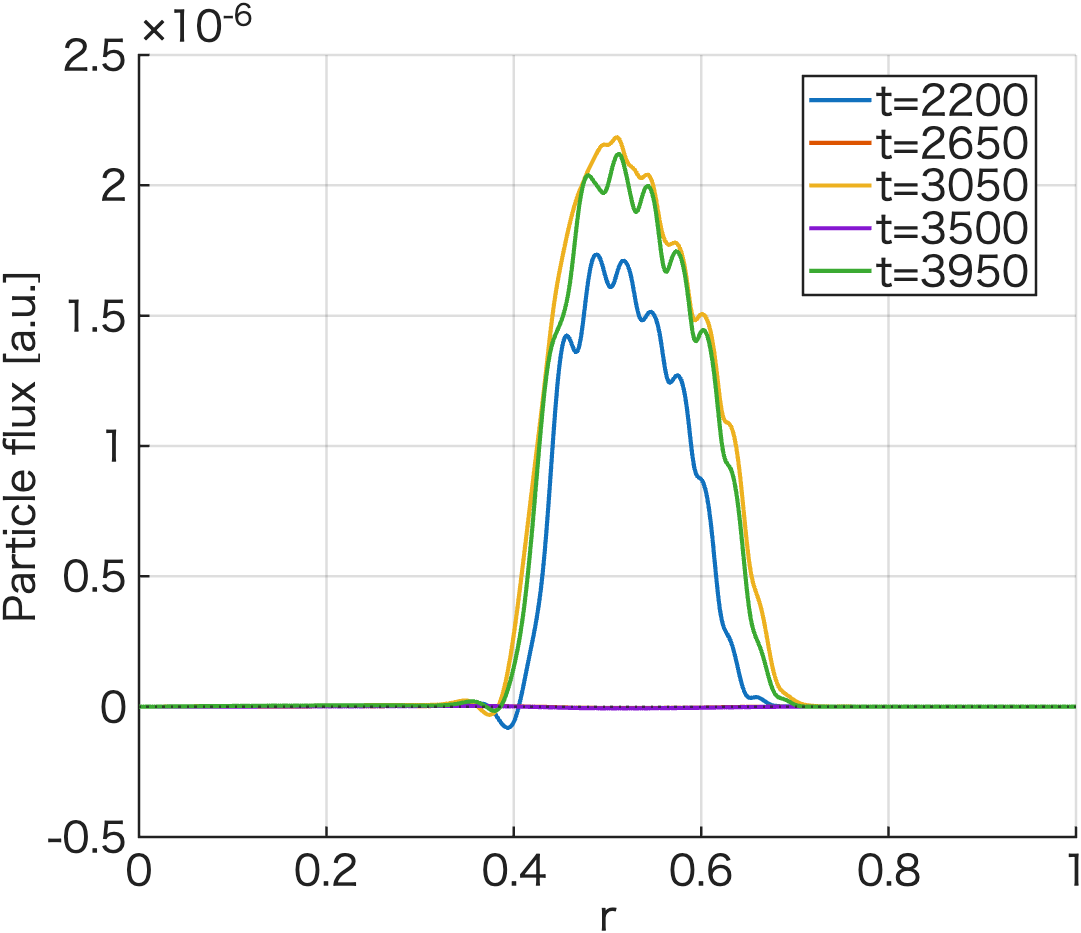}{(b) Particle flux $\Gamma_n$}
\caption{
Radial profiles of the $E\times B$ ion-temperature flux $q_i$ and particle flux $\Gamma_n$ at five representative times in the reference case.
Both fluxes exhibit pronounced peaks during the burst phases ($t=2200$, 3050, and 3950) and decrease to nearly zero at the sampled relaxation times ($t=2650$ and 3500).
}
\label{fig:fig6}
\end{figure}

Figure~\ref{fig:fig6} shows the radial profiles of the ion-temperature and particle $E\times B$ fluxes defined in Eq.~\eqref{eq:flux} at five representative times.
During the bursts, both fluxes are concentrated mainly in the region $r\simeq0.45$--0.65, whereas they decrease to nearly zero at the sampled relaxation times.
The positive particle flux in this region indicates outward particle transport across the original equilibrium flux surfaces but does not by itself imply particle loss through the outer boundary.
Despite the enhanced particle flux during bursts, the density profile changes only slightly, as shown in Fig.~\ref{fig:fig5}(c).
One possible explanation is a partial cancellation between the effects of $E\times B$ transport and perpendicular pressure diffusion in Eq.~\eqref{eq:n_full}.

During the bursts, both flux profiles exhibit radial modulations superimposed on their broad peaks.
Similar modulations are observed for the other two safety-factor profiles ($r_s=0.5$ and $0.7$), as discussed in Sec.~\ref{sec:q2-position}.
To examine how the fluctuation structures differ between the burst and relaxation phases, the corresponding toroidal spectra and spatial structures of the ion-temperature perturbation are analyzed next. 

\begin{figure}[tbp]
  \centering
  \begin{tabular}{cc}
    \includegraphics[width=0.42\textwidth,height=0.68\textheight,keepaspectratio]{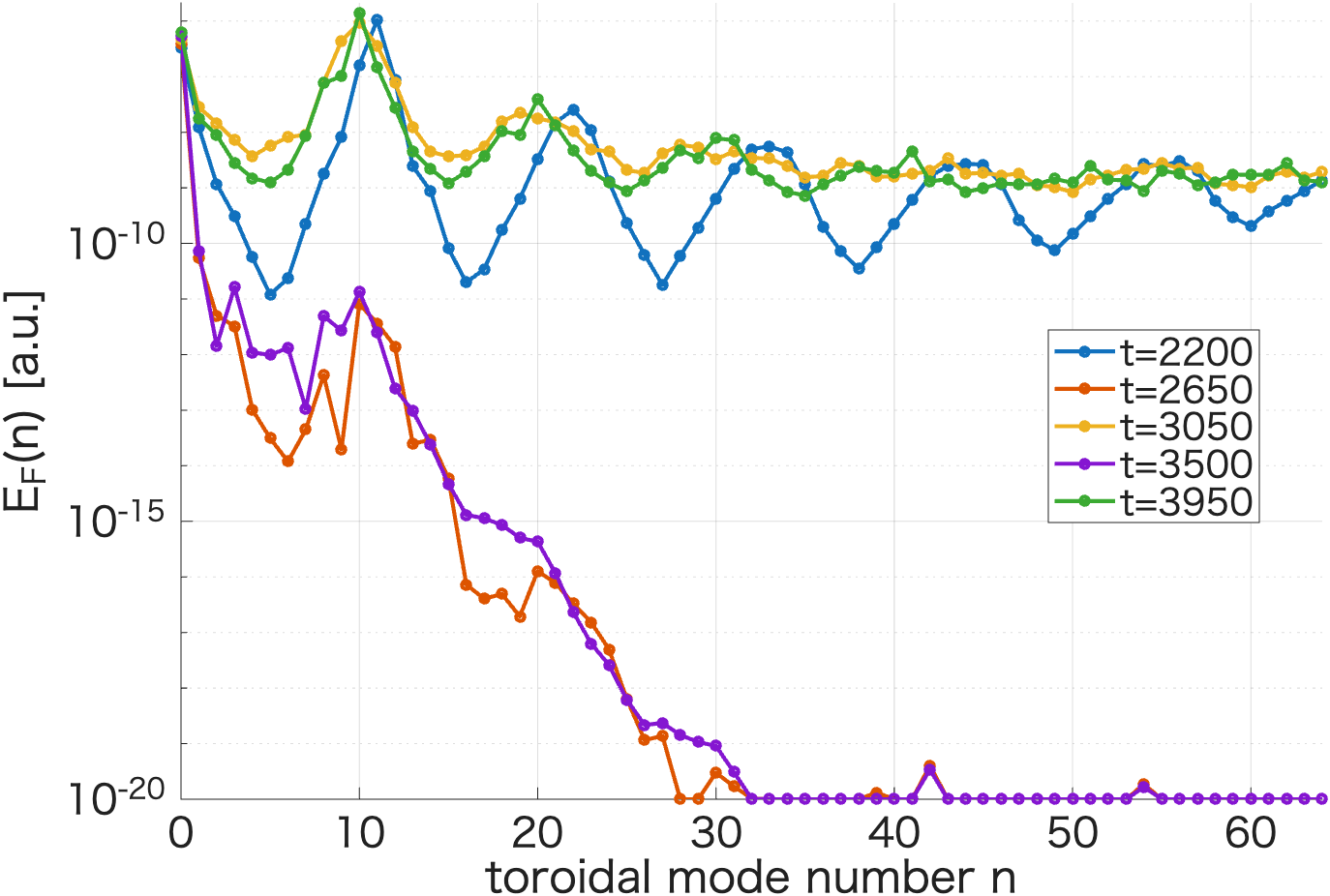}
    &
    \includegraphics[width=0.42\textwidth,height=0.68\textheight,keepaspectratio]{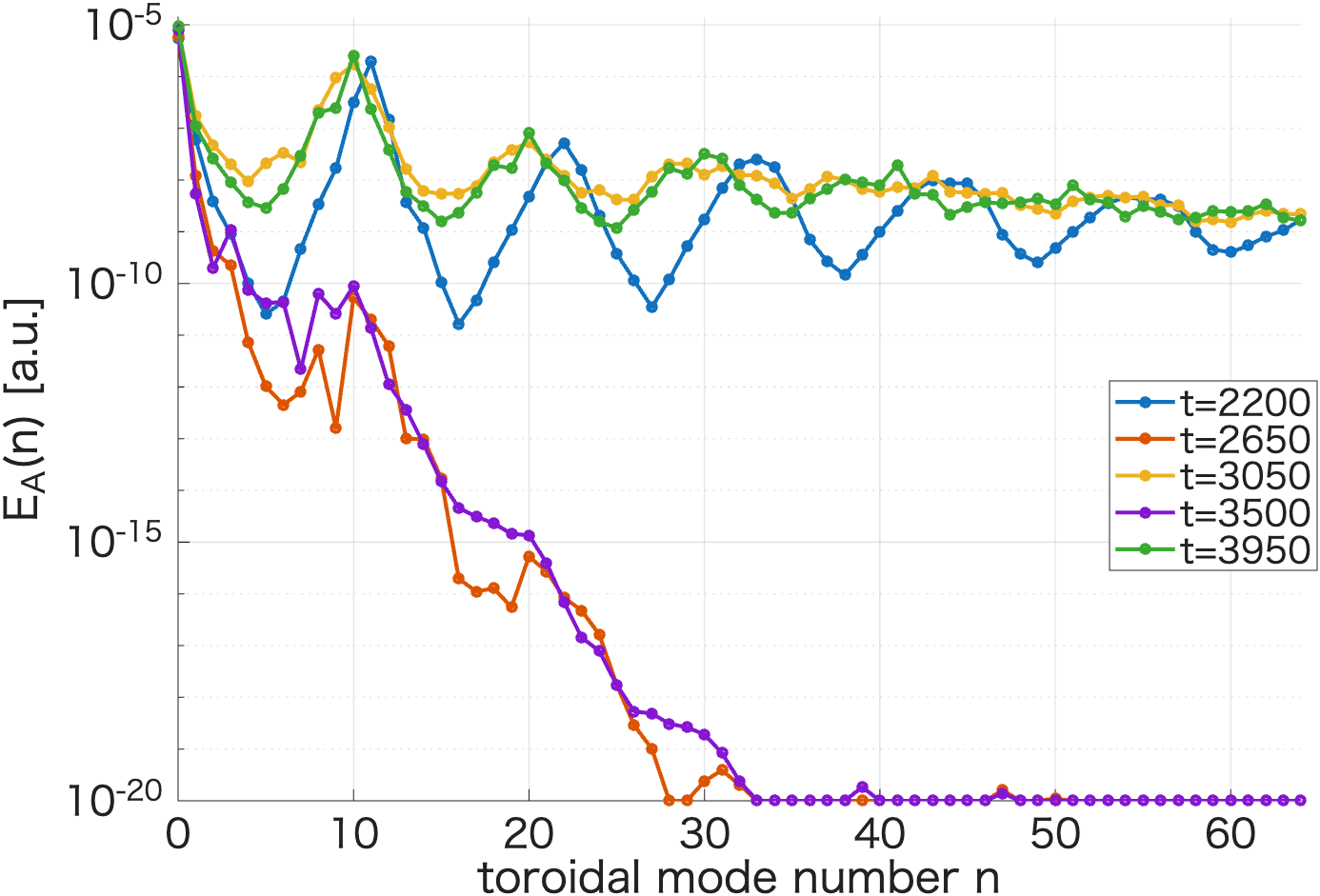}
     \\
    \includegraphics[width=0.42\textwidth,height=0.68\textheight,keepaspectratio]{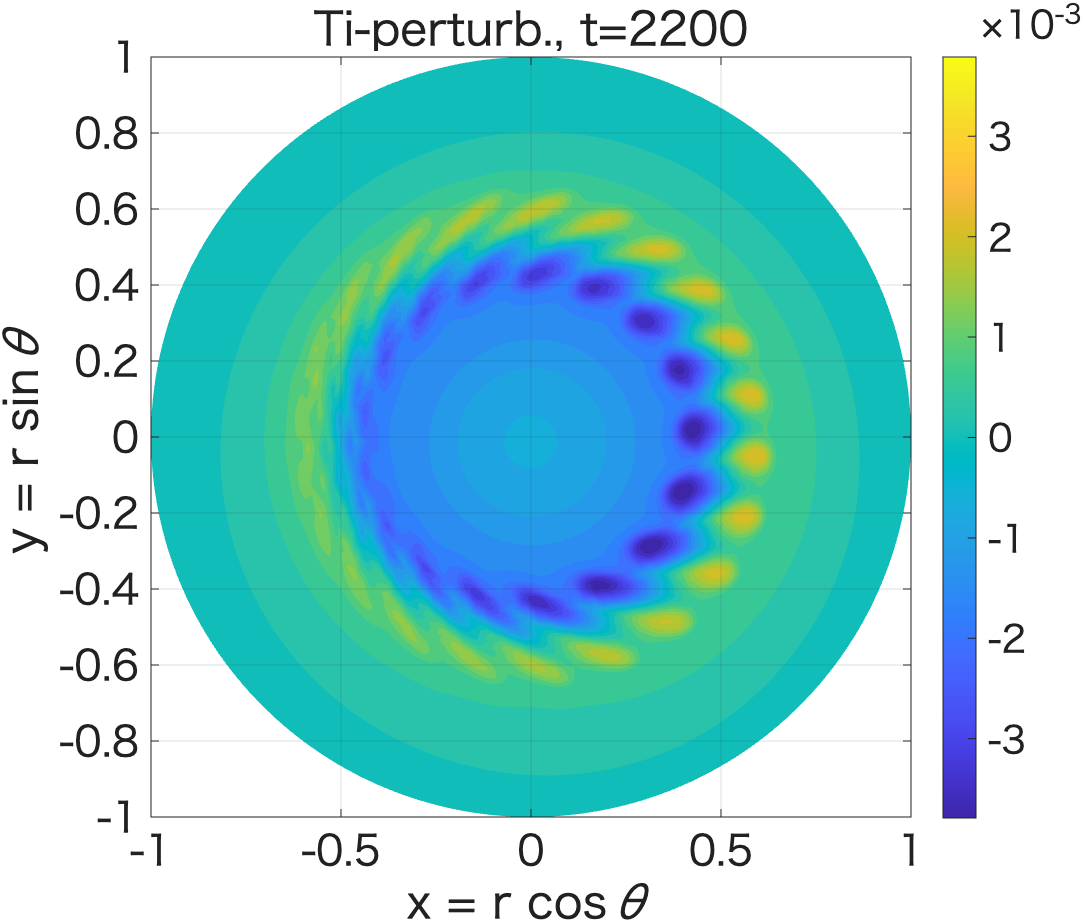}
    &
    \includegraphics[width=0.42\textwidth,height=0.68\textheight,keepaspectratio]{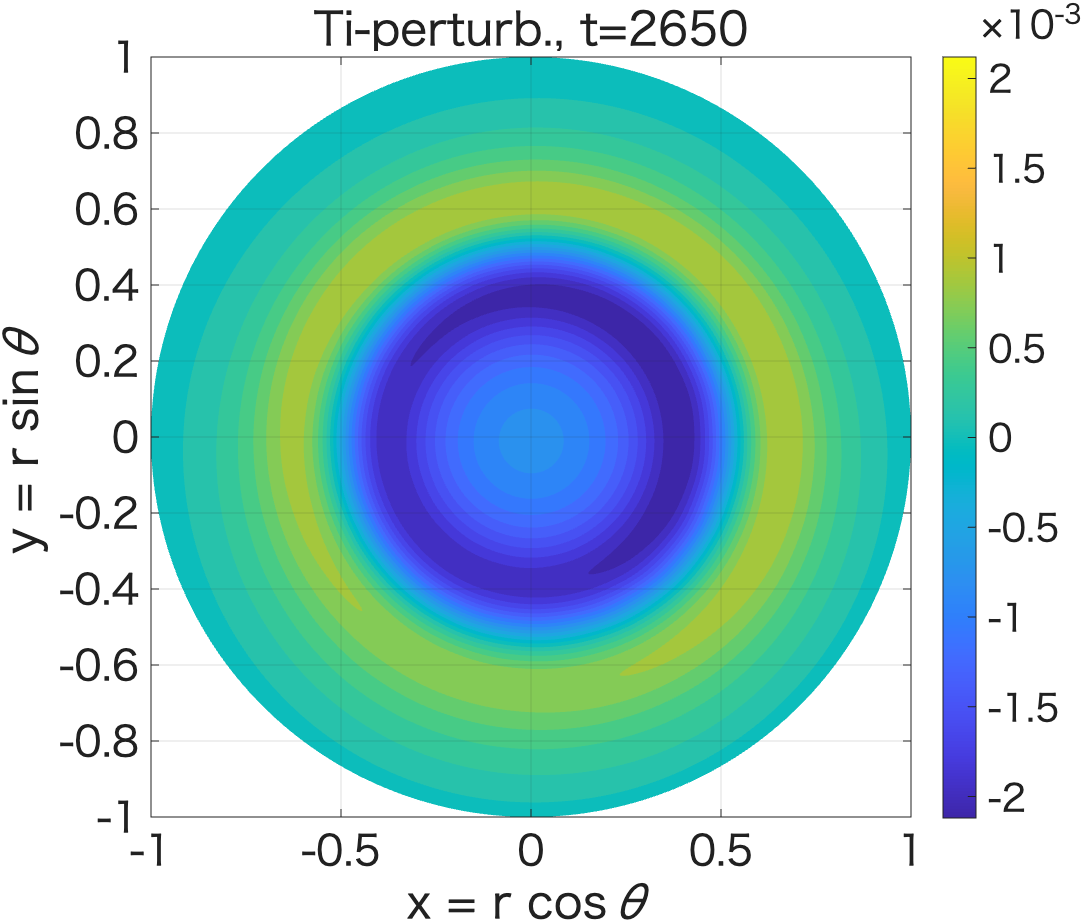}
     \\
    \includegraphics[width=0.42\textwidth,height=0.68\textheight,keepaspectratio]{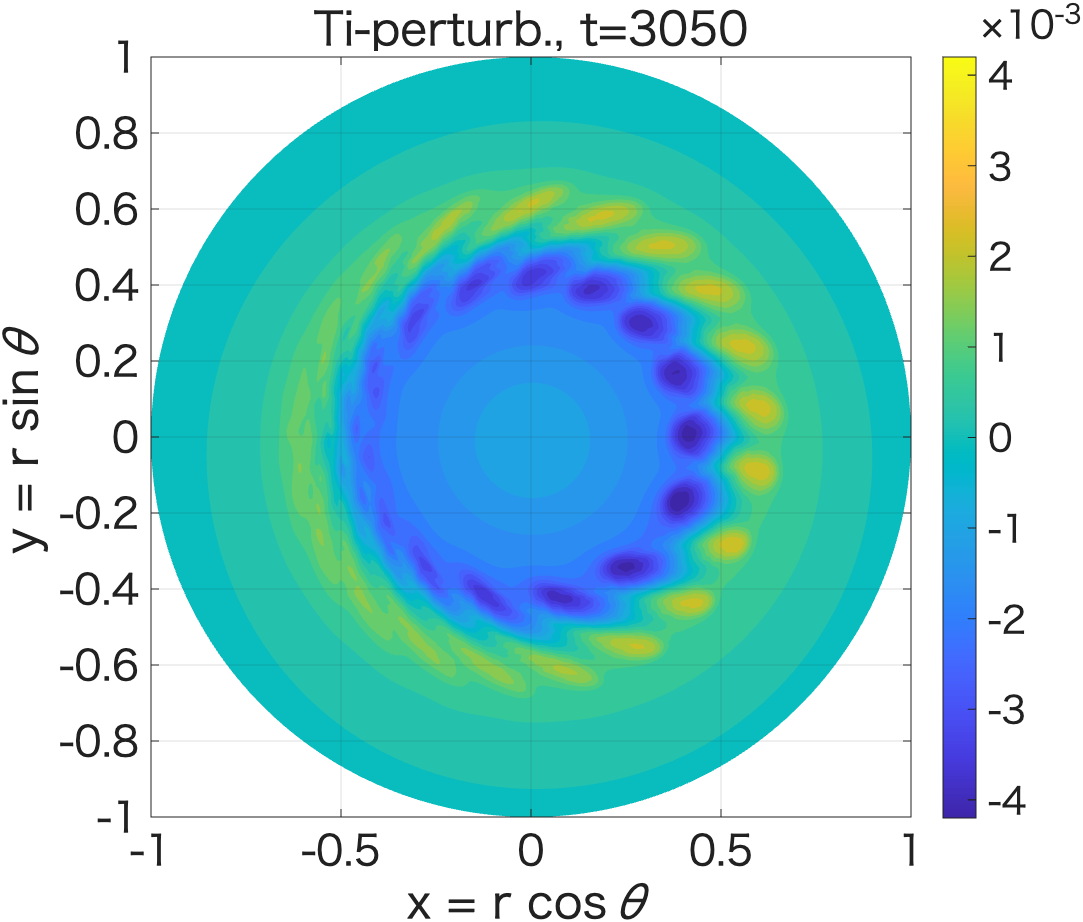}
    &
    \includegraphics[width=0.42\textwidth,height=0.68\textheight,keepaspectratio]{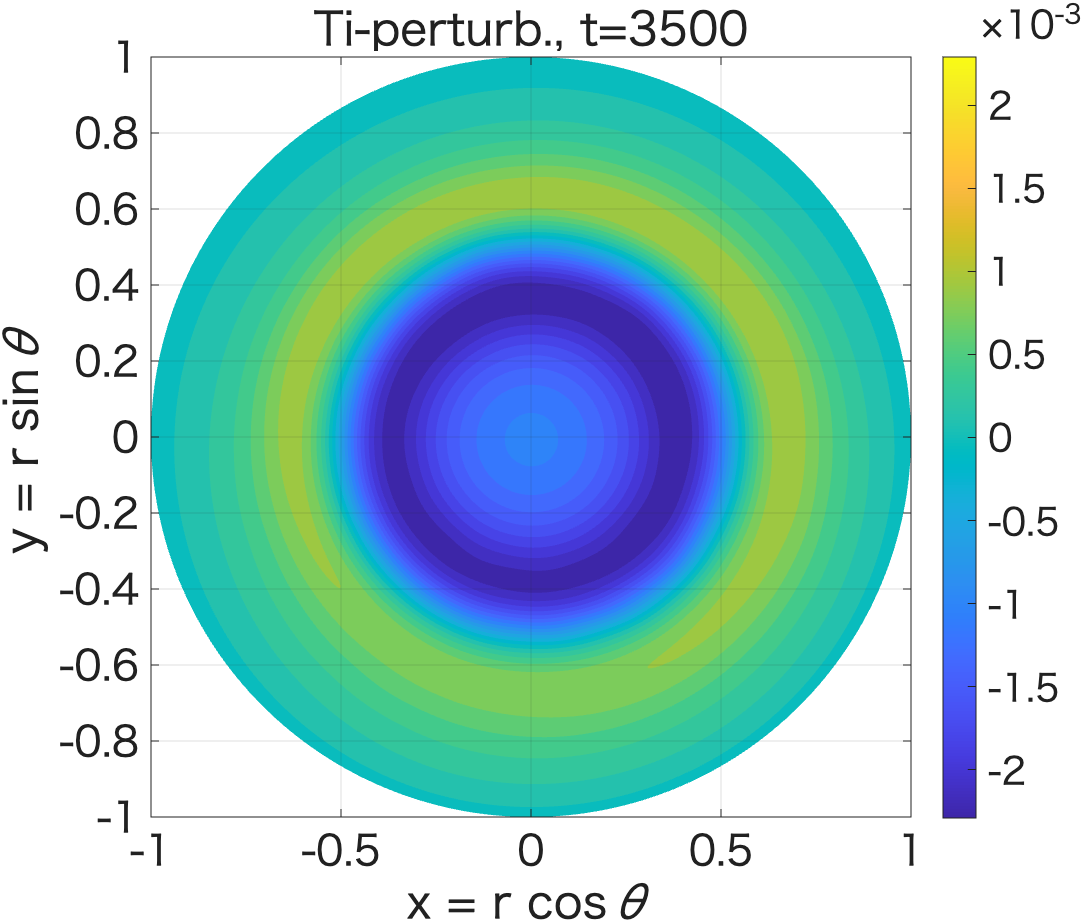}
  \end{tabular}
\caption{Upper panels: toroidal spectra of the generalized-potential quadratic measure $E_F(n)$ (left) and the magnetic-flux quadratic measure $E_A(n)$ (right) at $t=2200$, 2650, 3050, 3500, and 3950.
Middle and lower panels: real-space structures of the ion-temperature perturbation $T_i$, including the $(m,n)=(0,0)$ component but excluding the equilibrium profile $T_{i0}$, at $t=2200$, 2650, 3050, and 3500, arranged from left to right and top to bottom.
During the burst phases, both spectra extend to high toroidal mode numbers, and the ion-temperature perturbations exhibit fine-scale structures.
During the relaxation phases, high-$n$ activity is strongly reduced, and the ion-temperature perturbations vary predominantly in the radial direction.}
  \label{fig:fig7}
\end{figure}

Figure~\ref{fig:fig7} shows the toroidal spectra of the generalized-potential and magnetic-flux quadratic measures $E_F(n)$ and $E_A(n)$ (upper panels), together with the real-space structures of the ion-temperature perturbation (middle and lower panels).
During the bursts at $t=2200$, 3050, and 3950, both spectra exhibit substantial activity up to $n\simeq60$, whereas the high-$n$ components are strongly suppressed at the relaxation times $t=2650$ and 3500.
At the three burst times, the dominant nonaxisymmetric peaks of $E_F(n)$ occur at $n=11$, 10, and 10, respectively, followed by local minima at $n=16$, 15, and 15 and secondary peaks at $n=22$, 19, and 18.
The secondary peaks occur near twice the toroidal mode numbers of the corresponding dominant peaks, suggesting that nonlinear sum interactions among modes in the dominant spectral band may contribute to their formation.
The spectra alone, however, do not establish this mechanism or identify the interacting mode pairs.
At the relaxation times, the nonaxisymmetric $E_F(n)$ spectrum peaks at $n=1$ while retaining a local maximum near $n\simeq10$.
The latter peak lies in the range of the fastest-growing linear components identified in Fig.~\ref{fig:2}, although the toroidal mode number alone is insufficient to identify the instability responsible for the remaining fluctuations. 

The middle and lower panels of Fig.~\ref{fig:fig7} show the spatial structure of the ion-temperature perturbation $T_i$, including its evolving $(m,n)=(0,0)$ component but excluding the prescribed equilibrium profile $T_{i0}(r)$.
At the burst times $t=2200$ and 3050, fine-scale ballooning-like structures appear around $r\simeq0.5$, particularly on the outboard side.
At the relaxation times $t=2650$ and 3500, these fine-scale structures are largely absent, consistent with the suppression of high-$n$ components in the toroidal spectra.
The remaining temperature perturbation varies predominantly in the radial direction, with negative values in the inner region and positive values in the outer annulus.
This radial pattern is consistent with the flattening of the total ion-temperature profile shown in Fig.~\ref{fig:fig5}(b). 
The following analysis examines whether these changes are accompanied by changes in the magnetic-field-line topology. 

\begin{figure}[tbp]
  \centering
  \begin{tabular}{cc}
    \includegraphics[width=0.39\textwidth,height=0.68\textheight,keepaspectratio]{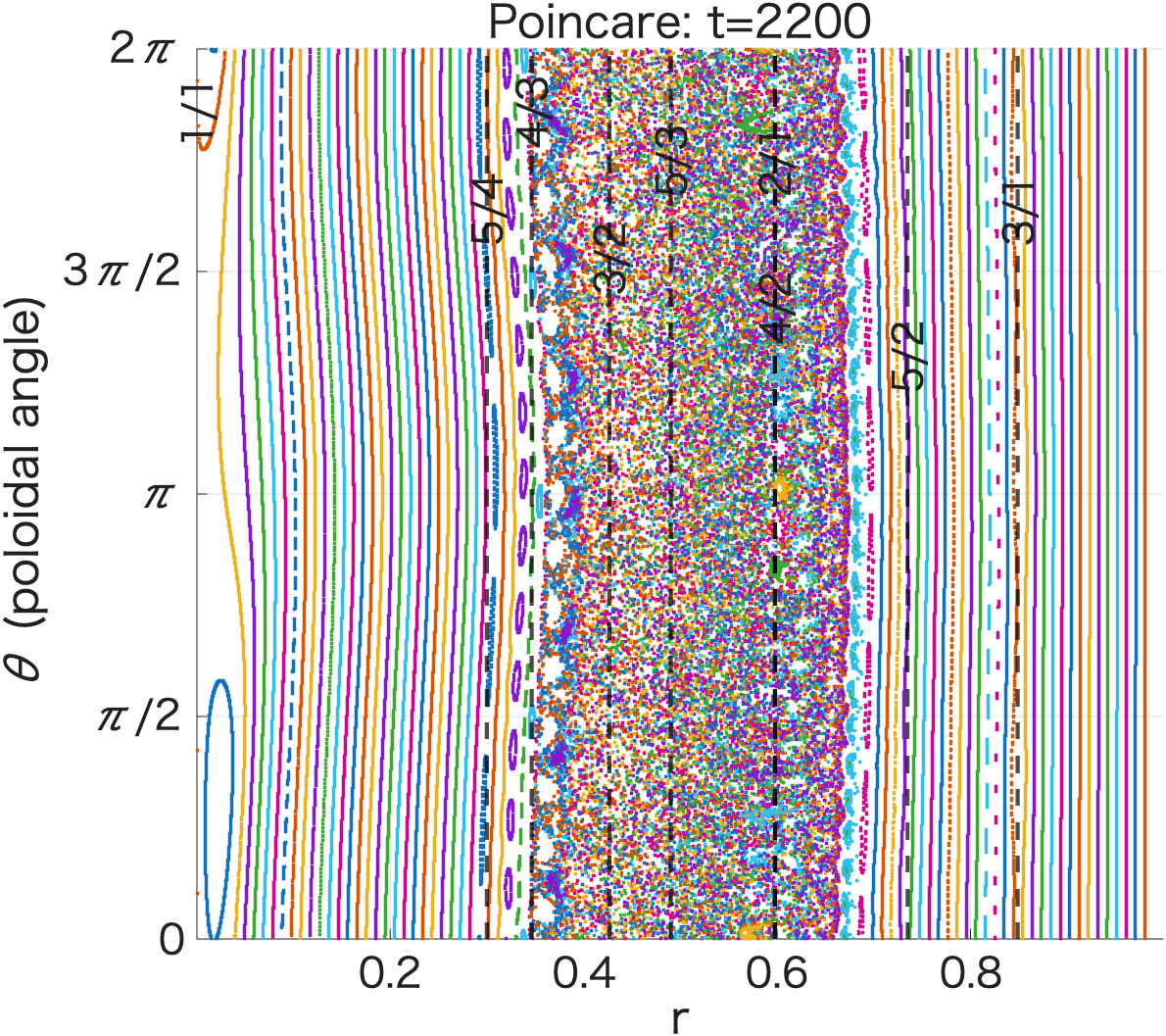}
    &
    \includegraphics[width=0.39\textwidth,height=0.68\textheight,keepaspectratio]{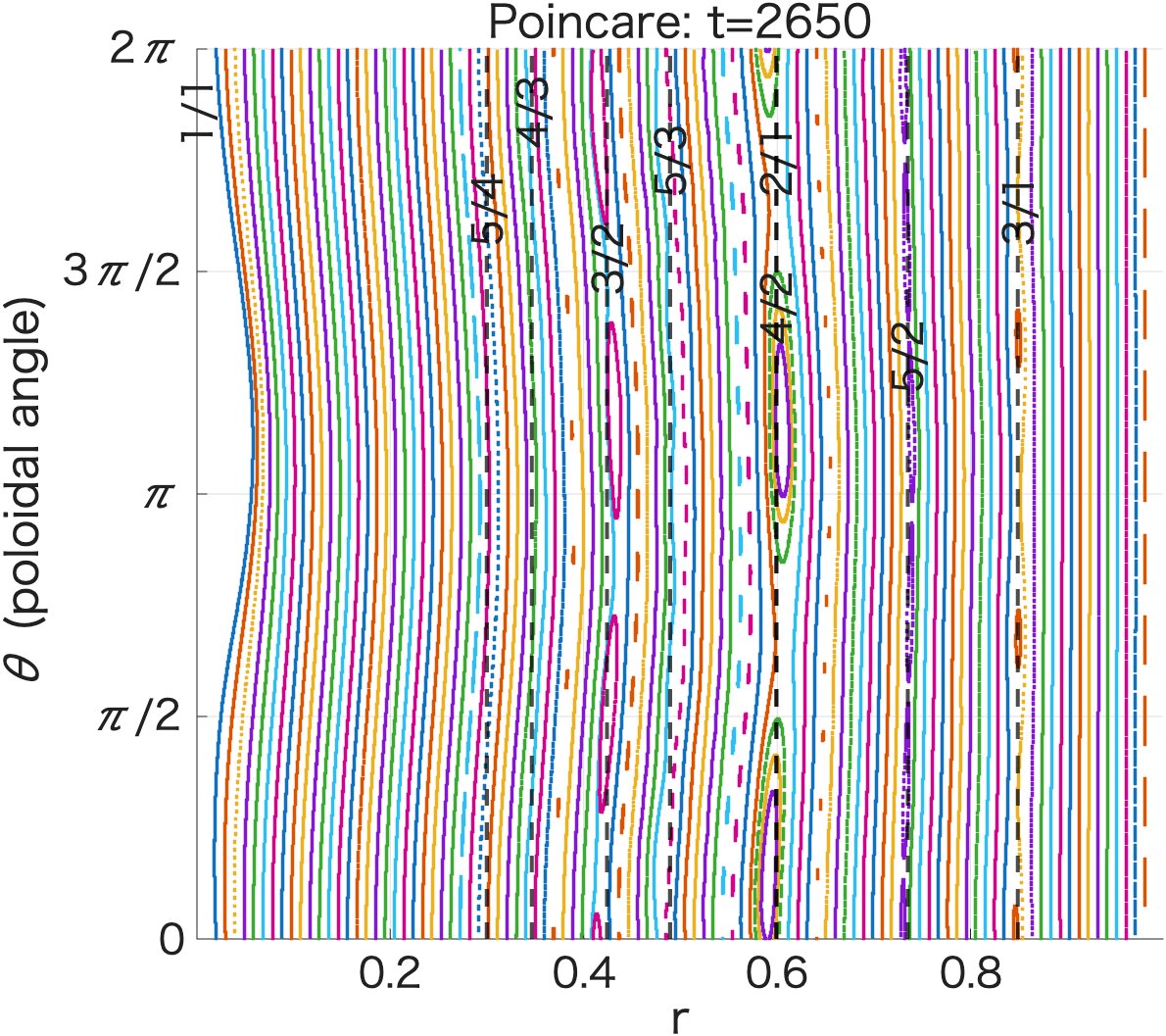}
    \\
    \includegraphics[width=0.39\textwidth,height=0.68\textheight,keepaspectratio]{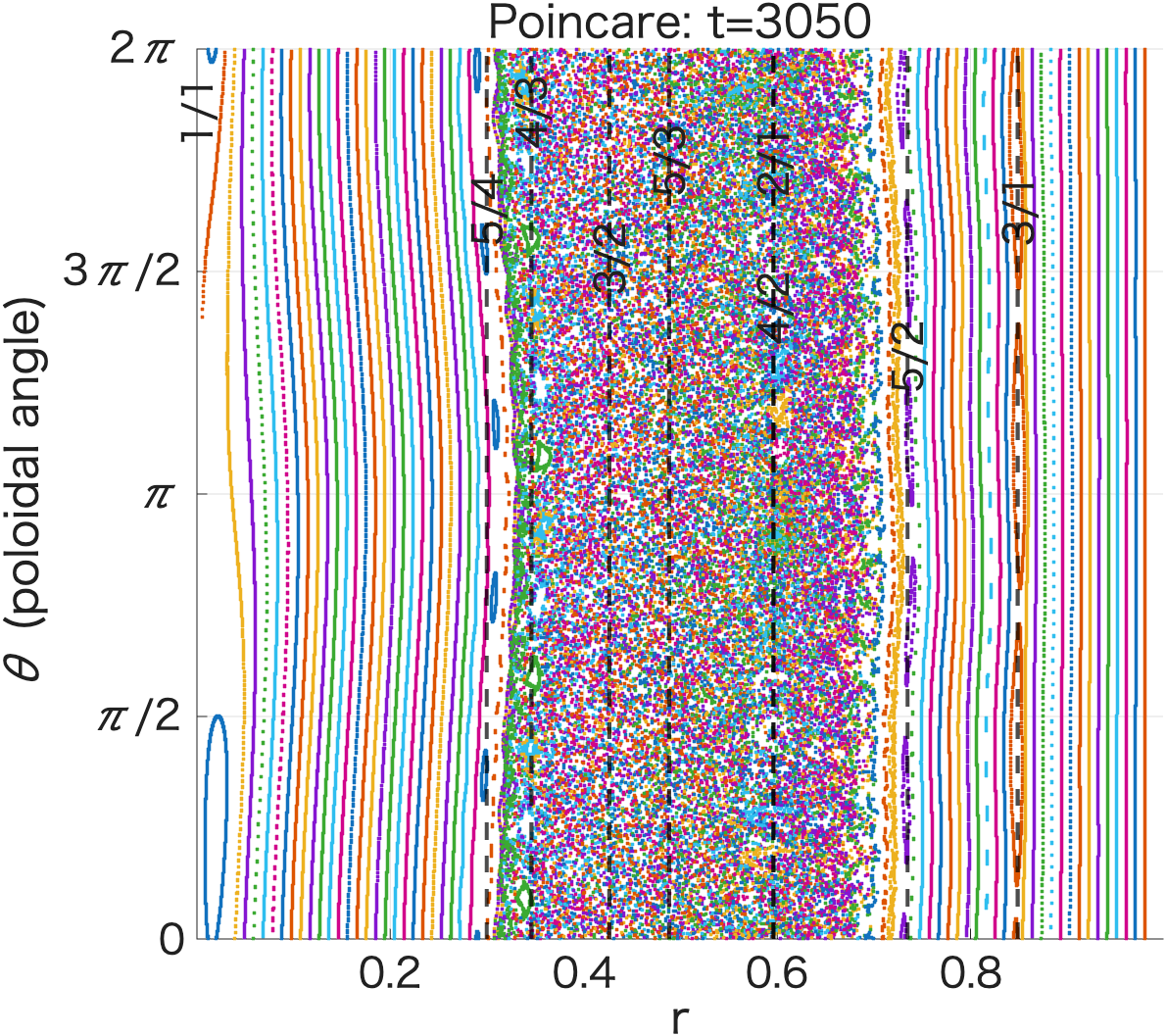}
    &
    \includegraphics[width=0.39\textwidth,height=0.68\textheight,keepaspectratio]{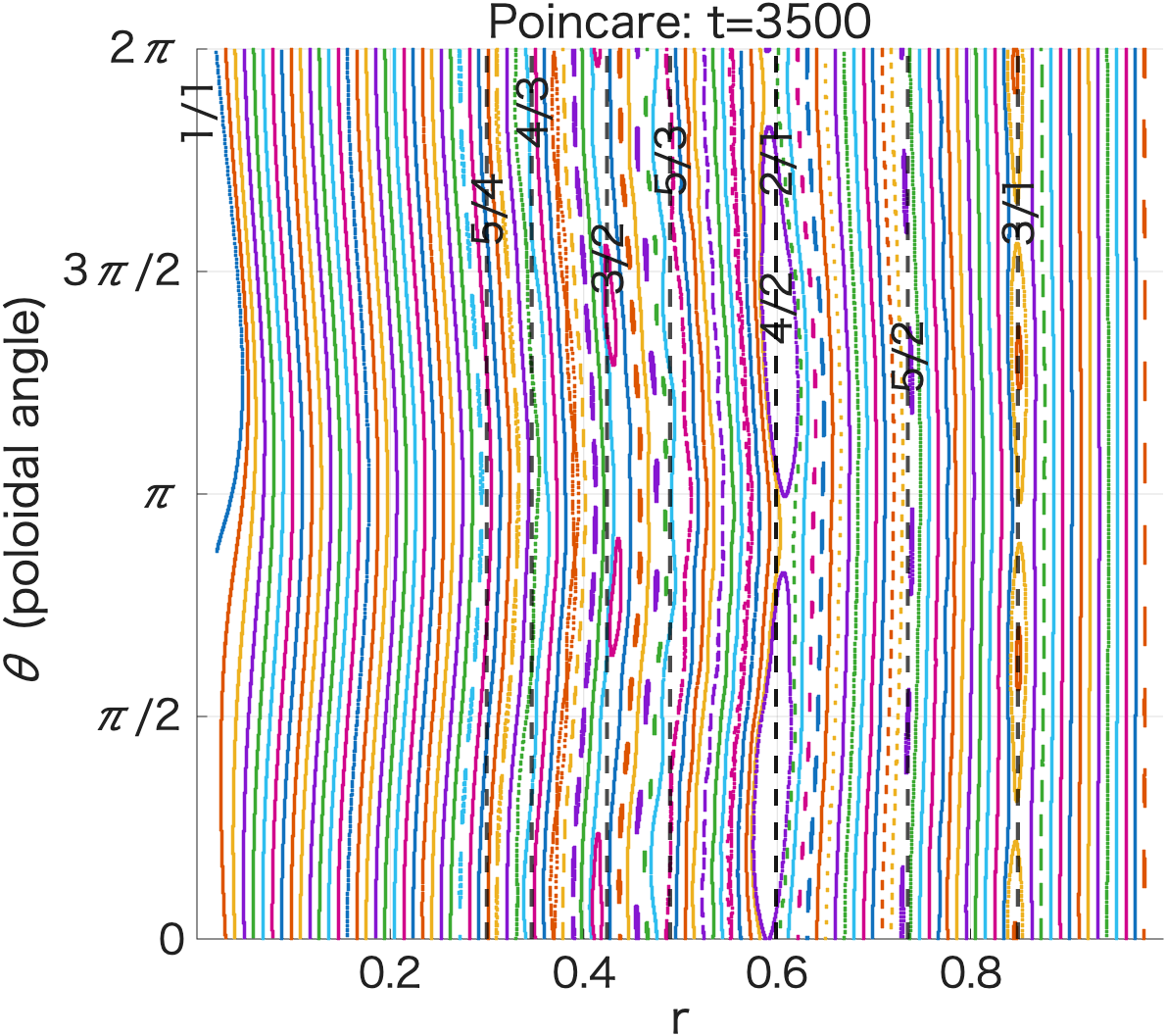}
  \end{tabular}
\caption{Poincar\'e plots showing magnetic-field-line structures at four representative times during two burst--relaxation cycles.
At the burst times ($t=2200$ and 3050), scattered field-line intersections extend across the equilibrium $q=2$ surface at $r=0.6$.
At the relaxation times ($t=2650$ and 3500), a coherent $2/1$ magnetic island chain is visible near the $q=2$ surface, together with well-defined magnetic flux surfaces around the island.}
  \label{fig:fig8}
\end{figure}

Figure~\ref{fig:fig8} shows Poincar\'e plots at four representative times during two burst--relaxation cycles.
At the burst times $t=2200$ and 3050, scattered field-line intersections extend over $r\simeq0.38$--0.65 and $r\simeq0.40$--0.65, respectively, across the equilibrium $q=2$ surface at $r=0.6$.
These patterns indicate extensive magnetic stochasticity in the region where turbulent transport is concentrated.
In contrast, at the subsequent relaxation times $t=2650$ and 3500, a coherent $2/1$ magnetic island chain reappears near the $q=2$ surface, together with well-defined magnetic flux surfaces around the island. 

The coherent $2/1$ magnetic island chain and surrounding well-defined magnetic flux surfaces coexist with nearly zero $E\times B$ particle and ion-temperature fluxes at the sampled relaxation times (Fig.~\ref{fig:fig6}).
During bursts, enhanced $E\times B$ transport coincides with broadband fluctuation spectra and extensive magnetic stochasticity (Figs.~\ref{fig:fig7} and~\ref{fig:fig8}). 

Because the nonlinear magnetic-field corrections to parallel electron heat conduction are omitted in the present simulations (Sec.~\ref{subsubsec:fullB_heat} and Appendices~\ref{app:electron-flutter} and~\ref{app:fullB-heat}), radial electron conductive heat transport due to magnetic flutter is not included self-consistently.
The transport results discussed here are therefore limited to the $E\times B$ particle and ion-temperature fluxes, while the Poincar\'e plots characterize the evolution of magnetic topology. 

\begin{figure}[tbp]
  \centering
  \begin{tabular}{cc}
    \includegraphics[width=0.39\textwidth,height=0.68\textheight,keepaspectratio]{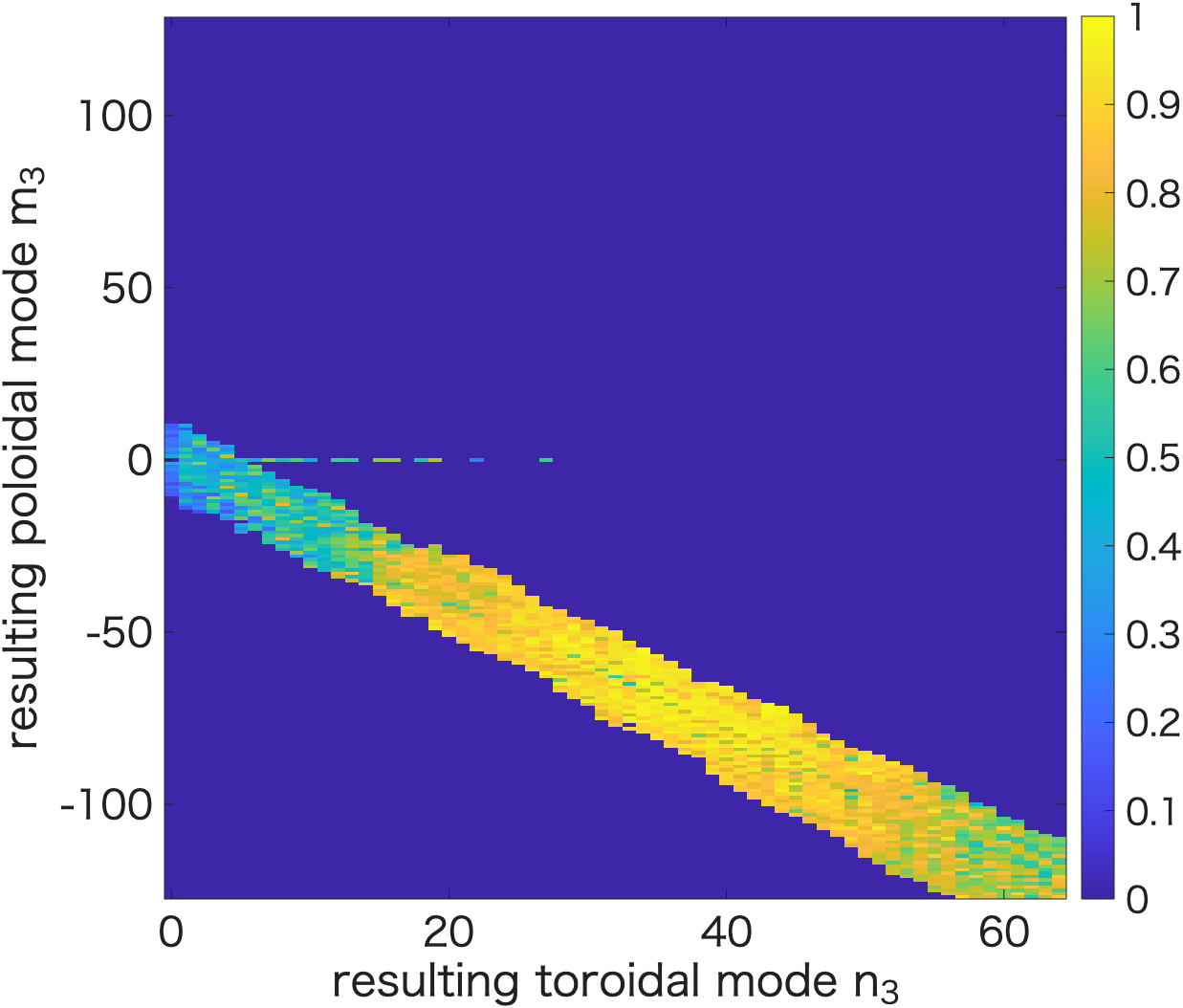}
    &
    \includegraphics[width=0.39\textwidth,height=0.68\textheight,keepaspectratio]{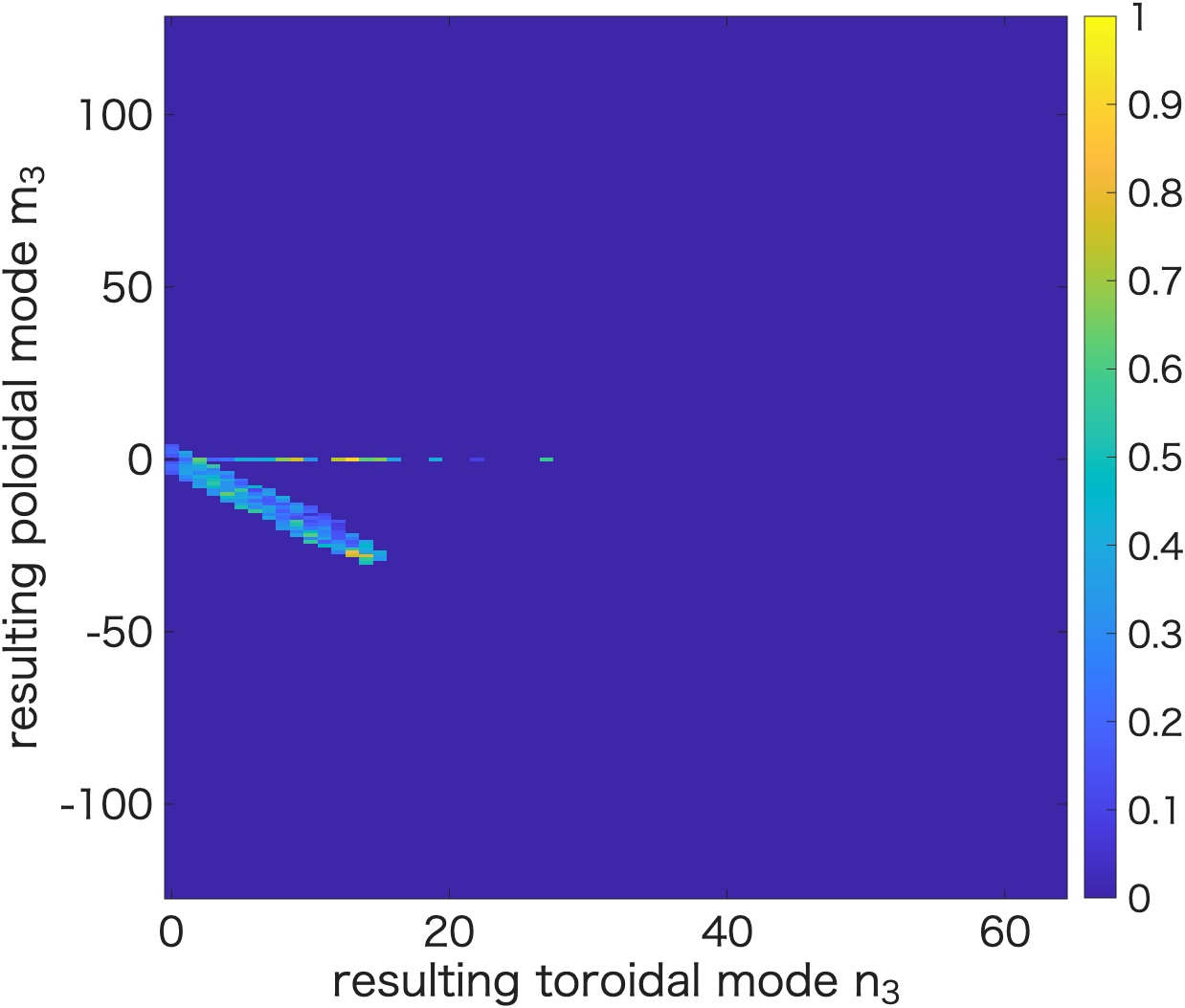}
    \\[-1mm]
    {\footnotesize (a) $t=2200$} & {\footnotesize (b) $t=2650$}
    \\[2mm]
    \includegraphics[width=0.39\textwidth,height=0.68\textheight,keepaspectratio]{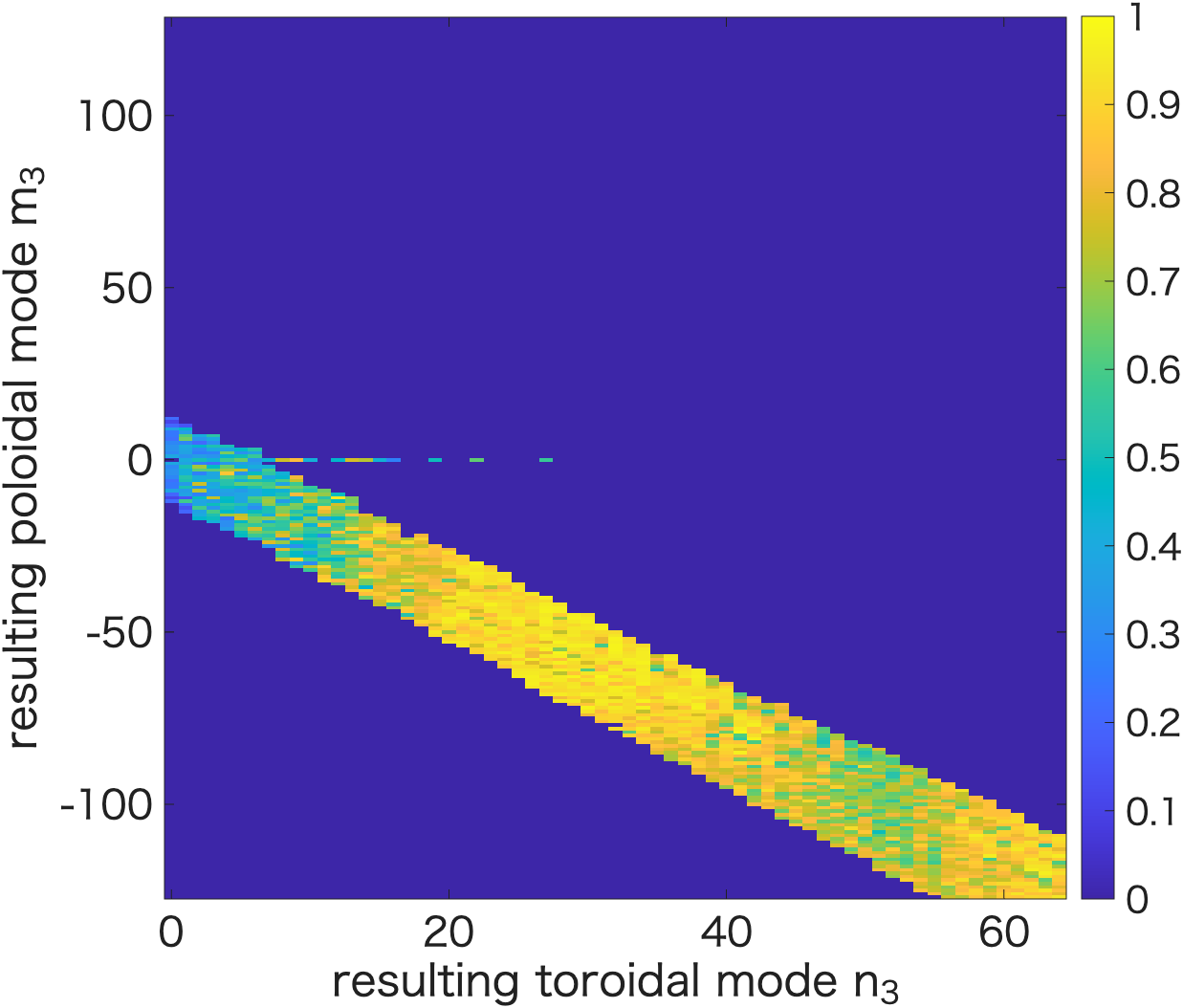}
    &
    \includegraphics[width=0.39\textwidth,height=0.68\textheight,keepaspectratio]{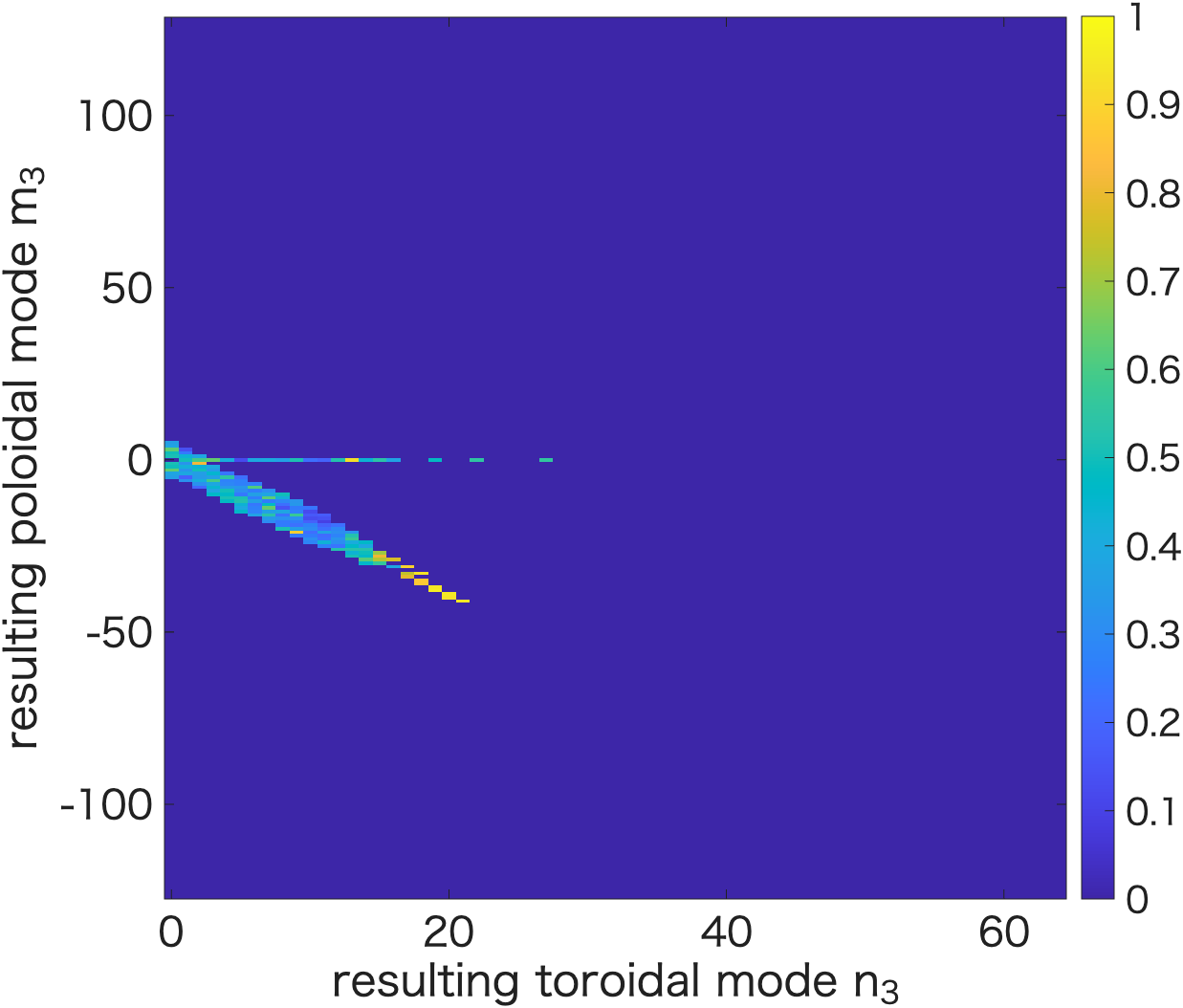}
    \\[-1mm]
    {\footnotesize (c) $t=3050$} & {\footnotesize (d) $t=3500$}
  \end{tabular}
\caption{Squared self-bicoherence of the magnetic-flux variable $A$ for sum interactions.
For each result mode $(m_3,n_3)$, the color indicates the maximum $b^2_{123}$ among the analyzed mode pairs satisfying $\mathbf{k}_1+\mathbf{k}_2=\mathbf{k}_3$.
Panels (a) and (c) correspond to the burst phases (analysis windows near $t=2200$ and 3050), whereas panels (b) and (d) correspond to the relaxation phases (analysis windows near $t=2650$ and 3500).
These phases are also illustrated by the Poincar\'e plots in Fig.~\ref{fig:fig8}.}
  \label{fig:fig9}
\end{figure}

Figure~\ref{fig:fig9} compares the squared self-bicoherence of the magnetic-flux variable $A$ during the burst and relaxation phases.
The analysis considers mode pairs satisfying the sum-interaction condition $\mathbf{k}_1+\mathbf{k}_2=\mathbf{k}_3$.
For each mode $\mathbf{k}_3=(m_3,n_3)$, the largest $b^2_{123}$ among the analyzed pairs is plotted. 
For $n_3\ne0$, a pronounced ridge of high bicoherence values follows $m_3\simeq-2n_3$, along the line corresponding to the helicity of the $q=2$ resonance.
During the burst phases near $t=2200$ and 3050, the ridge extends to high toroidal mode numbers across nearly the full displayed range.
During the relaxation phases near $t=2650$ and 3500, however, the ridge becomes substantially shorter.
For example, in the analysis window near $t=2650$, high bicoherence values are largely confined to $n_3\lesssim25$ and $|m_3|\lesssim50$.
The difference-interaction maps (not shown) exhibit a similar extension of the ridge during bursts and contraction during relaxation.
The maps show which result modes exhibit high bicoherence values but do not identify the specific input-mode pairs that yield these values. 
A shorter bicoherence ridge alone does not establish weaker nonlinear coupling among the magnetic-flux components.

To identify which mode pairs may contribute to the fundamental $2/1$ magnetic response, the bispectrum and squared bicoherence are examined for a fixed result mode $(m_3,n_3)=(-2,1)$.
The analysis considers difference interactions satisfying $\mathbf{k}_1-\mathbf{k}_2=(-2,1)$, with both input modes restricted to positive toroidal mode numbers ($n_1,n_2>0$).
The complex Fourier amplitudes of $A$ are averaged over the radial interval $0.45\leq r\leq0.65$, where the $E\times B$ fluxes are concentrated during bursts.
Four time windows are used ($t=2120$--2320, 2540--2740, 2940--3140, and 3400--3600), each containing 11 snapshots separated by 20 units of normalized time.
The temporal mean of each complex Fourier amplitude is subtracted, and a mean-square amplitude cutoff of $10^{-20}$ is applied to all three participating modes.

In the difference-interaction analysis (results not shown), the maximum bispectrum magnitude $|B_{123}|$ within the ITG-related band ($8\leq n_1,n_2\leq12$) is more than three orders of magnitude larger in each burst window than in the subsequent relaxation window.
However, the squared bicoherence in this band does not increase systematically during bursts.
The increase in $|B_{123}|$ may therefore reflect larger magnetic fluctuation amplitudes and does not necessarily indicate stronger three-wave correlations. 

The present analysis identifies candidate mode pairs for nonlinear interactions involving the fundamental $2/1$ magnetic component but does not determine the direction or rate of energy transfer.
Because only the magnetic-flux variable $A$ is analyzed and input modes with $n=0$ are excluded, energy exchange involving ZFs is not directly assessed.
Clarifying the nonlinear energy exchange among ITG-related fluctuations, ZFs, and the fundamental $2/1$ magnetic component requires an evaluation of signed triadic energy-transfer rates using the nonlinear terms of the six-field model. 

\FloatBarrier
\subsection{Effect of selective damping of the resonant magnetic response}
\label{sec:damped-psi21}

The reference simulation alone cannot establish whether the resonant magnetic response contributes to the recovery of low $E\times B$ transport between bursts.
To test this, an additional simulation is performed with selective damping of the fundamental $2/1$ magnetic-flux component $\psi_{-2,1}\equiv A_{-2,1}$.
The prescribed equilibrium ($r_s=0.6$) and the initial density and temperature profiles are unchanged, while the profile perturbations remain free to evolve.
At each radius, the additional damping term in the evolution equation for $A_{-2,1}$ is defined as
\[
 \left.\frac{\partial A_{-2,1}}{\partial t}\right|_{\mathrm d}
 =-\gamma_{\mathrm d}A_{-2,1},
 \qquad \gamma_{\mathrm d}=0.12 .
\]
The corresponding physical damping rate is $\gamma_{\mathrm d}/\tau_0$.
To account for electron inertia, the damping is implemented by adding $-\gamma_{\mathrm d}(A_{-2,1}-d_e^2J_{-2,1})$ to the $(-2,1)$ component of the generalized Ohm law in Eq.~\eqref{eq:ohm_full}.
All linear and nonlinear couplings retained in the reference simulation remain active.

Because the magnetic-flux field is real, the complex conjugate component $A_{2,-1}=A_{-2,1}^{*}$ is implicit in the stored half-spectrum [Eq.~\eqref{eq:operators-main}].
The added damping therefore acts on both Fourier components of the real fundamental $2/1$ magnetic perturbation.
No additional damping is applied directly to any other stored magnetic Fourier component, including higher harmonics such as $(-4,2)$, or to any of the nonmagnetic fields.

\begin{figure}[htbp]
 \centering
 \pan{0.49}{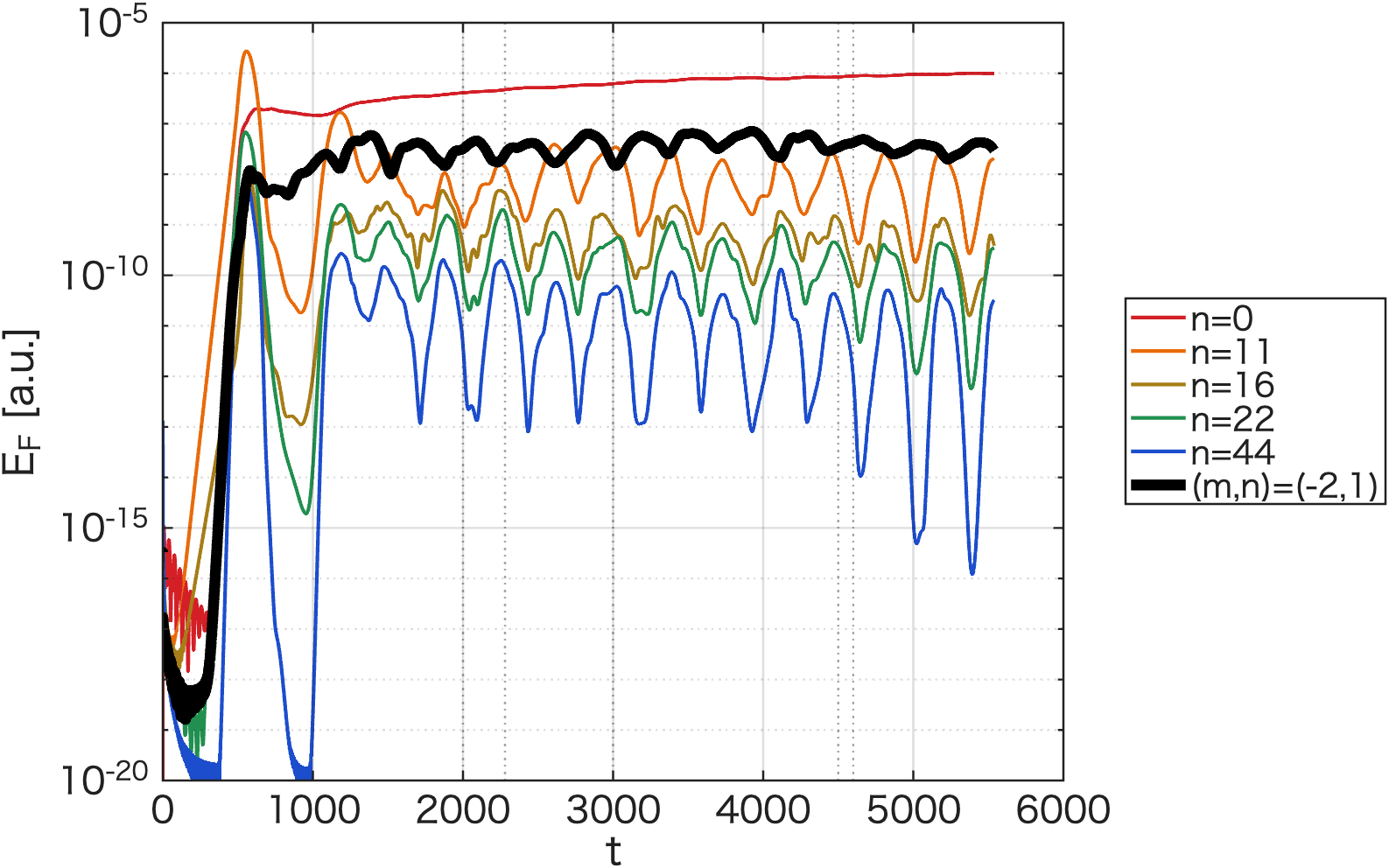}{(a) Generalized-potential activity}\hfill
 \pan{0.49}{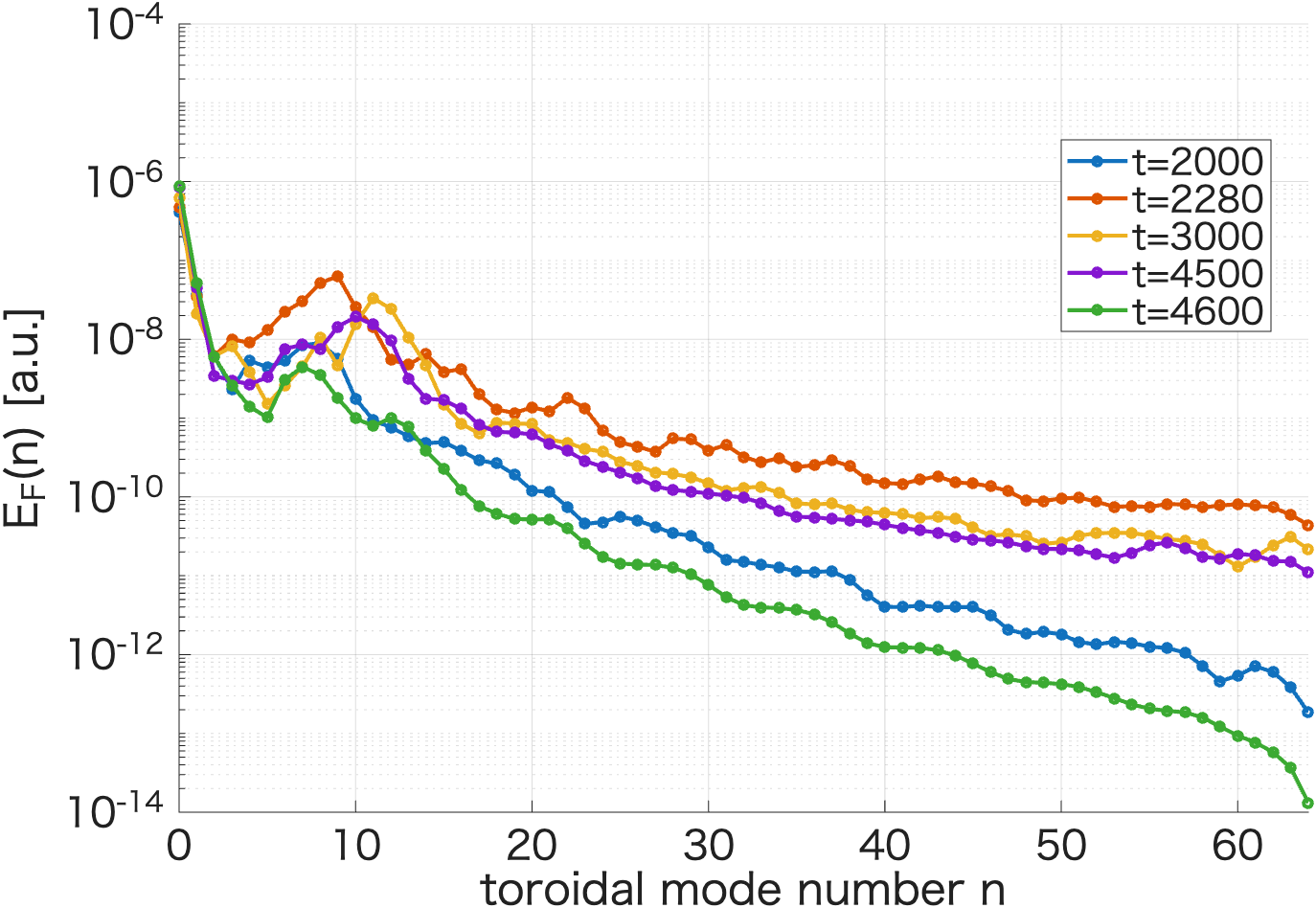}{(b) Toroidal spectra at selected times}
\caption{Generalized-potential measures in the simulation with selective damping of the fundamental $2/1$ magnetic-flux component $A_{-2,1}$.
(a) Time evolution of the poloidally summed measures $E_F(n,t)$ for $n=0$, 11, 16, 22, and 44 (colored curves), and the single-mode measure $E_F(-2,1,t)$ (thick black curve).
The same modes are shown in Fig.~\ref{fig:fig3} for the reference case.
(b) Toroidal spectra $E_F(n,t)$ at $t=2000$, 2280, 3000, 4500, and 4600, as marked by the vertical dotted lines in panel (a).
Both panels use logarithmic vertical axes.}
 \label{fig:damped-dynamics}
\end{figure}

Figure~\ref{fig:damped-dynamics}(a) shows the time evolution of the generalized-potential measures for the same selected modes as in Fig.~\ref{fig:fig3}, while panel (b) shows the toroidal spectra $E_F(n,t)$ at five selected times.
Following the initial large peaks, $E_F(n,t)$ for $n=11$, 16, 22, and 44 continues to exhibit repeated growth and decay, while $E_F(0,t)$ gradually increases at late times.
Compared with the reference case (Fig.~\ref{fig:fig3}), the decreases in $E_F(22,t)$ and $E_F(44,t)$ between successive peaks are generally less pronounced.
In particular, after the initial bursts, $E_F(44,t)$ remains above the lower plotting limit of $10^{-20}$, unlike in the reference case.

At late times, the generalized-potential measure of the individual $(-2,1)$ component, $E_F(-2,1,t)$, frequently exceeds the poloidally summed measure $E_F(11,t)$ between bursts.
Thus, a substantial generalized-potential perturbation with the fundamental $2/1$ helicity persists despite the selective damping of the corresponding magnetic-flux component $A_{-2,1}$.
The mechanism responsible for sustaining $F_{-2,1}$ remains to be determined. 

Figure~\ref{fig:damped-dynamics}(b) shows that the generalized-potential spectrum extends to high toroidal mode numbers at all five sampled times.
None of these spectra exhibits the pronounced suppression of high-$n$ components observed during relaxation in the reference case (Fig.~\ref{fig:fig7}).

\begin{figure}[htbp]
 \centering
 \pan{0.49}{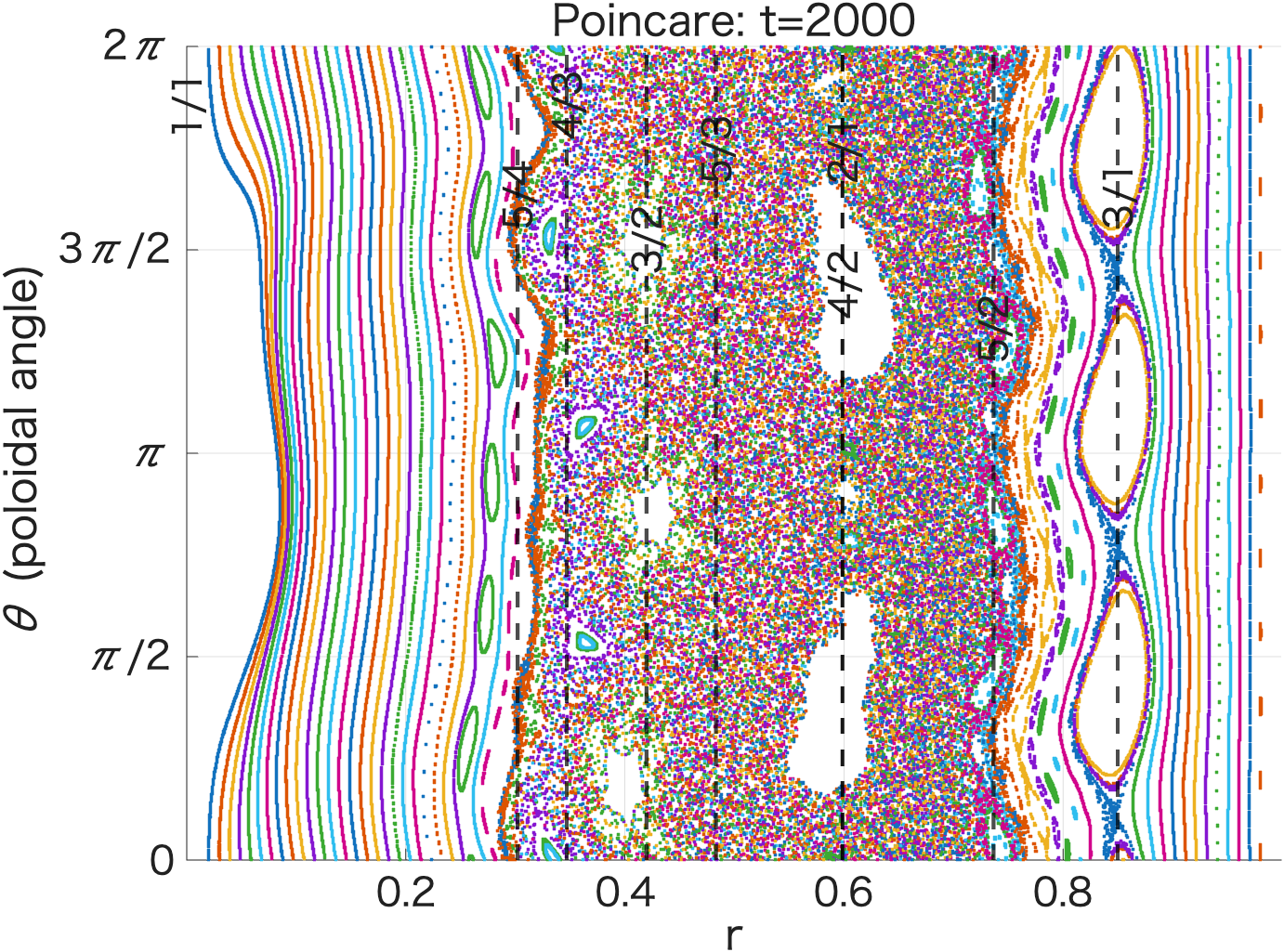}{(a) $t=2000$}\hfill
 \pan{0.49}{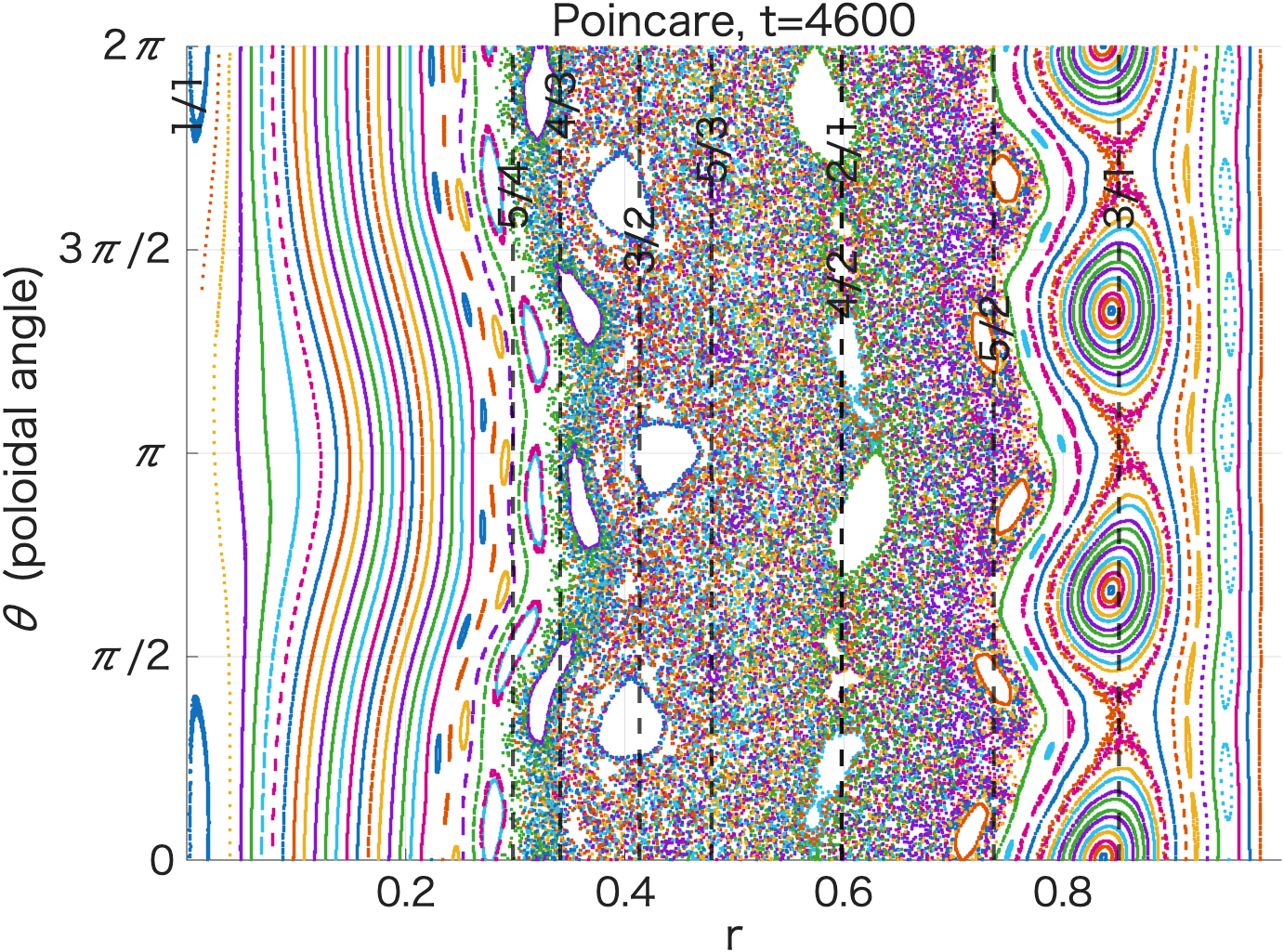}{(b) $t=4600$}
\caption{Poincar\'e plots at (a) $t=2000$ and (b) $t=4600$ in the simulation with selective damping of $A_{-2,1}$.
Dashed lines and labels indicate the radial locations of the rational surfaces.
Neither panel shows a well-defined $2/1$ magnetic island chain near $r\simeq0.6$.
Scattered field-line intersections are visible at intermediate radii in both panels, and a prominent $3/1$ magnetic island chain is visible near $r\simeq0.85$, particularly in panel (b).}
 \label{fig:damped-topology}
\end{figure}

Figure~\ref{fig:damped-topology} shows Poincar\'e plots at $t=2000$ and 4600 in the damped case.
Neither plot shows the well-defined $2/1$ magnetic island chain near $r\simeq0.6$ observed during relaxation in the reference case (Fig.~\ref{fig:fig8}).
Both plots nevertheless exhibit scattered field-line intersections over a broad range of intermediate radii, indicating that magnetic stochasticity is still present at these times.
A prominent $3/1$ magnetic island chain is also visible near the $q=3$ surface at $r\simeq0.85$, particularly at $t=4600$. 

\begin{figure}[htbp]
 \centering
 \pan{0.49}{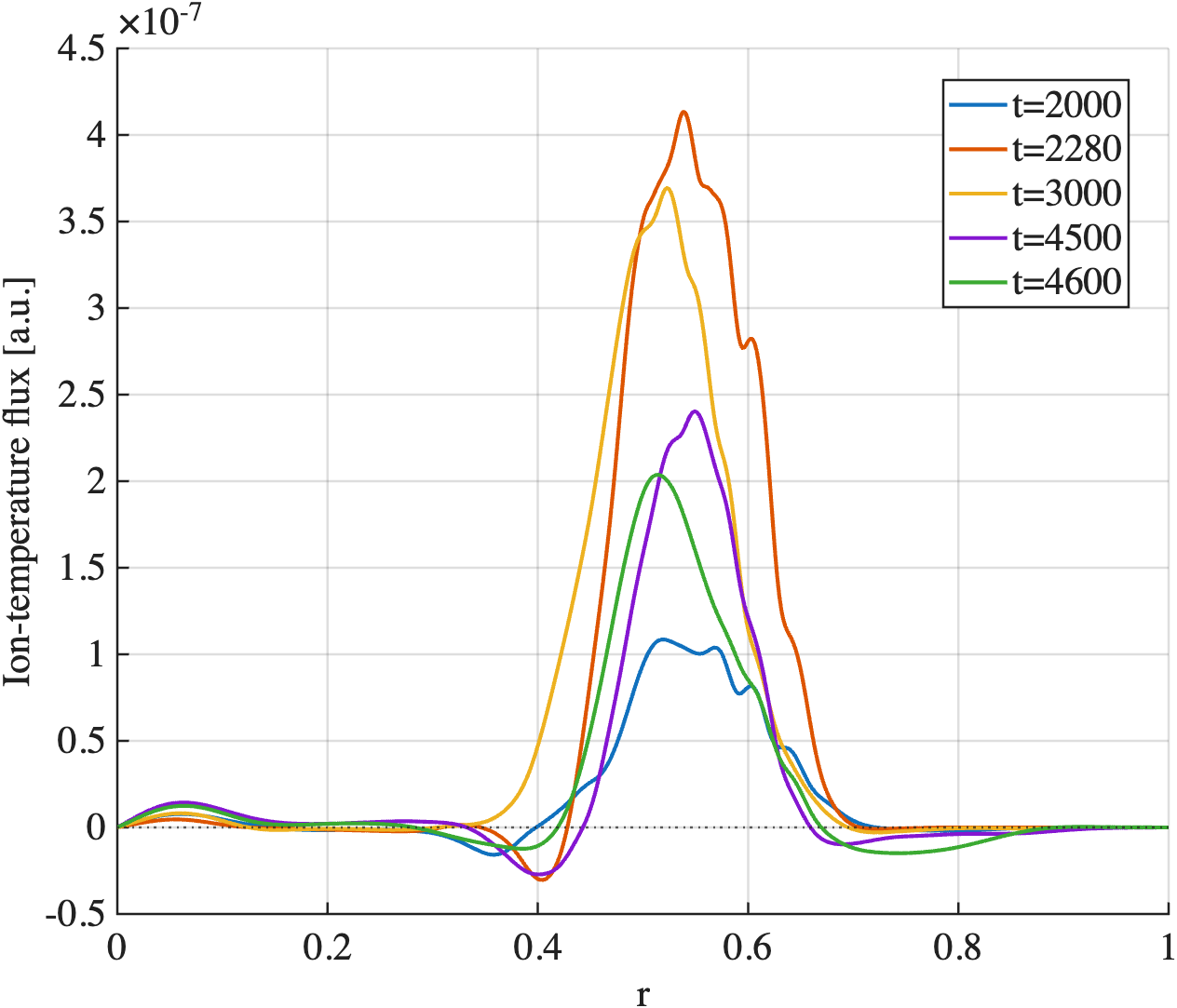}{(a) Ion-temperature flux $q_i$}\hfill
 \pan{0.49}{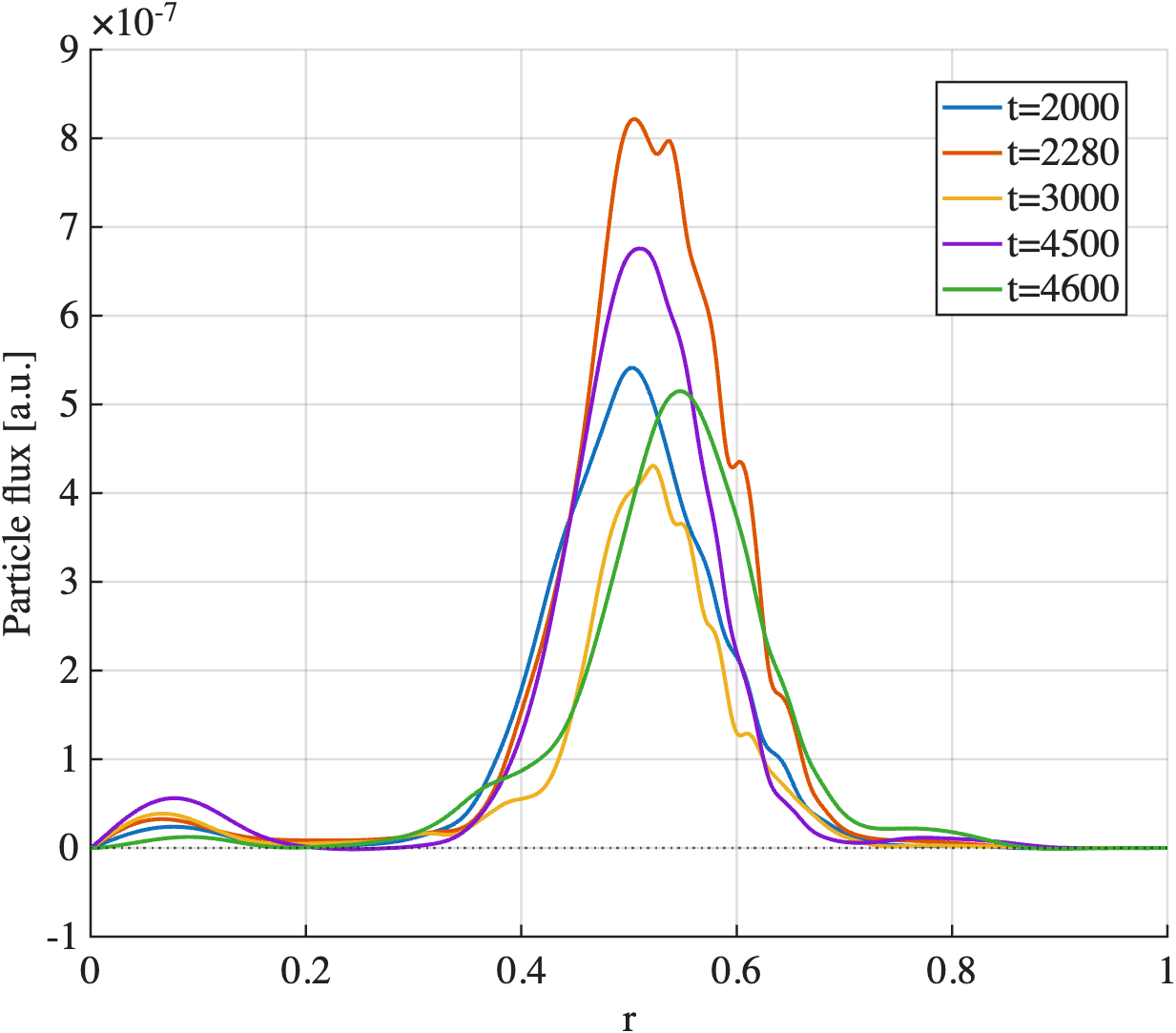}{(b) Particle flux $\Gamma_n$}
\caption{Radial profiles of the $E\times B$ fluxes of (a) ion temperature ($q_i$) and (b) particles ($\Gamma_n$) in the simulation with selective damping of $A_{-2,1}$.
The profiles are shown at $t=2000$, 2280, 3000, 4500, and 4600, corresponding to the times used for the toroidal spectra in Fig.~\ref{fig:damped-dynamics}(b).
Both fluxes exhibit positive peaks mainly within $0.4\lesssim r\lesssim0.65$ at all five sampled times, in contrast to the near-zero fluxes at the sampled relaxation times in the reference case (Fig.~\ref{fig:fig6}).}
 \label{fig:damped-flux}
\end{figure}

Figure~\ref{fig:damped-flux} shows radial profiles of the ion-temperature and particle $E\times B$ fluxes at the five times used for the toroidal spectra in Fig.~\ref{fig:damped-dynamics}(b).
At all five times, both fluxes exhibit positive peaks mainly within $0.4\lesssim r\lesssim0.65$, in contrast to the nearly vanishing fluxes observed during relaxation in the reference case at the sampled times (Fig.~\ref{fig:fig6}).
For both fluxes, the largest peak among the five profiles occurs at $t=2280$. 

These results support a role for the fundamental $2/1$ magnetic response in the suppression of high-$n$ fluctuations and the recovery of low $E\times B$ fluxes between bursts in the reference case.
The comparison does not distinguish direct suppression of ITG fluctuations by the coherent magnetic island from indirect effects mediated by the evolving density and temperature profiles or nonlinear interactions, including those involving ZFs. 

\FloatBarrier
\subsection{Equilibrium safety-factor scan with different
\texorpdfstring{$q=2$}{q=2} surface locations}
\label{sec:q2-position}

\begin{figure}[htbp]
 \centering
 \includegraphics[width=0.6\linewidth]{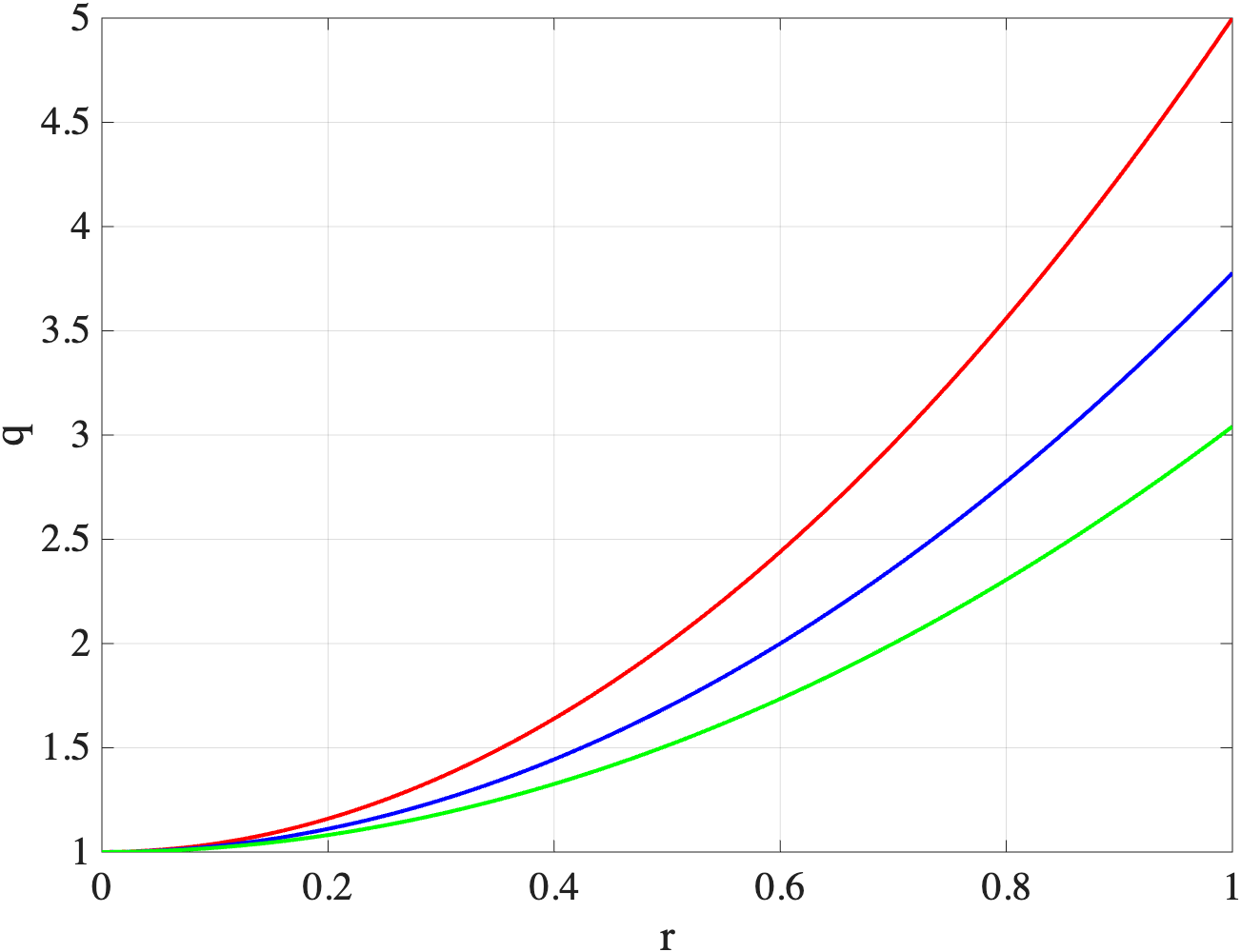}
\caption{Prescribed equilibrium safety-factor profiles with the $q=2$ surface located at $r_s=0.5$ (red), $0.6$ (blue, reference case), and $0.7$ (green).
All three profiles satisfy $q_{\mathrm{eq}}(0)=1$ and are given by Eq.~\eqref{eq:qprofile-quadratic}.
The steepest initial ion-temperature gradient is located at $r_{0,T_i}=0.5$ in all three cases.}
 \label{fig:qprofile-scan}
\end{figure}

Three equilibrium safety-factor profiles are compared without selective magnetic damping to examine how the equilibrium magnetic configuration affects long-time fluctuation dynamics and $E\times B$ transport.
The initial density and temperature profiles and the prescribed diffusion coefficients are identical in all three cases.
The total density and temperature profiles remain free to evolve in each simulation.
Figure~\ref{fig:qprofile-scan} shows the three equilibrium safety-factor profiles obtained from Eq.~\eqref{eq:qprofile-analytic} with $r_s=0.5$, 0.6 (reference case), and 0.7, while $q_0=1$, $q_{\mathrm{ref}}=2$, and $b_q=1$ are fixed.
In all three cases, the steepest initial ion-temperature gradient is located at $r_{0,T_i}=0.5$.
The radial separation between the $q=2$ surface and this location, defined as $\Delta r_s=r_s-r_{0,T_i}$, is therefore 0, 0.1, and 0.2 for the three cases, respectively.

Changing $r_s$ shifts not only the $q=2$ surface but also the other rational surfaces and modifies the magnetic shear in the ion-temperature-gradient region.
For the equilibrium safety-factor profile given by Eq.~\eqref{eq:qprofile-quadratic}, the dimensionless magnetic shear is
\[
 \hat{s}(r)
 =\frac{r}{q_{\mathrm{eq}}} \frac{\mathrm d q_{\mathrm{eq}}}{\mathrm dr}
 =\frac{2r^2}{r_s^2+r^2}.
\]
At the location of the steepest initial ion-temperature gradient ($r=0.5$), $q_{\mathrm{eq}}$ decreases from 2 to 1.694 and 1.510 as $r_s$ increases from 0.5 to 0.6 and 0.7, respectively.
The corresponding magnetic shear decreases from 1 to 0.820 and 0.676.
In contrast, the magnetic shear at the $q=2$ surface itself is $\hat{s}(r_s)=1$ in all three cases.
The present scan therefore examines the dependence on the equilibrium safety-factor profile rather than isolating the effect of the $q=2$ surface location.

\begin{figure}[htbp]
 \centering
 \pan{0.84}{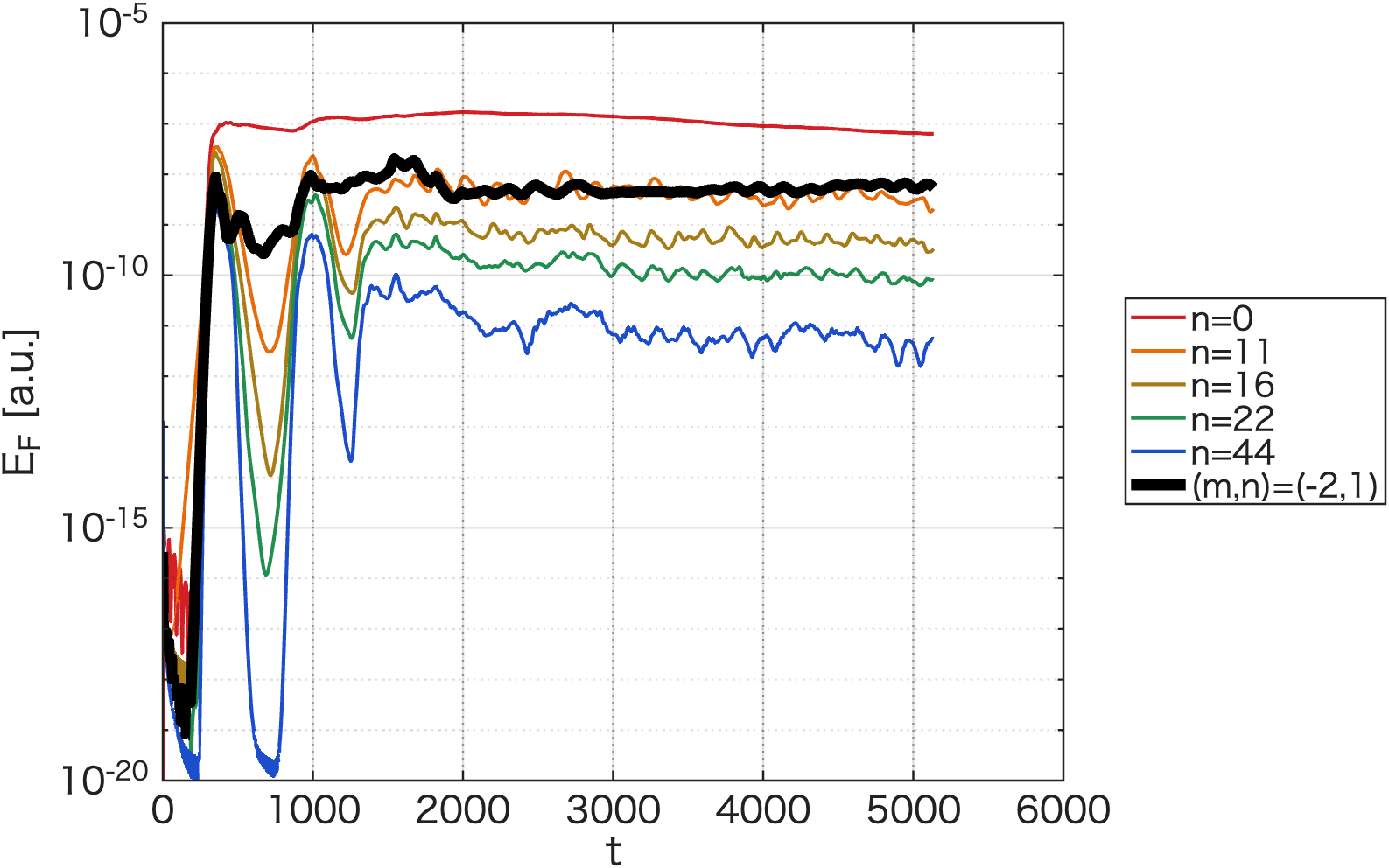}{(a) Generalized-potential activity}\par\medskip
 \pan{0.62}{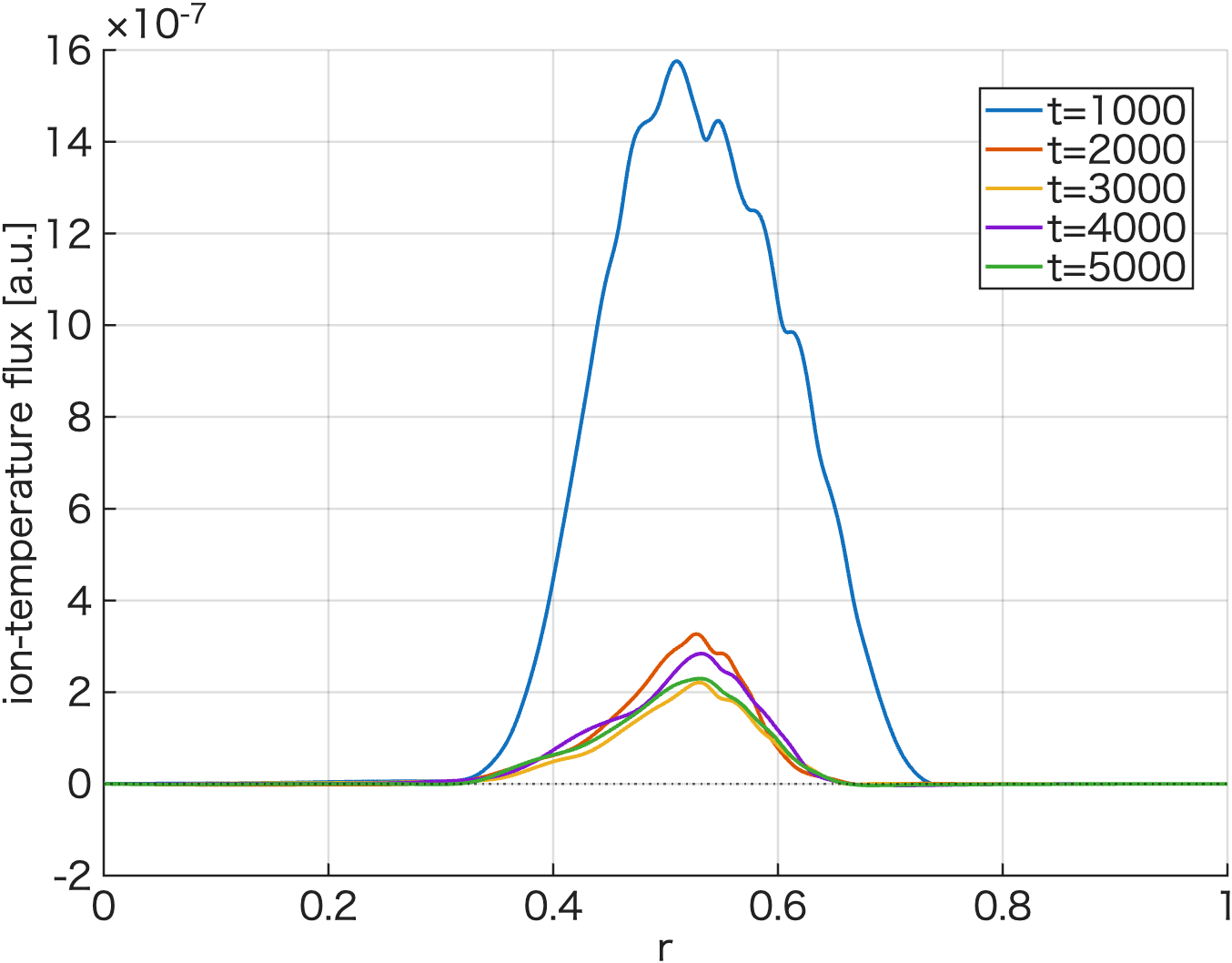}{(b) Ion-temperature flux $q_i$}
\caption{Generalized-potential measures and ion-temperature $E\times B$ flux for $r_s=0.5$, where the $q=2$ surface coincides with the location of the steepest initial ion-temperature gradient.
(a) Time evolution of the poloidally summed measures $E_F(n,t)$ for $n=0$, 11, 16, 22, and 44 (colored curves), and the single-mode measure $E_F(-2,1,t)$ (thick black curve), on a logarithmic vertical axis.
The same modes are shown in Fig.~\ref{fig:fig3} for the reference case.
(b) Radial profiles of the ion-temperature flux $q_i$ at $t=1000$, 2000, 3000, 4000, and 5000, as marked by the vertical dotted lines in panel (a).
Compared with the profile at $t=1000$, the four later profiles are radially narrower and have lower but finite peaks near $r\simeq0.53$.}
 \label{fig:rs05-dynamics}
\end{figure}

For $r_s=0.5$, the $q=2$ surface coincides with the location of the steepest initial ion-temperature gradient.
Figure~\ref{fig:rs05-dynamics}(a) shows the time evolution of the generalized-potential measures, while panel (b) shows radial profiles of the ion-temperature $E\times B$ flux.
After the initial large peaks, the nonaxisymmetric measures exhibit relatively small, irregular variations rather than the pronounced recurrent peaks observed in the reference case (Fig.~\ref{fig:fig3}).
Although $E_F(22,t)$ and $E_F(44,t)$ decrease substantially from their initial maxima, their late-time values remain several orders of magnitude above those reached between bursts in the reference case.
At late times, the single-mode measure $E_F(-2,1,t)$ remains comparable to the poloidally summed measure $E_F(11,t)$ but does not exhibit the large recurrent peaks observed in the reference case.

Figure~\ref{fig:rs05-dynamics}(b) shows that the peak value of the ion-temperature flux decreases from approximately $1.6\times10^{-6}$ at $t=1000$ to $(2.0\text{--}3.3)\times10^{-7}$ at $t=2000$, 3000, 4000, and 5000.
The four later profiles are radially narrower than that at $t=1000$, with peaks at $r\simeq0.53$, close to the location of the steepest initial ion-temperature gradient.
The reduction in the high-$n$ components of $E_F$ after their initial peaks is thus accompanied by a decrease in the ion-temperature flux.
However, the flux remains finite at all four later sampled times, in contrast to the near-zero fluxes observed at the sampled relaxation times in the reference case (Fig.~\ref{fig:fig6}).
The coincidence of the $q=2$ surface with the initial ion-temperature-gradient maximum may modify the interaction between ITG-related fluctuations and the resonant magnetic response. 

\begin{figure}[htbp]
 \centering
 \pan{0.84}{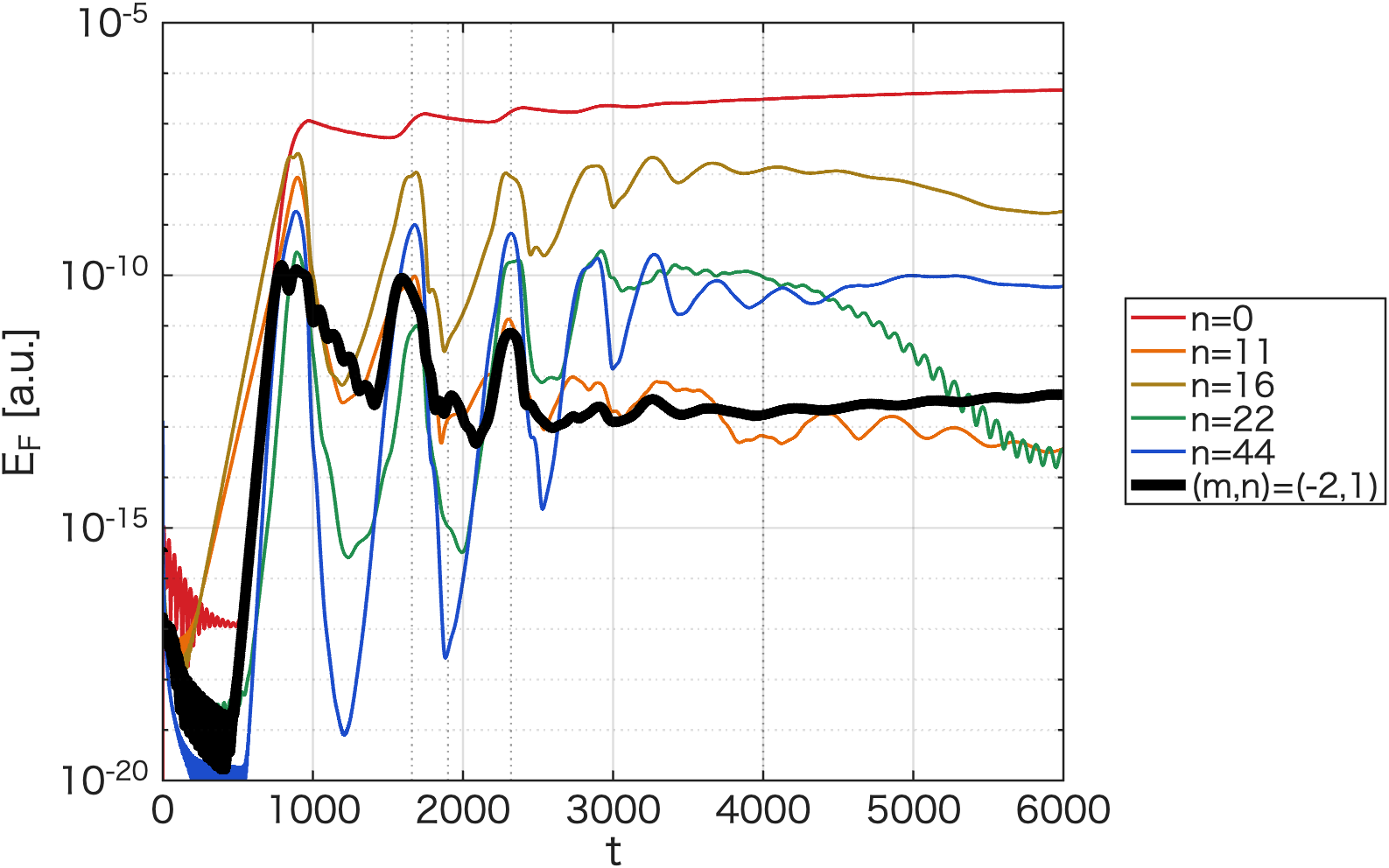}{(a) Generalized-potential activity}\par\medskip
 \pan{0.62}{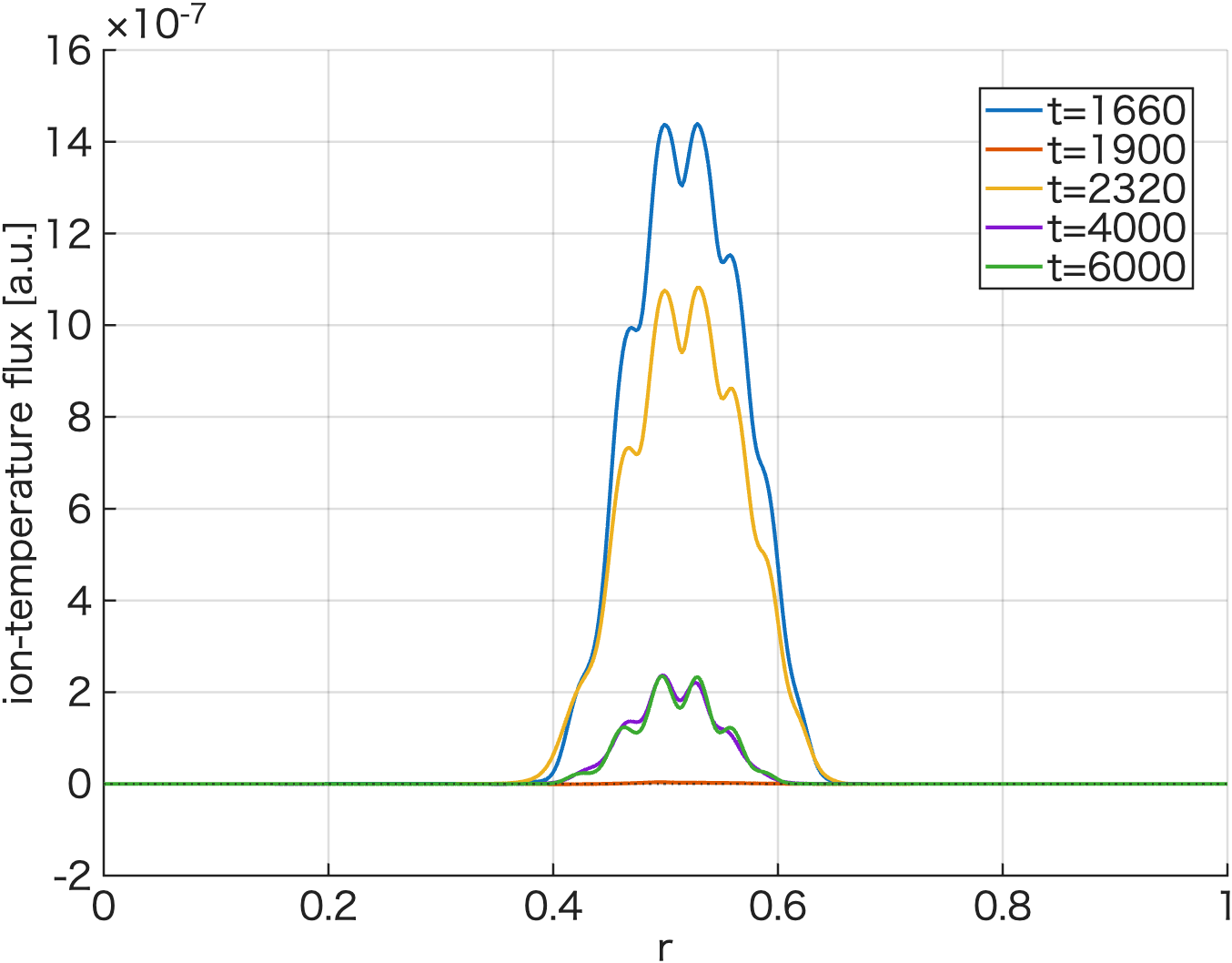}{(b) Ion-temperature flux $q_i$}
\caption{Generalized-potential measures and ion-temperature $E\times B$ flux for $r_s=0.7$.
(a) Time evolution of the poloidally summed measures $E_F(n,t)$ for $n=0$, 11, 16, 22, and 44 (colored curves), and the single-mode measure $E_F(-2,1,t)$ (thick black curve), on a logarithmic vertical axis.
The same modes are shown in Fig.~\ref{fig:fig3} for the reference case.
(b) Radial profiles of the ion-temperature flux $q_i$ at $t=1660$, 1900, 2320, 4000, and 6000.
The vertical dotted lines in panel (a) mark the first four sampling times, while $t=6000$ corresponds to the right boundary of the plot.
The flux is nearly zero at $t=1900$, whereas the profiles at $t=4000$ and 6000 retain finite peaks near $r=0.5$--0.53.}
 \label{fig:rs07-dynamics}
\end{figure}

For $r_s=0.7$, the radial separation between the $q=2$ surface and the location of the steepest initial ion-temperature gradient is $\Delta r_s=0.2$, twice that in the reference case.
Figure~\ref{fig:rs07-dynamics}(a) shows that the large recurrent peaks in $E_F$ observed during the early evolution have weakened substantially by $t\simeq3500$--4000, in contrast to the reference case, where large peaks recur throughout the simulated interval.
At late times, $E_F(16,t)$ is the largest of the displayed nonaxisymmetric measures, and $E_F(44,t)$ eventually exceeds both $E_F(11,t)$ and $E_F(22,t)$.
The single-mode measure $E_F(-2,1,t)$ decreases markedly after the early bursts and no longer exhibits large recurrent peaks, whereas $E_F(0,t)$ remains elevated. 

Figure~\ref{fig:rs07-dynamics}(b) shows that the peak value of the ion-temperature flux decreases from approximately $1.4\times10^{-6}$ at $t=1660$ to nearly zero at $t=1900$ and then increases to approximately $1.1\times10^{-6}$ at $t=2320$.
At $t=4000$ and 6000, the flux profiles have nearly identical shapes, with peak values of approximately $2.4\times10^{-7}$ within $0.5\lesssim r\lesssim0.53$.
Thus, despite the weakening of the large recurrent peaks in $E_F$, finite ion-temperature fluxes are observed at both late-time samples, in contrast to the near-zero flux at $t=1900$.
The particle flux exhibits a similar trend, with nearly zero flux at $t=1900$ and small peaks near $r\simeq0.5$ at $t=4000$ and 6000 (profiles not shown).

A Poincar\'e plot at $t=6000$ (not shown) reveals scattered field-line intersections over $0.4\lesssim r\lesssim0.62$, inside the $q=2$ surface at $r=0.7$.
This region includes the radial location of the ion-temperature flux peak at $r\simeq0.5$--0.53.
Thus, magnetic stochasticity and finite ion-temperature flux coexist in the radial region of the steep initial ion-temperature gradient even after the large recurrent peaks in $E_F$ have weakened. 
For $r_s=0.7$, the equilibrium $q=3/2$ surface is located at $r=r_s/\sqrt{2}\simeq0.495$, compared with $r\simeq0.424$ in the reference case.
This surface lies close to the location of the steepest initial ion-temperature gradient ($r=0.5$) and within the radial range of the scattered field-line intersections observed at $t=6000$. 

Finite ion-temperature $E\times B$ fluxes remain at the later sampled times in both the $r_s=0.5$ and $0.7$ cases, although large recurrent peaks in $E_F$ are absent or have weakened.
Thus, reduced burst activity does not necessarily imply recovery of the near-zero-flux state observed at the sampled relaxation times in the reference case.
The relative contributions of changes in linear ITG instability, profile evolution, and the radial overlap between ITG-related fluctuations and resonant magnetic perturbations remain unresolved.

\FloatBarrier
\section{Conclusions and future work}
\label{sec:discussion}

Long-time global simulations of finite-$\beta$ ITG turbulence with NAGI-R6F show that the recovery of low $E\times B$ particle and ion-temperature fluxes between bursts is sensitive to both the fundamental $2/1$ magnetic response and the equilibrium safety-factor profile.
The simulations evolve the angle-averaged density and temperature profiles, while the adopted diffusion model tends to restore the reference temperature profiles.

The full six-field formulation admits a quadratic perturbation-energy conservation law for $H$ in the undriven, dissipation-free limit under the boundary and operator assumptions specified in Appendix~\ref{app:yagi-energy}.
This formal result does not establish exact numerical energy conservation for the present driven, dissipative simulations, which use truncated FLR and parallel heat-conduction operators.

The reference case exhibits recurrent burst--relaxation cycles up to $t=6000$.
At the sampled relaxation times, the particle and ion-temperature $E\times B$ fluxes are nearly zero, high-$n$ activity is reduced, and a coherent $2/1$ magnetic island chain reappears.
With selective damping of the fundamental $2/1$ magnetic-flux component $A_{-2,1}$, recurrent peaks in $E_F$ persist, but high-$n$ components show less pronounced decreases between peaks.
Both fluxes are finite at all five sampled times.
These observations support a role for the resonant magnetic response in the recovery of low $E\times B$ fluxes.
They do not distinguish direct suppression of ITG fluctuations by the island from indirect effects mediated by the evolving profiles or nonlinear interactions, including those involving ZFs.

The equilibrium scan yields different long-time transport behavior despite identical initial density and temperature profiles and prescribed diffusion coefficients.
For $r_s=0.5$ and 0.7, finite ion-temperature $E\times B$ fluxes are observed at the sampled late times when large recurrent peaks in $E_F$ are absent or have weakened.
Thus, reduced burst activity does not imply recovery of a near-zero-flux state.
Because changing $r_s$ also modifies the magnetic shear and shifts other rational surfaces, these differences cannot be attributed solely to the $q=2$ surface location.

The transport conclusions are limited to the diagnosed $E\times B$ particle and ion-temperature fluxes.
The radial electron conductive heat flux associated with magnetic flutter is not evaluated self-consistently because higher-order magnetic corrections to the parallel heat-conduction operator are omitted in the present simulations.

Future work will investigate the mechanisms through which the resonant magnetic response affects the recovery of low $E\times B$ fluxes between bursts.
The radial locations and widths of ITG-related fluctuations and resonant magnetic perturbations will be tracked together with the evolving ion-temperature gradient to quantify their radial overlap during the burst and relaxation phases.
Additional equilibrium scans will vary the $q=2$ surface location while keeping the magnetic shear near $r=0.5$ and the locations of selected low-order rational surfaces as close as possible to their reference values.
These scans will help distinguish the effect of the $q=2$ surface location from those of the accompanying changes in the equilibrium safety-factor profile. 

To identify the nonlinear energy-transfer pathways, signed triadic energy-transfer rates will be evaluated from the nonlinear terms of the implemented six-field equations.
The analysis will focus on energy transfers involving ITG-related fluctuations, ZFs, and resonant magnetic modes, particularly the fundamental $2/1$ magnetic component.
The transfer rates will be compared between burst and relaxation phases in the reference simulation, and the effects of selectively damping $A_{-2,1}$ on these transfers will be examined.
The perturbation-energy budget will account for the effects of operator truncations and distinguish conservative energy transfers from energy input and dissipation, including the imposed magnetic damping.

Another direction for future work is to investigate radial electron heat transport due to magnetic flutter.
The complete parallel heat-conduction operator derived in Appendix~\ref{app:fullB-heat} will be implemented in NAGI-R6F to allow self-consistent evaluation of the radial electron conductive heat flux $\langle b_r q_{\parallel e}^{\mathrm{full}}\rangle_{\theta,\zeta}$.
Simulations with this operator will examine how magnetic-flutter heat transport affects the evolution of the electron-temperature profile, turbulence, and magnetic topology.
Subsequent simulations will examine the dependence of radial electron heat transport due to magnetic flutter on $\beta$, including values above $10^{-2}$, and on the parallel electron heat-conduction coefficient.
Further model development and validation will be required to investigate magnetic-flutter heat transport associated with kinetic ballooning modes and microtearing modes.

\section*{Acknowledgements}
The authors thank Dr G.~Kawamura, Dr H.~Seto, Dr A.~Bierwage and Dr P.~Adulsiriswad of QST for useful discussions.
During the preparation of this manuscript, the authors used Microsoft Copilot (powered by GPT-5.6) to support English-language editing and to improve the clarity and structure of the manuscript. 
The authors reviewed, validated and critically assessed all AI-assisted outputs and take full responsibility for the content of the manuscript. 
This work was carried out using the supercomputer system at Computational Simulation Centre of International Fusion Energy Research Centre (IFERC-CSC) in QST Rokkasho Institute for Fusion Energy (Aomori, Japan). 

\label{main-end}

\appendix
\renewcommand{\thesection}{\Alph{section}}
\makeatletter
\@addtoreset{equation}{section}
\@addtoreset{figure}{section}
\@addtoreset{table}{section}
\makeatother
\renewcommand{\theequation}{\thesection\arabic{equation}}
\renewcommand{\thefigure}{\thesection\arabic{figure}}
\renewcommand{\thetable}{\thesection\arabic{table}}

\section{Particle and electron heat transport due to magnetic flutter}
\label{app:electron-flutter}

\subsection{Estimate of electron conductive heat flux due to magnetic flutter}

Let $b_r=\partial_yA=(1/r)\partial A/\partial\theta$ denote the radial magnetic perturbation associated with the magnetic part of $\nabla_\parallel$.
With the bracket convention in Eq.~\eqref{eq:operators-main},
\[
-[A,X] = b_r\frac{\partial X}{\partial r} - \frac{\partial A}{\partial r}\frac{\partial X}{\partial y},
\]
so that $b_r$ is the coefficient multiplying the radial derivative.

Although R6F does not evolve the parallel conductive heat flux as an independent variable, the retained linear heat-conduction terms provide the following estimate of the normalized conductive heat flux:
\begin{align}
q_{\parallel e}^{\mathrm{cl}} &= -\epsilon^2\chi_{e\parallel} \left( \nabla_\parallel^{(0)}T_e + b_rT'_{e0} \right), \nonumber\\
q_e^{\mathrm{MF}} &= \left\langle b_r q_{\parallel e}^{\mathrm{cl}} \right\rangle_{\theta,\zeta} \nonumber\\
&= -\epsilon^2\chi_{e\parallel} \left[\left\langle b_r\nabla_\parallel^{(0)}T_e \right\rangle_{\theta,\zeta} + T'_{e0} \left\langle b_r^2 \right\rangle_{\theta,\zeta}\right].
\label{eq:flutter}
\end{align}
Here, the superscript $\mathrm{cl}$ denotes the closure-based estimate and $\mathrm{MF}$ denotes magnetic flutter.
The angular average $\langle\cdot\rangle_{\theta,\zeta}$ is defined in Sec.~\ref{sec:diagnostic-flux}. 
Equation~\eqref{eq:flutter} assumes that $\epsilon^2\chi_{e\parallel}$ is independent of the averaging angles.

The first term in Eq.~\eqref{eq:flutter} represents the contribution from the correlation between the radial magnetic perturbation $b_r$ and the gradient of the electron-temperature perturbation $T_e$ along the equilibrium magnetic field. 
The second term represents conduction associated with perturbed field lines crossing the equilibrium electron-temperature gradient.
The quantity $q_e^{\mathrm{MF}}$ is a diagnostic estimate based on the linearized closure and was not evaluated from the present simulation data.

The electron parallel heat-conduction operator retained in the simulations can be written as
\begin{equation}
{\cal C}_{\parallel,e}^{\mathrm{used}} = -\nabla_\parallel^{(0)} q_{\parallel e}^{\mathrm{cl}},
\end{equation}
which is equivalent to Eq.~\eqref{eq:R6F_electron_conduction}.
Because $\nabla_\parallel^{(0)}$ contains only angular derivatives at fixed $r$, the angular average of $C_{\parallel,e}^{\mathrm{R6F}}$ vanishes for periodic fields.
Consequently, the retained parallel heat-conduction operator does not contribute a radial conductive-flux divergence to the angle-averaged electron-temperature equation.
The flux $q_e^{\mathrm{MF}}$ defined in Eq.~\eqref{eq:flutter} is therefore a diagnostic estimate rather than a radial flux accounted for self-consistently in the electron-temperature equation. 

To retain the full effect of the perturbed magnetic field in the R6F parallel heat-conduction operator, the parallel conductive heat flux is given by
\begin{equation}
q_{\parallel e}^{\mathrm{full}} = -\epsilon^2\chi_{e\parallel} \nabla_\parallel(T_{e0}+T_e),
\end{equation}
together with the full outer derivative $-\nabla_\parallel q_{\parallel e}^{\mathrm{full}}$.
For periodic angular coordinates, its angular average gives
\begin{equation}
\left\langle -\nabla_\parallel q_{\parallel e}^{\mathrm{full}} \right\rangle_{\theta,\zeta} = -\frac{1}{r}
\frac{\partial}{\partial r} \left[ r \left\langle b_r q_{\parallel e}^{\mathrm{full}} \right\rangle_{\theta,\zeta}
\right].
\end{equation}
For the complete operator, the radial magnetic-flutter conductive flux is given by $\langle b_r q_{\parallel e}^{\mathrm{full}}\rangle_{\theta,\zeta}$.

The complete operator contains the nonlinear magnetic corrections derived in Appendix~\ref{app:fullB-heat}, which are omitted from the present simulations.
Because Eq.~\eqref{eq:te_full} evolves $(3/2)T_e-(\beta_e/\beta)n$, the contribution of parallel heat conduction to the evolution of $T_e$ must be evaluated together with the density response in Eq.~\eqref{eq:n_full}.
The radial conductive heat flux, in turn, depends on the correlation between $b_r$ and $q_{\parallel e}^{\mathrm{full}}$.
Scattered field-line intersections alone are therefore insufficient to determine either the radial electron conductive heat flux or a Rechester--Rosenbluth effective diffusivity~\citep{Rechester1978}.

\subsection{Magnetic-flutter particle transport}

Equation~\eqref{eq:n_full} is a reduced electron continuity equation in which magnetic compression gives rise to the term $\beta D_t^\phi p$ on the left-hand side. 
This term results from eliminating the parallel magnetic-field perturbation using perpendicular pressure balance.
The same pressure-balance elimination is used in the finite-$\beta$ four-field derivation of Hazeltine \emph{et al.}~\citep{Hazeltine1985}; the variables and normalization used here are those of Sec.~\ref{sec:fields-normalization}.

The parallel-flow and current terms in Eq.~\eqref{eq:n_full} describe electron motion along the perturbed magnetic field.
For periodic angular coordinates, their angular average gives a radial particle-flux divergence:
\begin{align}
-\beta
\left\langle
\nabla_\parallel\left[v+\delta(J_0+J)\right]
\right\rangle_{\theta,\zeta}
&=
-\frac{1}{r}\frac{\partial}{\partial r}
\left(r\Gamma_n^{\mathrm{MF}}\right),
\nonumber\\
\Gamma_n^{\mathrm{MF}}
&=
\beta\left\langle b_r(v+\delta J)\right\rangle_{\theta,\zeta}.
\label{eq:flutter-particle-balance}
\end{align}
Here, $b_r=\partial_yA$ is the radial magnetic perturbation defined in the preceding subsection.
The equilibrium-current contribution vanishes because $J_0=J_0(r)$ and $\langle b_r\rangle_{\theta,\zeta}=0$.

The quantity $\Gamma_n^{\mathrm{MF}}$ is the normalized radial particle-flux contribution from parallel electron motion at the order retained in Eq.~\eqref{eq:n_full}.
To estimate this flux in terms of the magnetic and electron-pressure fields, the ion parallel-flow contribution $\langle b_r v\rangle_{\theta,\zeta}$ is assumed to be negligible compared with the current contribution $\delta\langle b_r J\rangle_{\theta,\zeta}$.
The generalized Ohm law is further approximated by retaining only the parallel electron-pressure and resistive terms:
\[
\eta_\parallel J \simeq -\delta\nabla_\parallel(p_{e0}+p_e).
\]
Substitution into Eq.~\eqref{eq:flutter-particle-balance}, with $\nabla_\parallel=\nabla_\parallel^{(0)}-[A,\cdot]$ gives
\begin{equation}
\begin{aligned}
\Gamma_n^{\mathrm{MF}}
&\simeq -\frac{\beta\delta^2}{\eta_\parallel}   \left\langle b_r\nabla_\parallel(p_{e0}+p_e)   \right\rangle_{\theta,\zeta} \\
&= -\frac{\beta\delta^2}{\eta_\parallel}
  \left[ \left\langle b_r\nabla_\parallel^{(0)} p_e\right\rangle_{\theta,\zeta} + p'_{e0}\left\langle b_r^2\right\rangle_{\theta,\zeta} - \left\langle b_r[A,p_e]\right\rangle_{\theta,\zeta}   \right].
\end{aligned}
\end{equation}

To compare the transport coefficients in the magnetic-flutter particle- and electron heat-flux estimates, the classical electron parallel thermal-diffusion coefficient is calculated from the resistivity used in the simulations. 
For singly charged ions, Braginskii's parallel electrical conductivity $\sigma_\parallel$ and electron thermal conductivity $\kappa_\parallel^e$ depend on the same electron collision time~\citep[Eqs.~(2.7), (2.8), and (2.12)]{Braginskii1965}.
At the reference density and electron temperature, their relation is
\[
\frac{\kappa_\parallel^e}{n_{\rm ref}} = \frac{3.16}{1.96}   \frac{T_{e,\rm ref}}{n_{\rm ref}e^2}\,\sigma_\parallel .
\]
With the present normalization, $\eta_\parallel=(\tau_0/a^2)c^2/(4\pi\sigma_\parallel)$ and $\chi_{e\parallel}=(\tau_0/a^2)\kappa_\parallel^e/n_{\rm ref}$.
For the resistivity in Table~\ref{tab:nonlinear-parameters}, the Braginskii coefficients give
\[
\epsilon^2\chi_{e\parallel}^{\rm cl} = \frac{3.16}{1.96}\frac{\beta_e\delta^2}{\eta_\parallel} \simeq 0.0645.
\]
For $\beta_i=\beta_e$, the coefficient $\beta\delta^2/\eta_\parallel=0.08$ in the particle-flux estimate is approximately $1.24$ times the classical parallel-conduction multiplier derived above.
The simulations instead use $\epsilon^2\chi_{e\parallel}=1$, so the particle-flux coefficient is only $8\%$ of the adopted electron-conduction multiplier.
These ratios compare coefficients only; the fluxes also depend on the different field correlations in the respective estimates. 

Setting ${\cal R}_e^B={\cal R}_i^B=0$ removes the nonlinear magnetic-field corrections to parallel heat conduction but leaves the magnetic coupling $-[A,\cdot]$ in the parallel-flow and current terms of Eq.~\eqref{eq:n_full}.
Magnetic-flutter particle transport is therefore retained in the reduced electron continuity equation.
This contribution is not included in the $E\times B$ particle-flux diagnostic $\Gamma_n=\langle n v_{Er}\rangle_{\theta,\zeta}$ defined in Eq.~\eqref{eq:flux}.
A small value of $\Gamma_n$ alone does not imply that $\Gamma_n^{\mathrm{MF}}$ is negligible.
\section{Parallel heat conduction along perturbed magnetic field lines}
\label{app:fullB-heat}
This appendix separates parallel heat conduction along the perturbed magnetic field into the terms used in the R6F simulations (Sec.~\ref{subsubsec:fullB_heat}) and the omitted corrections.

\subsection{Nonlinear residual and formal perturbation order}
Let $T_{s0}=T_{s0}(r)$ denote the equilibrium temperature and $T_s$ its perturbation.
Assume that $\epsilon^2\chi_{s\parallel}$ is prescribed independently of the perturbations and satisfies $\nabla_\parallel^{(0)}\chi_{s\parallel}=0$.
Within the R6F formulation, the complete parallel heat-conduction operator along the perturbed magnetic field is $\nabla_\parallel[\epsilon^2\chi_{s\parallel}\nabla_\parallel(T_{s0}+T_s)]$.
Its linearized part consists of equilibrium-field diffusion of $T_s$ and the magnetic correction produced by perturbed field lines crossing the equilibrium temperature gradient.
Subtracting these linear terms from the complete operator defines the nonlinear residual
\begin{align}
{\cal R}_s^B ={}& \nabla_\parallel \left[ \epsilon^2\chi_{s\parallel} \nabla_\parallel \left( T_{s0}+T_s \right) \right] 
- \epsilon^2\chi_{s\parallel} \left[ \left( \nabla_\parallel^{(0)} \right)^2 T_s + T'_{s0} \nabla_\parallel^{(0)} \partial_yA \right], \qquad s=e,i .
\label{eq:fullB}
\end{align}
The linear magnetic correction is included in the electron-temperature equation (Eq.~\eqref{eq:te_full}), whereas its inclusion in the ion-temperature equation (Eq.~\eqref{eq:ti_full}) is controlled by $\sigma_i$ independently of the nonlinear residual ${\cal R}_i^B$.
In the simulations, ${\cal R}_e^B={\cal R}_i^B=0$ and $\sigma_i=0$, so that the nonlinear magnetic corrections are omitted for both species and the linear magnetic correction is retained only for electrons.
Using $\nabla_\parallel=\nabla_\parallel^{(0)}-[A,\cdot]$ gives the equivalent Poisson-bracket form
\begin{align}
{\cal R}_s^B ={}& - \nabla_\parallel^{(0)} \left[ \epsilon^2\chi_{s\parallel}[A,T_s] \right] - \left[ A, \epsilon^2\chi_{s\parallel} \nabla_\parallel^{(0)}T_s \right] + \left[ A, \epsilon^2\chi_{s\parallel} [A,T_{s0}+T_s] \right].
\label{eq:fullB_bracket}
\end{align}
To examine the dependence of each nonlinear term on the magnetic and temperature perturbations, the residual is expanded explicitly.
For constant, nonzero $\epsilon^2\chi_{s\parallel}$, division by this coefficient gives
\begin{align}
\frac{{\cal R}_s^B}{\epsilon^2\chi_{s\parallel}} ={}& - \nabla_\parallel^{(0)}[A,T_s] - [A,\nabla_\parallel^{(0)}T_s] + [A,[A,T_{s0}]] + [A,[A,T_s]] .
\label{eq:fullB_ordered}
\end{align}
To identify the formal nonlinear order, introduce a perturbation-amplitude parameter $\epsilon_p$, distinct from the inverse aspect ratio $\epsilon=a/R_0$, with derivatives taken at fixed spatial scales:
\begin{equation}
A=O(\epsilon_p),
\qquad
T_s=O(\epsilon_p),
\qquad
T_{s0}=O(1).
\label{eq:fullB_ordering}
\end{equation}
Table~\ref{tab:fullB_terms} classifies the four contributions in Eq.~\eqref{eq:fullB_ordered}.
\begin{table}[H]
\centering
\caption{Terms in ${\cal R}_s^B/(\epsilon^2\chi_{s\parallel})$ for constant, nonzero $\epsilon^2\chi_{s\parallel}$. The ordering $A\sim T_s\sim O(\epsilon_p)$ and $T_{s0}\sim O(1)$ identifies their formal perturbation order.}
\label{tab:fullB_terms}
\begingroup
\small
\setlength{\tabcolsep}{4pt}
\renewcommand{\arraystretch}{1.18}
\begin{tabular}{@{}p{0.25\textwidth}p{0.13\textwidth}p{0.54\textwidth}@{}}
\toprule
Term & Order & Physical interpretation \\
\midrule

$-\nabla_\parallel^{(0)}[A,T_s]$
&
$O(\epsilon_p^2)$
&
The temperature perturbation is first differentiated along the magnetic-field perturbation, and the resulting contribution to the parallel temperature gradient is then differentiated along the equilibrium magnetic field. 
\\

$-[A,\nabla_\parallel^{(0)}T_s]$
&
$O(\epsilon_p^2)$
&
The temperature perturbation is first differentiated along the equilibrium magnetic field, and the resulting parallel temperature gradient is then differentiated along the magnetic-field perturbation. 
\\

$[A,[A,T_{s0}]]$
&
$O(\epsilon_p^2)$
&
A second-order magnetic correction associated with the equilibrium
temperature gradient. Two factors of the magnetic perturbation act on
the equilibrium temperature profile.
\\

$[A,[A,T_s]]$
&
$O(\epsilon_p^3)$
&
A higher-order nonlinear correction in which two factors of the magnetic
perturbation act on the temperature perturbation itself.
\\

\bottomrule
\end{tabular}
\endgroup
\end{table}
The first two terms are both $O(\epsilon_p^2)$ but differ in the order in which the operators $\nabla_\parallel^{(0)}$ and $-[A,\cdot]$ act on $T_s$.
These operators do not generally commute, so the two terms are not interchangeable.
According to the ordering in Table~\ref{tab:fullB_terms}, truncating the complete conduction operator through $O(\epsilon_p^2)$ would retain all three second-order terms in Eq.~\eqref{eq:fullB_ordered} in addition to the linear terms, while omitting only the third-order term $[A,[A,T_s]]$. 
This ordering classifies the terms by perturbation amplitude only and does not establish their numerical magnitude in the simulations, because their contributions also depend on the spatial gradients and mode structures of $A$ and $T_s$.

\subsection{Relation between the retained and full conduction operators}
The parallel heat-conduction operators retained in the present simulations are denoted by ${\cal C}_{\parallel,s}^{\mathrm{used}}$, as defined in Sec.~\ref{subsubsec:fullB_heat}. 
For electrons, the retained operator is
\begin{equation}
{\cal C}_{\parallel,e}^{\mathrm{used}} = \nabla_\parallel^{(0)} \left[ \epsilon^2\chi_{e\parallel} \left( \nabla_\parallel^{(0)}T_e - [A,T_{e0}] \right) \right].
\label{eq:R6F_electron_conduction}
\end{equation}
Using
\begin{equation}
[A,T_{e0}] = - T'_{e0}\partial_yA,
\end{equation}
gives the equivalent form
\begin{equation}
{\cal C}_{\parallel,e}^{\mathrm{used}} = \nabla_\parallel^{(0)} \left[ \epsilon^2\chi_{e\parallel} \left( \nabla_\parallel^{(0)}T_e + T'_{e0}\partial_yA \right) \right].
\label{eq:R6F_electron_conduction_expanded}
\end{equation}
For ions, the retained operator is
\begin{equation}
{\cal C}_{\parallel,i}^{\mathrm{used}} = \nabla_\parallel^{(0)} \left[ \epsilon^2\chi_{i\parallel} \nabla_\parallel^{(0)}T_i \right].
\label{eq:R6F_ion_conduction}
\end{equation}
The corresponding linear magnetic correction,
\begin{equation}
\nabla_\parallel^{(0)} \left[ \epsilon^2\chi_{i\parallel} T'_{i0}\partial_yA
\right],
\label{eq:ion_linear_conduction_correction}
\end{equation}
is omitted in the present simulations by setting $\sigma_i=0$ in Eq.~\eqref{eq:ti_full}.
Because both the equilibrium-field diffusion term and the linear magnetic correction have the same coefficient $\epsilon^2\chi_{i\parallel}$, a small value of this coefficient alone does not justify neglecting the magnetic correction relative to equilibrium-field diffusion.
The validity of this approximation must instead be assessed by comparing the magnitudes of $T'_{i0}\nabla_\parallel^{(0)}\partial_yA$ and $(\nabla_\parallel^{(0)})^2T_i$.

The complete operator is ${\cal C}_{\parallel,s}^{\mathrm{full}} = \nabla_\parallel[\epsilon^2\chi_{s\parallel}\nabla_\parallel(T_{s0}+T_s)]$. 
Here, both the inner and outer parallel derivatives include the magnetic perturbation through $\nabla_\parallel=\nabla_\parallel^{(0)}-[A,\cdot]$.
Relative to the operators retained in the present simulations, restoring the complete operator gives
\begin{equation}
{\cal C}_{\parallel,e}^{\mathrm{full}} = {\cal C}_{\parallel,e}^{\mathrm{used}} + {\cal R}_e^B
\label{eq:full_electron_conduction}
\end{equation}
for electrons, and
\begin{equation}
{\cal C}_{\parallel,i}^{\mathrm{full}} = {\cal C}_{\parallel,i}^{\mathrm{used}} + \nabla_\parallel^{(0)} \left[ \epsilon^2\chi_{i\parallel} T'_{i0}\partial_yA \right] + {\cal R}_i^B
\label{eq:full_ion_conduction}
\end{equation}
for ions. 
Table~\ref{tab:conduction-comparison} summarizes the species-dependent additions. 
\begin{table}[!htbp]
\centering\small
\caption{Parallel heat-conduction terms retained in the present simulations and additional terms required to recover the complete operator along the perturbed magnetic field.}
\label{tab:conduction-comparison}
\begin{tabular}{@{}P{0.10\textwidth}P{0.40\textwidth}P{\dimexpr0.50\textwidth-4\tabcolsep\relax}@{}}
\toprule
Species & Operator retained in the present simulations & Additional terms required for the complete operator \\
\midrule
Electron & Equilibrium-field parallel diffusion and the linear magnetic correction proportional to $T'_{e0}$ [Eqs.~\eqref{eq:R6F_electron_conduction} and~\eqref{eq:R6F_electron_conduction_expanded}]. & Nonlinear residual ${\cal R}_e^B$ [Eq.~\eqref{eq:full_electron_conduction}]. \\[4pt]
Ion & Equilibrium-field parallel diffusion only ($\sigma_i=0$) [Eq.~\eqref{eq:R6F_ion_conduction}]. & Linear magnetic correction [Eq.~\eqref{eq:ion_linear_conduction_correction}] and nonlinear residual ${\cal R}_i^B$ [Eq.~\eqref{eq:full_ion_conduction}]. \\
\bottomrule
\end{tabular}
\end{table}

\FloatBarrier
\section{Formal energy balances of the six-field model}
\label{app:yagi-energy}

This appendix derives the six component energy balances and demonstrates the exact cancellation of conservative inter-field exchanges in the full formal R6F system. Combining the balances gives Eq.~\eqref{eq:energy-functional}, including neoclassical dissipation and work from equilibrium gradients. The resulting quadratic invariant in the undriven, dissipation-free limit is a property of the continuum formulation.

\paragraph{Notation and scope.}
The fields, normalization, and transport coefficients follow Sec.~\ref{sec:equations}.
The neoclassical flows $U_{pi}$ and $U_{pe}$ are defined in Eq.~\eqref{eq:neoclassical-flows}, with $q_{\mathrm{ref}}/\epsilon$ held constant.
The integrated perturbation energy $H$ and dissipative contribution $S$ are defined in Sec.~\ref{sec:energy-balance}.
Electron inertia is retained ($I_e=1$), and both neoclassical-viscosity coefficients $\mu_i$ and $\mu_e$ are retained throughout the derivation, although they are set to zero in the simulations.

The prescribed equilibrium profiles are held fixed, and the work associated with their gradients is collected in $W_{\rm eq}$.
The formal FLR cancellation assumes $\sigma_{\mathrm{FLR}}=1$ and the complete FLR structure in Eq.~\eqref{eq:vort_full}, including the nonlinear fluctuating-pressure term.
The parallel heat-conduction contribution is derived from the complete operator
$\nabla_\parallel[\epsilon^2\chi_{s\parallel}\nabla_\parallel(T_{s0}+T_s)]$ given in Appendix~\ref{app:fullB-heat}.
This requires retaining the nonlinear magnetic-field corrections ${\cal R}_e^B$ and ${\cal R}_i^B$ and setting $\sigma_i=1$ in Eq.~\eqref{eq:ti_full}, in contrast to the truncated operators used in the simulations (Sec.~\ref{subsubsec:fullB_heat}).
The coefficients $\nu_{v\parallel}$, $\nu_{p\parallel}$, and $\nu_T$ and the source terms $S_n$, $S_{T_e}$, and $S_{T_i}$ are set to zero, as in the simulations.
Selective magnetic damping is not included in the formal energy balance.

The derivation assumes periodic angular coordinates, constant dissipative coefficients, regularity at the magnetic axis, and radial boundary conditions for which all surface terms arising from integration by parts vanish.
In particular, the boundary integrals involving $F\partial_r(\nabla_\perp^2F)-(\nabla_\perp^2F)\partial_rF$ and $J\partial_rJ$ are assumed to vanish for the ion perpendicular-viscosity and magnetic-hyperdiffusion terms, respectively.
Any nonzero boundary contribution must be included separately in the energy balance. 

\paragraph{Six-field energy balances.}
The generalized-vorticity equation, generalized Ohm law, parallel-velocity equation, density--pressure equation, and electron- and ion-temperature equations are multiplied by $-F$, $-J$, $v$, $p/\beta$, $T_e/\beta_e$, and $T_i/\beta_i$, respectively.
These multipliers are chosen so that the time-derivative terms and the mixed density terms combine to give the time derivative of the quadratic perturbation energy $H$ after volume integration and summation.
The nonlinear advection term in the generalized-vorticity equation cancels with the nonlinear fluctuating-pressure FLR term on the right-hand side of Eq.~\eqref{eq:vort_full}, as demonstrated below. 
Integration by parts under the stated boundary conditions yields the following six component energy balances.
The inter-field exchange terms and the work associated with the equilibrium gradients are retained explicitly to examine which terms cancel when the balances are summed. 

The balance for the generalized-potential contribution to $H$ is obtained from the generalized-vorticity equation (Eq.~\eqref{eq:vort_full}):
\begin{equation}
\begin{aligned}
 \frac{d}{dt}\frac12\left\langle|\nabla_\perp F|^2\right\rangle
 ={}&\left\langle F\nabla_\parallel J\right\rangle
  +\left\langle F[\Omega,p]\right\rangle
  -\mu_\perp^i\left\langle|\nabla_\perp^2F|^2\right\rangle\\
 &-\left\langle\frac{q_{\mathrm{ref}}}{\epsilon}\partial_rF
       \left(\mu_iU_{pi}+\frac{m_e}{m_i}\mu_eU_{pe}\right)\right\rangle\\
 &+\left\langle J'_0F\partial_yA\right\rangle
  -\delta\left\langle F\partial_y{\cal P}_i[\phi]\right\rangle .
\end{aligned}
\label{eq:yagi26}
\end{equation}
The terms $\langle F\nabla_\parallel J\rangle$ and $\langle F[\Omega,p]\rangle$ exchange generalized-potential energy with the magnetic and pressure responses, respectively.
Perpendicular viscosity gives the non-positive contribution $-\mu_\perp^i\langle|\nabla_\perp^2F|^2\rangle$.
The neoclassical term is combined with the corresponding terms from the other component balances below.
The last two terms are work associated with the equilibrium current gradient and the background-ion-pressure FLR correction.
When the nonlinear fluctuating-pressure FLR term in Eq.~\eqref{eq:vort_full} is retained with $\sigma_{\mathrm{FLR}}=1$, its contribution to the generalized-potential energy balance exactly cancels that from nonlinear vorticity advection:
\[
\left\langle F[\phi,\nabla_\perp^2F]\right\rangle
-\delta\left\langle F[\nabla_\perp p_i;\nabla_\perp\phi]\right\rangle=0.
\]
This follows from the identity given below Eq.~\eqref{eq:vort_full} and integration by parts under the stated boundary conditions.

The balance for the magnetic and electron-inertia contributions to $H$ is obtained from the generalized Ohm law (Eq.~\eqref{eq:ohm_full}):
\begin{equation}
\begin{aligned}
 \frac{d}{dt}\left[\frac12\left\langle|\nabla_\perp A|^2\right\rangle
                 +\frac{d_e^2}{2}\left\langle J^2\right\rangle\right]
 ={}&\left\langle J\nabla_\parallel(\phi-\delta p_e)\right\rangle
  -\alpha_T\delta\left\langle J\nabla_\parallel T_e\right\rangle\\
 &-\left[\eta_\parallel\left\langle J^2\right\rangle
                +\nu_J\left\langle|\nabla_\perp J|^2\right\rangle\right]\\
 &-\frac{m_e}{m_i}\mu_e\left\langle\delta J U_{pe}\right\rangle\\
 &+d_e^2\left\langle J'_0J\partial_y\phi\right\rangle
  -\delta\left\langle(p'_{e0}+\alpha_TT'_{e0})J\partial_yA\right\rangle .
\end{aligned}
\label{eq:yagi27}
\end{equation}
The first two terms on the right-hand side describe exchange with the electrostatic/electron-pressure and electron-temperature responses.
The terms proportional to $\eta_\parallel$ and $\nu_J$ reduce the magnetic and electron-inertia contribution to $H$; neither is balanced by a heating term in the temperature equations.
The final two terms are the equilibrium-current-gradient contribution from electron inertia and the work associated with the equilibrium electron-pressure and electron-temperature gradients.

The balance for the parallel-flow energy is obtained from the parallel-velocity equation (Eq.~\eqref{eq:vpar_full}):
\begin{equation}
\begin{aligned}
 \frac{d}{dt}\frac12\left\langle v^2\right\rangle
 ={}&-\left\langle v\nabla_\parallel p\right\rangle
     -\nu_{v\perp}\left\langle|\nabla_\perp v|^2\right\rangle\\
 &-\left\langle v\left(\mu_iU_{pi}+\frac{m_e}{m_i}\mu_eU_{pe}\right)\right\rangle
  -\left\langle p'_0v\partial_yA\right\rangle .
\end{aligned}
\label{eq:yagi28}
\end{equation}
The parallel-pressure term exchanges energy with the pressure response.
Perpendicular diffusion of the parallel velocity gives the non-positive contribution $-\nu_{v\perp}\langle|\nabla_\perp v|^2\rangle$.
The last term is work associated with magnetic displacement across the pressure gradient.

The density--pressure equation (Eq.~\eqref{eq:n_full}) gives the balance for the quadratic pressure contribution to $H$, including a mixed term involving the density evolution:
\begin{equation}
\begin{aligned}
 \frac{1}{\beta}\left\langle pD_t^\phi n\right\rangle
 +\frac{d}{dt}\frac12\left\langle p^2\right\rangle
 ={}&\left\langle p[\Omega,\phi-\delta p_e]\right\rangle
     -\left\langle p\nabla_\parallel(v+\delta J)\right\rangle\\
 &-\eta_\perp\left\langle|\nabla_\perp p|^2\right\rangle
     +\frac{m_e}{m_i}\mu_e\delta
       \left\langle\frac{q_{\mathrm{ref}}}{\epsilon}\partial_rp\,U_{pe}\right\rangle\\
 &+\left\langle\frac{n'_0+\beta p'_0}{\beta}\,p\partial_y\phi\right\rangle
  -\delta\left\langle J'_0p\partial_yA\right\rangle .
\end{aligned}
\label{eq:yagi29}
\end{equation}
The pressure balance contains curvature work and parallel compression/current exchange.
The term proportional to $\eta_\perp$ dissipates the quadratic pressure contribution to $H$.
The two final terms are the $E\times B$ work associated with the density and pressure gradients and the work associated with the equilibrium-current gradient.

The electron-temperature equation (Eq.~\eqref{eq:te_full}) gives the balance for the quadratic electron-temperature contribution to $H$, including a mixed term involving the density evolution:
\begin{equation}
\begin{aligned}
 \frac{d}{dt}\frac{3}{4\beta_e}\left\langle T_e^2\right\rangle
 -\frac{1}{\beta}\left\langle T_eD_t^\phi n\right\rangle
 ={}&-\alpha_T\delta\left\langle T_e\nabla_\parallel J\right\rangle\\
 &-\frac{\epsilon^2\chi_{e\parallel}}{\beta_e}
       \left\langle|\nabla_\parallel T_e|^2\right\rangle
     -\frac{\chi_{e\perp}}{\beta_e}
       \left\langle|\nabla_\perp T_e|^2\right\rangle\\
 &+\frac{1}{\beta_e}\left\langle{\cal M}_eT_e\partial_y\phi\right\rangle
  -\alpha_T\delta\left\langle J'_0T_e\partial_yA\right\rangle\\
 &-\frac{\epsilon^2\chi_{e\parallel}}{\beta_e}
       \left\langle T'_{e0}(\partial_yA)\nabla_\parallel T_e\right\rangle .
\end{aligned}
\label{eq:yagi30}
\end{equation}
The first term exchanges energy with the magnetic/current response.
The non-positive parallel and perpendicular conduction terms reduce the quadratic electron-temperature contribution to $H$. The parallel term follows from the perturbation part of the complete field-aligned conduction operator.
The final three terms are, respectively, $E\times B$ work associated with the electron-temperature and density gradients, thermal-force work involving the equilibrium-current gradient, and parallel-conduction work associated with the equilibrium electron-temperature gradient.

The ion-temperature equation (Eq.~\eqref{eq:ti_full}) gives the balance for the quadratic ion-temperature contribution to $H$, including a mixed term involving the density evolution:
\begin{equation}
\begin{aligned}
 \frac{d}{dt}\frac{3}{4\beta_i}\left\langle T_i^2\right\rangle
 -\frac{1}{\beta}\left\langle T_iD_t^\phi n\right\rangle
 ={}&-\frac{\epsilon^2\chi_{i\parallel}}{\beta_i}
       \left\langle|\nabla_\parallel T_i|^2\right\rangle
     -\frac{\chi_{i\perp}}{\beta_i}
       \left\langle|\nabla_\perp T_i|^2\right\rangle\\
 &+\frac{1}{\beta_i}\left\langle{\cal M}_iT_i\partial_y\phi\right\rangle\\
 &-\frac{\epsilon^2\chi_{i\parallel}}{\beta_i}
       \left\langle T'_{i0}(\partial_yA)\nabla_\parallel T_i\right\rangle .
\end{aligned}
\label{eq:yagi31}
\end{equation}
Unlike the electron-temperature balance, the ion-temperature balance contains no explicit thermal-force exchange term.
The term proportional to ${\cal M}_i$ represents $E\times B$ work associated with the equilibrium ion-temperature and density gradients.

For either species, integration by parts gives the contribution from complete parallel heat conduction:
\[
\begin{aligned}
&\frac{1}{\beta_s} \left\langle T_s\nabla_\parallel \left[\epsilon^2\chi_{s\parallel} \nabla_\parallel(T_{s0}+T_s)\right] \right\rangle = -\frac{\epsilon^2\chi_{s\parallel}}{\beta_s} \left\langle|\nabla_\parallel T_s|^2\right\rangle  -\frac{\epsilon^2\chi_{s\parallel}}{\beta_s} \left\langle T'_{s0}(\partial_yA)\nabla_\parallel T_s \right\rangle.
\end{aligned}
\]
The first term reduces the quadratic temperature contribution to $H$ by smoothing temperature variations along the field, whereas the second contributes to $W_{\rm eq}$ and can have either sign. The reduction of this quadratic measure does not require a net heat flux out of the domain.

To determine which terms change the total perturbation energy $H$, the energy-exchange terms among the evolved fields are combined.
Under the stated boundary conditions, integration by parts is used to combine the parallel-gradient exchange terms, while the cyclic integral identity for the Poisson bracket is used to combine the curvature terms.
The parallel pressure-work terms in Eqs.~\eqref{eq:yagi28} and~\eqref{eq:yagi29} cancel each other.
The thermal-force exchange terms in Eqs.~\eqref{eq:yagi27} and~\eqref{eq:yagi30} also cancel. 
The remaining magnetic exchange terms cancel because $F-\phi=\delta p_i$ and $p=p_i+p_e$:
\[
\begin{aligned}
&\langle F\nabla_\parallel J\rangle +\langle J\nabla_\parallel(\phi-\delta p_e)\rangle -\delta\langle p\nabla_\parallel J\rangle\\
&\quad= \langle(F-\phi+\delta p_e-\delta p) \nabla_\parallel J\rangle=0.
\end{aligned}
\]
Similarly, the curvature exchange terms satisfy
\[
\begin{aligned}
&\langle F[\Omega,p]\rangle +\langle p[\Omega,\phi-\delta p_e]\rangle\\
&\quad=-\delta\langle p[\Omega,p]\rangle=0.
\end{aligned}
\]
The equilibrium-gradient work terms do not cancel in general; they constitute $W_{\rm eq}$.

To determine the net energy dissipation due to neoclassical viscosity, the terms proportional to $\mu_i$ and $\mu_e$ in Eqs.~\eqref{eq:yagi26}--\eqref{eq:yagi29} are summed.
Without setting either coefficient to zero, the contributions from the generalized-potential and parallel-velocity balances are combined with those from the magnetic-energy and pressure balances to give
\[
\begin{aligned}
 \left.\frac{dH}{dt}\right|_{\mathrm{nc}}
 ={}&-\left\langle\left(v+\frac{q_{\mathrm{ref}}}{\epsilon}\partial_rF\right)
       \left(\mu_iU_{pi}+\frac{m_e}{m_i}\mu_eU_{pe}\right)\right\rangle\\
 &-\frac{m_e}{m_i}\mu_e\delta
       \left\langle\left(J-\frac{q_{\mathrm{ref}}}{\epsilon}\partial_rp\right)U_{pe}\right\rangle\\
 ={}&-\mu_i\left\langle U_{pi}^2\right\rangle
     -\frac{m_e}{m_i}\mu_e
       \left\langle\left[U_{pi}+\delta\left(J-\frac{q_{\mathrm{ref}}}{\epsilon}\partial_rp\right)\right]U_{pe}\right\rangle\\
 ={}&-\left\langle\mu_i|U_{pi}|^2+\frac{m_e}{m_i}\mu_e|U_{pe}|^2\right\rangle .
\end{aligned}
\]
The subscript $\mathrm{nc}$ denotes the summed neoclassical contribution to $dH/dt$.
The last two lines use Eq.~\eqref{eq:neoclassical-flows}; for non-negative $\mu_i$ and $\mu_e$, the summed neoclassical contribution to $dH/dt$ is non-positive, although its separate contributions to individual balances need not be.
This contribution gives the neoclassical dissipation terms in Eqs.~\eqref{eq:yagi-s} and~\eqref{eq:energy-density}.

To express the sum of the six energy balances as a single time derivative of $H$, the mixed density terms on the left-hand sides of Eqs.~\eqref{eq:yagi29}--\eqref{eq:yagi31} must also be combined.
Substituting $p=n+T_e+T_i$ into these terms cancels the electron- and ion-temperature contributions, leaving $\langle nD_t^\phi n\rangle/\beta$.
Under the stated boundary conditions, the volume integral of the $E\times B$ advection term $[\phi,n^2/2]$ vanishes, giving the identity
\begin{equation}
 \left\langle pD_t^\phi n\right\rangle
 =\left\langle T_eD_t^\phi n\right\rangle
  +\left\langle T_iD_t^\phi n\right\rangle
  +\frac{d}{dt}\frac{1}{2}\left\langle n^2\right\rangle ,
\label{eq:yagi32}
\end{equation}
Using this identity, the sum of Eqs.~\eqref{eq:yagi26}--\eqref{eq:yagi31} gives
\[
 \frac{dH}{dt}=S+W_{\rm eq},
\]
with $H$ and $S$ defined in Sec.~\ref{sec:energy-balance} and the densities given by
\begin{equation}
\begin{aligned}
 h={}&\frac12|\nabla_\perp F|^2
      +\left(\frac12|\nabla_\perp A|^2+\frac{d_e^2}{2}J^2\right)
      +\frac12v^2\\
 &+\left(\frac12p^2+\frac{1}{2\beta}n^2
              +\frac{3}{4\beta_e}T_e^2+\frac{3}{4\beta_i}T_i^2\right) .
\end{aligned}
\label{eq:yagi33}
\end{equation}
Equation~\eqref{eq:yagi33} reproduces the model-energy density in Eq.~\eqref{eq:energy-density}; its component interpretation is given in Sec.~\ref{sec:energy-balance}.

The corresponding signed dissipative power density is
\begin{equation}
\begin{aligned}
 s={}&-\left(\mu_\perp^i|\nabla_\perp^2F|^2
                      +\nu_{v\perp}|\nabla_\perp v|^2\right)
       -\left(\eta_\parallel J^2
                      +\nu_J|\nabla_\perp J|^2\right)\\
 &-\eta_\perp|\nabla_\perp p|^2
       -\left(\mu_i|U_{pi}|^2
                    +\frac{m_e}{m_i}\mu_e|U_{pe}|^2\right)\\
 &-\left(\frac{\epsilon^2\chi_{e\parallel}}{\beta_e}|\nabla_\parallel T_e|^2
                    +\frac{\epsilon^2\chi_{i\parallel}}{\beta_i}|\nabla_\parallel T_i|^2\right)\\
 &-\left(\frac{\chi_{e\perp}}{\beta_e}|\nabla_\perp T_e|^2
                    +\frac{\chi_{i\perp}}{\beta_i}|\nabla_\perp T_i|^2\right) .
\end{aligned}
\label{eq:yagi-s}
\end{equation}

The equilibrium-profile work rate is
\begin{equation}
\begin{aligned}
 W_{\rm eq}={}&
 -\delta\left\langle F\partial_y{\cal P}_i[\phi]\right\rangle
 +\left\langle J'_0F\partial_yA\right\rangle
 +d_e^2\left\langle J'_0J\partial_y\phi\right\rangle\\
 &-\delta\left\langle(p'_{e0}+\alpha_TT'_{e0})J\partial_yA\right\rangle
 -\left\langle p'_0v\partial_yA\right\rangle\\
 &+\left\langle\frac{n'_0+\beta p'_0}{\beta}\,p\partial_y\phi\right\rangle
 -\delta\left\langle J'_0p\partial_yA\right\rangle\\
 &+\frac{1}{\beta_e}\left\langle{\cal M}_eT_e\partial_y\phi\right\rangle
 -\alpha_T\delta\left\langle J'_0T_e\partial_yA\right\rangle\\
 &+\frac{1}{\beta_i}\left\langle{\cal M}_iT_i\partial_y\phi\right\rangle\\
 &-\frac{\epsilon^2\chi_{e\parallel}}{\beta_e}
   \left\langle T'_{e0}(\partial_yA)\nabla_\parallel T_e\right\rangle
 -\frac{\epsilon^2\chi_{i\parallel}}{\beta_i}
   \left\langle T'_{i0}(\partial_yA)\nabla_\parallel T_i\right\rangle .
\end{aligned}
\label{eq:yagi-weq}
\end{equation}
The quantity $W_{\rm eq}$ has no definite sign: it represents energy supplied to or removed from the perturbations by the prescribed equilibrium gradients.
The first term arises from the background ion-pressure FLR correction.
The terms proportional to $\partial_y\phi=-v_{Er}$ represent work associated with $E\times B$ advection across equilibrium gradients, including the equilibrium-current gradient in the electron-inertia term.
The terms proportional to $\partial_yA$ represent work associated with perturbed magnetic field lines crossing equilibrium gradients.
Among these magnetic contributions, the final two terms arise from parallel heat conduction along perturbed field lines crossing the equilibrium temperature gradients. 

For positive $\beta_e,\beta_i$ and non-negative dissipative coefficients, each term in $s$ is non-positive, so $S\le0$. Unlike the inter-field exchange terms, these terms do not cancel in the summed balance. They dissipate $H$ rather than transfer it between its retained components. The model does not include compensating Ohmic or viscous heating, and $H$ is not the total thermodynamic energy of the plasma.
By contrast, $W_{\rm eq}$ can have either sign.
Consequently, the total perturbation energy can increase or decrease depending on the competition between equilibrium-profile work and dissipation.
For spatially uniform equilibrium profiles, $W_{\rm eq}=0$, and the formal balance reduces to $dH/dt=S\le0$.
When both equilibrium-gradient work and dissipation vanish ($W_{\rm eq}=0$ and $S=0$), the formal system conserves $H$ exactly under the stated boundary and source assumptions.
The conservative energy exchanges among the evolved fields cancel in the summed balance even when $W_{\rm eq}$ and $S$ are nonzero.

Equations~\eqref{eq:yagi33}, \eqref{eq:yagi-s}, and~\eqref{eq:yagi-weq} give the energy density $h$, the signed dissipative power density $s$, and the equilibrium-gradient work rate $W_{\rm eq}$, respectively.
Because the simulations use truncated FLR and parallel heat-conduction operators, Eq.~\eqref{eq:energy-functional} does not directly describe their energy balance.
When selective magnetic damping is applied, it introduces an additional sink of magnetic and electron-inertia perturbation energy.
This sink is absent from the formal balance derived here and has no direct compensating source in the other field equations.
The analytical conservation result for the full continuum equations therefore does not establish conservation for the truncated numerical implementation. 

\begingroup
\renewcommand{\bibfont}{\small}
\providecommand{\natexlab}[1]{}
\renewcommand{\natexlab}[1]{}
\bibliographystyle{unsrtnat}
\bibliography{references}
\endgroup

\end{document}